\documentclass[11pt,letterpaper]{article}
\usepackage[margin=1in]{geometry}
\usepackage{tikz}
\usetikzlibrary{arrows.meta,calc}
\usepackage{xcolor}
\usepackage[utf8]{inputenc}

\usepackage{authblk}
\usepackage{graphicx}
\usepackage{float}
\usepackage{amsmath}
\usepackage{amssymb}
\usepackage{amsthm,mathtools,xcolor}
\usepackage{cancel}
\usepackage[numbers,sort&compress]{natbib}

\usepackage[colorlinks = false]{hyperref}

\usepackage{subcaption}
\usepackage{enumitem}

\newcommand{\be}{\begin{equation}}
\newcommand{\ee}{\end{equation}}
\newcommand{\ba}{\begin{array}}
\newcommand{\ea}{\end{array}}
\newcommand{\bea}{\begin{eqnarray}}
\newcommand{\eea}{\end{eqnarray}}

\newcommand{\ra}{\rangle}
\newcommand{\la}{\langle}

\newcommand{\ip}[2]{\langle #1,#2\rangle}

\newcommand{\norm}[1]{\lVert #1\rVert}

\newcommand{\calH}{{\cal H }}

\newcommand{\calN}{{\cal N }}
\newcommand{\calD}{{\cal D }}
\newcommand{\calF}{{\cal F }}

\newcommand{\calJ}{{\cal J }}

\newcommand{\calV}{{\cal V }}

\newcommand{\calO}{{\cal O }}

\newcommand{\EE}{\mathbb{E}}
\newcommand{\ZZ}{\mathbb{Z}}
\newcommand{\CC}{\mathbb{C}}

\newcommand{\RR}{\mathbb{R}}

\newcommand{\BQP}{\mathsf{BQP}}
\newcommand{\PostBQP}{\mathsf{PostBQP}}
\newcommand{\PP}{\mathsf{PP}}
\newcommand{\NP}{\mathsf{NP}}
\newcommand{\BPP}{\mathsf{BPP}}
\newcommand{\QMA}{\mathsf{QMA}}

\newcommand{\poly}{\operatorname{poly}}

\newcommand{\multi}[1]{\mathbf{{#1}}}

\newcommand{\mm}{\multi{m}}

\newtheorem{dfn}{Definition}

\newtheorem{lemma}{Lemma}
\newtheorem{fact}{Fact}
\newtheorem{problem}{Problem}

\newtheorem{theorem}{Theorem}
\newtheorem*{theorem*}{Theorem}
\newtheorem*{lemma*}{Lemma}
\newtheorem*{corol*}{Corollary}

\newtheorem{corollary}{Corollary}

\usepackage{acro}

\DeclareAcronym{nse}{
  short=NSE,
  long=Navier--Stokes equations
}

\author[1]{Sergey~Bravyi}
 \author[1,2]{Adam Byrne}
 \author[1]{Mykhaylo Zayats}
  \author[1]{Sergiy Zhuk}
\author[3]{Alexander Zlokapa}
 \affil[1]{IBM Research}
 \affil[2]{School of Mathematics, Trinity College Dublin}
\affil[3]{Center for Theoretical Physics---a Leinweber Institute, MIT}

\date{}

\title{Noise-induced quantum advantage in nonlinear differential equations}

\begin{document}
\maketitle

\begin{abstract}
We study the computational complexity of solving differential equations  $dX(t)/dt=f(X(t))$, where $X(t)$ is an $N$-dimensional vector  and
$f$ is a homogeneous quadratic map. The problem is to estimate a scalar observable function of the solution  $X(T)$ for a given initial condition $X(0)$ and a final time $T$. We also consider a noisy version of this problem  where both the equation and the initial condition are perturbed with  Gaussian noise. In the noisy problem,
 the goal is to estimate the expected value of the observable function over the noise. We show that for a broad class of  
 such observable estimation problems, specified succinctly by classical circuits of size $\poly{(\log N)}$,  the original noise-free problem is hard for the complexity class $\PP=\PostBQP$ while the noisy problem is $\BQP$-complete.  Assuming widely believed separations between complexity classes, our results provide an example of 
 noise-induced quantum advantage: the problem can be solved efficiently only on a quantum computer and only
 if the problem is noisy.
 Here we only consider noise in the problem itself and assume fault-tolerant quantum computation with no logical errors.
 \end{abstract}

\section{Introduction}

Noise is usually considered an obstacle to a computational quantum advantage.
Protecting qubits against hardware noise and implementing accurate quantum gates
require error correction, which incurs a substantial overhead.
Here we investigate a different role for noise. We assume that 
the quantum computer is fault-tolerant and effectively noise-free.
Instead, we apply noise in the form of random perturbations
to the problem  being solved. Such perturbations can model uncertainty in the input data or in some physical parameters.
We study the worst-case computational complexity of the problem with and without noise.

The use of noise in the analysis of algorithms has a long fruitful history.
For example, smoothed analysis of Spielman and Teng  studies the expected runtime of an algorithm after small random
perturbations of its  input~\cite{spielman2009smoothed}.  It was shown that
the simplex algorithm for solving linear programs  has polynomial smoothed
complexity despite its exponential worst-case runtime~\cite{goldfarb1983worst,spielman2004smoothed}.
Another example is classical simulation of quantum circuits.
While this problem is believed to be classically hard, several classes
of noisy quantum circuits with a constant noise rate per gate
admit polynomial-time classical simulation
algorithms~\cite{aharonov2023polynomial,schuster2024polynomial,gonzalezgarcia2025pauli}.
Closer to the topic of our work, Braverman, Grigo, and  Rojas studied the problem of computing invariant probability measures
for classical discrete-time dynamical systems~\cite{braverman2012noise}. It was shown that  the noise-free version of this problem is 
undecidable,
while noise in the form of random perturbations added to the dynamics makes
the  invariant measure efficiently computable.

In all examples above, noise helps classical algorithms. 
A natural next question is whether  noise can help
quantum algorithms to outperform classical ones. 
More precisely, we seek a 
computational problem that  can be solved efficiently only on a quantum computer and only
if the problem is noisy.
Our main result shows that such noise-induced quantum advantage is indeed possible, conditioned on 
widely believed separations between complexity classes. Moreover, we exhibit such an advantage for a problem with potential practical applications  -- approximate solution 
of nonlinear differential equations. The noise-free and the noisy version of the problem correspond to solving
ordinary and stochastic differential equations respectively.
In both cases, our goal is to approximate an observable function evaluated at the solution of the equation and, in the presence of noise, averaged over noise realizations.

We first define the noise-free problem.
Consider an ordinary differential equation (ODE) 
\be
\label{ODE_eq1}
\frac{dX(t)}{dt} = f(X(t)), \qquad X(0)=Y,
\ee
where $t\in [0,T]$ is the evolution time,  
$X(t)\in \RR^N$ is a state vector, $Y\in \RR^N$ is the initial condition, 
and $f\, : \, \RR^N \to \RR^N$ is a smooth map
that we call  the {\em drift function}. Our goal is to estimate a scalar 
property of the final state vector $X(T)$ encapsulated by an {\em observable}
$u_0:\RR^N\to\RR$. 
For example, an observable $u_0(x)=x_i$
tracks only  the $i$-th  coordinate of the state vector.

Below we fix a  class $\calD$ of drift functions and a class $\calO$ of observables.
All our problems are defined relative to these  classes. 
For each problem instance we pick some functions  $f\in \calD$, $u_0\in \calO$, and the initial state vector $Y$, all  with the same state space dimension $N$. 
We  write $X(\cdot)$ for the trajectory $(X(t))_{0\le t\le T}$.
Our noise-free problem, which we call APX-ODE for approximation of ODE observables, is defined as follows.
\begin{problem}[\bf APX-ODE]
Given a  drift function $f\in \calD$,
an observable  $u_0 \in \calO$, 
an initial condition $Y$, a final time $T\ge 0$, and an error tolerance
$\epsilon>0$, approximate $u_0(X(T))$ within additive error $\epsilon$. Here
$X(\cdot)$ solves the ODE Eq.~(\ref{ODE_eq1}).
\end{problem}
The class of drift functions  considered below ensures that
the problem is well-posed, that is, 
the ODE admits a unique solution for any initial condition  and any evolution time.

The noisy version of APX-ODE is defined by adding Gaussian noise to the equation of motion and to the initial condition.
Let $w(t)\in\RR$ be a one-dimensional  {\em Wiener process}~\cite{oksendal2013stochastic}:
a random continuous path starting at $w(0)=0$
such that for all $0\le s<t$ the  increment $w(t)-w(s)$ 
is a Gaussian variable with zero mean 
and variance $t-s$. Increments corresponding to disjoint time intervals are mutually independent. 
Let $W(t)\in \RR^N$ be a vector of $N$ independent Wiener processes. 
A noisy version of the ODE Eq.~(\ref{ODE_eq1}) is a stochastic differential equation (SDE) 
\be
\label{SDE_eq1}
dX(t) = f(X(t))dt + \sqrt{q} \, dW(t), \qquad X(0)=Y+\sqrt{p}\, Z,
\ee
where $p,q>0$ are noise parameters and
$Z\in \RR^N$  is a vector of i.i.d. Gaussian variables with zero mean and variance one, 
 $Z_i\sim \calN(0,1)$. 
 Informally, the noise-free initial condition $Y$  is first  perturbed by a Gaussian noise to obtain
 $X(0)$. 
Time evolution 
over an interval $[t,t+dt]$ 
shifts  $X(t)$ by the drift term $f(X(t))dt$ and
applies an independent Gaussian kick to each component of $X(t)$
with mean zero and variance $q \, dt$.
We shall refer to the parameters $p$ and $q$ as the   initialization and Wiener noise rate respectively.
The two sources of noise are mutually independent. 
Our noisy problem, which we call APX-SDE for approximation of SDE observables,
 is defined as follows.  
\begin{problem}[\bf APX-SDE]
Given noise rates $0<p,q\le 1$,
a drift function $f\in \calD$,
an observable  $u_0 \in \calO$, 
a noise-free initial condition $Y$, a final time $T\ge 0$, and an error tolerance
$\epsilon>0$, approximate the expected value $\EE_{\mathrm{noise}} u_0(X(T))$ within additive error $\epsilon$.
Here $X(\cdot)$ solves the SDE Eq.~(\ref{SDE_eq1}).
The expected value  is taken over both Wiener noise and noise in the initial condition. 
\end{problem}
The classes of drift and observable functions  considered below ensure that the problem is well-posed, that is, the SDE admits a unique solution and the required expected value of the observable is finite
for any evolution time  and any noise-free initial condition.

\begin{figure}[H]
\centering
\includegraphics[width=0.6\linewidth]{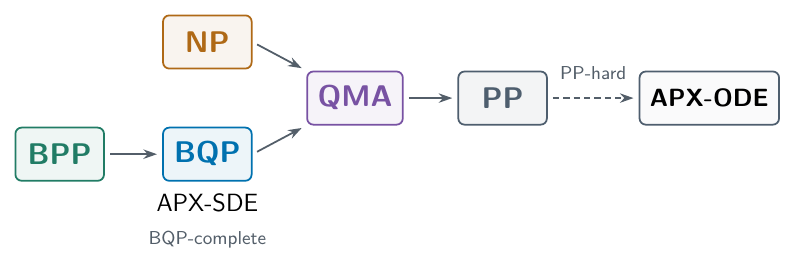}
\caption{Worst-case complexity of problems APX-ODE and APX-SDE.
Solid arrows denote inclusions between complexity classes, all believed to be strict.
APX-SDE is $\BQP$-complete in the parameter regime of Eq.~\eqref{parameter_regime}.
For the inclusion $\QMA\subseteq\PP$, see Ref.~\cite{marriott2005quantum}.
}
\label{fig:complexity-classes}
\end{figure}

We consider problem  instances with succinct classical descriptions of the drift function, observable, and initial condition. 
This succinct description has length  $\poly{(\log{N})}$ for $N$-dimensional problem instances. 
We call a classical or quantum  algorithm efficient if its runtime is polynomial in the input length, that is, polynomial in $\log{N}$. 
The precise input access model  is specified in Section~\ref{sec:input}.  Our main result can be informally stated as follows. 
\begin{theorem}[\bf informal]
\label{thm:informal}
There exist a class  of drift functions $\calD$ and a class of observables $\calO$
such that the following is true. 

\noindent
(i) The problem APX-SDE admits a quantum algorithm with the runtime
\be
\label{runtime_intro}
\poly{(T,\log{(N)}, \epsilon^{-1},p^{-1},q^{-1})} \exp{\left[ \frac{2\|Y\|^2}{p}\right] }.
\ee
The algorithm uses
$\poly{\bigl(T,\log{(N)},\log(\epsilon^{-1}),
             p^{-1},q^{-1},\|Y\|\bigr)}$
qubits, including ancillas.

\noindent
(ii) The problem APX-SDE is $\BQP$-hard.

\noindent
(iii) The problem APX-ODE  is $\PP$-hard. 
\end{theorem}
Recall that the class $\PP$ consists of decision problems that admit a polynomial-time
randomized algorithm that outputs the correct answer with probability strictly larger than $1/2$
for all problem instances~\cite{gill1977computational}.
Here the success probability may exceed $1/2$ by a margin
exponentially small in the input length.
Aaronson~\cite{aaronson2005quantum} showed that $\PP$ 
coincides with
$\PostBQP$ -- 
 the class of problems solvable with bounded error by uniform
families of polynomial-size quantum circuits with postselective measurements.
Figure~\ref{fig:complexity-classes} shows how $\PP$ relates
to other standard complexity classes.
The $\PP$-hardness result implies that APX-ODE lacks an efficient quantum algorithm
under the standard conjecture $\PP\ne \BQP$.
Similarly,  $\BQP$-hardness of APX-SDE implies that this problem
lacks an efficient classical algorithm,
under the standard conjecture $\BPP\ne \BQP$.
To prove both hardness results we  only consider restricted problem instances satisfying 
\be
\label{parameter_regime}
\|Y\|=O(1), \quad  p,q\ge \Omega(1/\log\log{N}),\quad T\le \poly{(\log{N})}, \quad  \epsilon\ge 1/\poly{(\log{N})}.
\ee
Here the conditions on $p$ and $q$ apply only to APX-SDE.
In this parameter regime, the quantum algorithm of part~(i) runs in time $\poly{(\log N)}$, despite the exponential factor in the runtime.
Thus, for the considered classes of drift functions and observables, noise-free observable estimation is $\PP$-hard, whereas noisy observable estimation is $\BQP$-complete.
Moreover, we use a simple direct sum construction to show that, after a minor change in the problem definition\footnote{The modified problem
is to approximate a pair of observables instead of a single observable.},
both hardness results can hold for the same family of problem instances.
In other words,  adding noise to $\PP$-hard instances of APX-ODE can give $\BQP$-complete instances of APX-SDE, or vice versa when noise is removed.
This provides a concrete example of noise-induced quantum advantage.

Let us now describe our class of drift functions.
To begin with, noise cannot drastically reduce the complexity
of observable estimation for linear drift functions.
More precisely, we shall use polynomial interpolation
to show that for linear drifts and bounded-degree
polynomial observables, APX-ODE reduces to APX-SDE
with constant overhead.
Thus an efficient algorithm for the noisy problem would
also solve the noise-free problem efficiently.
The next simplest case is quadratic drifts.
Our class of drift functions consists of homogeneous quadratic maps $f\, : \, \RR^N\to\RR^N$ such that
\be
\label{quadratic_drift}
f=(f_1,\ldots,f_N), \qquad f_i(x) = \sum_{j,k=1}^N c_{ijk} x_j x_k
\ee
with real coefficients $c_{ijk}=c_{ikj}$. The drift function  must 
satisfy a norm preservation condition
\be
\label{div_free_eq1}
\sum_{i=1}^N x_i f_i(x)=0
\ee
and a volume preservation (zero divergence) condition
\be
\label{div_free_eq2}
\sum_{i=1}^N \frac{\partial f_i(x)}{\partial x_i}=0.
\ee
Both conditions should hold
for all $x\in \RR^N$.  They imply that the ODE $dX(t)/dt=f(X(t))$ preserves the Euclidean norm of the state vector and preserves volume in the state space.
Indeed, the left-hand sides of Eqs.~(\ref{div_free_eq1},\ref{div_free_eq2}) give, respectively, one half of the time derivative of the squared norm $\|X(t)\|^2$ at $X(t)=x$ and the
logarithmic time derivative of an infinitesimal volume element transported by the dynamics at $X(t)=x$.
Norm preservation ensures that the ODE admits
a unique solution for all times and all initial conditions~\cite[Section~2.6]{teschl2012ordinary}.
These preservation laws often arise in fluid dynamics: Galerkin truncations of the incompressible Euler equation give norm- and volume-preserving homogeneous quadratic ODEs~\cite{lee1952statistical}.

We note that linear unitary dynamics obeys both norm- and volume-preservation. Informally,  these conditions give us "unitary-like" structure that 
a quantum algorithm can exploit. As discussed below, this structure allows us to 
represent the drift-induced evolution  as a unitary operator  in a certain infinite-dimensional Hilbert space
describing probability density functions.
Noise adds damping that allows us  to truncate this Hilbert space
with controlled error and efficiently simulate the projected finite-dimensional evolution.
Yet, the original  $N$-dimensional evolution described by the ODE Eq.~(\ref{ODE_eq1})
 is far from unitary, as it can change angles between state vectors. 
This property will be crucial for our $\PP$-hardness proof.

We say that the drift is $s$-sparse if the number of nonzero coefficients $c_{ijk}$ with any fixed index $i$ is at most $s$.
The drift is said to have $r$ channels\footnote{The term is motivated by nonlinear wave dynamics,
where the variables $X_i$ represent wave amplitudes.
A nonzero coefficient $c_{ijk}$ provides an interaction
channel through which input waves $j$ and $k$ can
generate an output wave $i$.} if the number of nonzero coefficients $c_{ijk}$ with any fixed indices $j,k$ is at most $r$.
Equivalently, if we view $c_{ijk}$ as an $N\times N^2$ matrix
with rows indexed by $i$ and columns indexed by ordered
pairs $(j,k)$, then each row has at most $s$ nonzero
entries and each column has at most $r$ nonzero entries.
Using the norm preservation  and the symmetry $c_{ijk}=c_{ikj}$ one can show that $r\le 2s$, see Section~\ref{sec:input}.
We say that the drift  has strength $J$ if 
\[
\max_i \sqrt{\sum_{j,k=1}^N c_{ijk}^2 }\le J.
\]
The parameters $s$ and $J$ are supplied explicitly as part of the input.
Our class of drift functions $\calD$  is defined
as the set of all quadratic maps
satisfying  Eqs.~(\ref{quadratic_drift},\ref{div_free_eq1},\ref{div_free_eq2}) and 
\be
\label{Js_bound}
s,J \le \poly{(\log{N})}.
\ee

A function $f\in \calD$ will be specified by
a pair of classical circuits of size $\poly{(\log N)}$ that, given an index $i\in [N]$,
output a
list of values and positions of all nonzero coefficients $c_{ijk}$. 
We specify the initial condition $Y\in \RR^N$ by a pair of classical circuits of size $\poly{(\log N)}$ that, given an index $i\in [N]$,
output $Y_i$ and a partial sum $\sum_{1\le j\le i} Y_j^2$ respectively. 
The class of observables $\calO$ consists of the monomials $u_0(x)=x_i$ and $u_0(x)=x_i x_j$, where $i,j\in[N]$ and $i=j$ is allowed. For APX-SDE, these observables measure the mean values and second moments of the coordinates of the final state vector. 
Our hardness results only use linear observables, $u_0(x)=x_i$.

The quantum algorithm claimed in  part~(i) of Theorem~\ref{thm:informal} 
has runtime scaling polynomially with $J$ and $s$. Under the bounds Eq.~(\ref{Js_bound}), this scaling is absorbed into the polynomial dependence on $\log N$.
The algorithm 
can also efficiently simulate 
quadratic drifts satisfying  Eqs.~(\ref{quadratic_drift},\ref{div_free_eq1},\ref{div_free_eq2}) and bounds
\be
\label{Jr_bound}
J,r\le \poly{(\log{N})}.
\ee
Thus the tensor of coefficients $c$ can be dense, as long as
the number of drift channels $r$ remains small.
However,
in this setting, the algorithm requires access to certain quantum oracles encoding the tensor $c$.
The runtime bound Eq.~(\ref{runtime_intro}) then bounds the number of gates and oracle queries in the algorithm.
In contrast, for any drift $f\in \calD$, all required oracles admit an efficient implementation by quantum circuits and we obtain
an end-to-end algorithm.

\subsection*{Related work and discussion}

Our quantum algorithm for APX-SDE is based on the linearize-and-project
strategy: nonlinear dynamics in a finite-dimensional space  is first converted into 
infinite-dimensional linear dynamics, then projected onto a finite-dimensional subspace
with a controlled projection error, 
and finally   approximated by a quantum circuit.  
This strategy is exemplified by the Carleman-based algorithm of Liu et al.~\cite{liu2021efficient}.
For dissipative ODEs  with   a sufficiently weak quadratic nonlinearity
and a sufficiently small norm of the initial condition,
this  leads to a quantum algorithm with the runtime
polynomial in $\log{N}$, $T$, and the inverse error 
\footnote{The algorithm of Ref.~\cite{liu2021efficient}prepares a normalized quantum state proportional to the
final state vector $X(T)$. The runtime scales polynomially with the inverse norm of $X(T)$. Our observable estimation problems do not require
normalizing $X(T)$.}~\cite{liu2021efficient}. 
Later work relaxed the dissipation condition of~\cite{liu2021efficient}  and extended the approach to other classes of 
systems~\cite{liu2023efficient,li2026efficientquantumsimulationnonlinear,wu2025quantum,WangJiaVeerapaneniDing2026,Jennings2025CarlemanNonlinear},
treated higher-order nonlinearity and improved the runtime scaling with the error tolerance~\cite{krovi2023improved,costa2025further,surana2024efficient}.
Other proposals used nonlinear quantum state
transformations~\cite{leyton2008quantum},
mean-field dynamics~\cite{lloyd2020quantum}, and linearization methods
based on Koopman operators~\cite{joseph2020koopman,
engel2021linear,novikau2025quantum,tanaka2023polynomial,barthe2023continuous,
jennings2026koopman}. The linearize-and-project approach can also be applied to nonlinear SDEs
using  the Feynman--Kac
formula or the Fokker--Planck equation~\cite{gnanasekaran2023stochastic,tennie2024fokkerplanck,jin2024fokkerplanck,alghassi2022variational,guseynov_local_volatility_kolmogorov_2025}.

While linearization methods are plentiful,
rigorous control of the  error introduced by the  projection step  remains a major challenge, especially for strongly nonlinear systems. 
Our work provides a rare example
of strongly nonlinear SDEs
where the linearize-and-project approach
yields an efficient quantum algorithm with rigorous performance guarantees. 
Our analysis combines several steps.
First, we rewrite the SDE in an expanding coordinate frame: the spatial unit grows with time, so a fixed point appears to move toward the origin.
In this expanding frame, the SDE acquires a linear damping term that pulls the rescaled state vector toward the origin and balances diffusive  broadening caused by Wiener noise.
The resulting linearized dynamics, the forward Kolmogorov equation, describes time evolution of probability density functions  in a basis of orthogonal polynomials.  In the expanding  frame, the Kolmogorov equation also acquires a damping term.
We prove that this damping 
 controls the growth of the coefficients of high-degree polynomials:
 the nonlinear drift can increase the degree, but high-degree coefficients  are damped more strongly.
 We quantify this competition and prove that retaining only polynomials of total degree at most $k$ throughout the evolution incurs an error in the desired expected value that decays as $\exp[-\Omega(\sqrt{k})]$, with a prefactor and decay rate independent of the dimension $N$.
Our quantum algorithm simulates the resulting finite-dimensional linear dynamics in the space of $N$-variate polynomials of total degree at most $k$.

Polynomial expansions similar to ours also appear in the analysis
of linear stochastic dynamics~\cite{vanneerven2005second}
and in constructions of quantum encodings of Fokker--Planck
operators~\cite{soize2025fkp}.
Other quantum algorithms work directly with observables:
shadow Hamiltonian simulation~\cite{somma2025shadow} and quantum
Koopman algorithms~\cite{jennings2026koopman} encode selected
observable values or expectation values in quantum amplitudes
and simulate their evolution.

This work builds on the quantum simulation framework for noisy dissipative nonlinear
dynamics  developed  by some of the present authors  in~\cite{bravyi2025quantum,bravyi2026quantum}.
Here we go beyond these earlier results in several respects.
First, we show that dissipation, which played a central role in the analysis of~\cite{bravyi2025quantum,bravyi2026quantum},
is unnecessary.  We also allow independent rates for initialization noise and Wiener noise.
Second, we obtain an exponential improvement in the qubit count of the quantum algorithm:
its dependence on inverse accuracy $1/\epsilon$ becomes polylogarithmic,
and its dependence on $\|Y\|^2/p$ becomes polynomial. This may be important for early fault-tolerant quantum computers
with a limited number of logical qubits. This improvement follows from a substantially stronger projection
error bound, 
decaying as $\exp[-\Omega(\sqrt{k})]$  instead of $\poly{(1/k)}$.
Third, 
we establish both an efficient quantum algorithm and
$\BQP$-hardness for homogeneous quadratic drifts.
The earlier $\BQP$-hardness result of~\cite{bravyi2025quantum}
applied to linear drifts and
linear observables, whose expectation values are unaffected by
the considered 
zero-mean additive noise.
Finally, we prove $\PP$-hardness of the noise-free
problem APX-ODE, establishing a complexity separation between noisy
and noise-free dynamics within the same class of homogeneous
quadratic drifts.

It was recognized early on that some nonlinear ODEs may be hard to solve even on a quantum computer~\cite{abrams1998nonlinear}.
One source of this hardness is the sensitivity of nonlinear dynamics to initial conditions:
the dynamics  can exponentially amplify small angles  between initial
states even if it is norm-preserving.
In nonlinear extensions of quantum mechanics, this
amplification can enable rapid discrimination of non-orthogonal
states and efficient solutions of $\NP$-complete
problems~\cite{abrams1998nonlinear,childs2016optimal}.
State-discrimination arguments have also been used to prove
that the cost of simulating nonlinear ordinary and partial differential equations
on a quantum computer can grow exponentially with the evolution time~\cite{liu2021efficient,brustle2025quantum,krovi26}.
Here we exploit a simple nonlinear amplifier
to prove $\PP$-hardness of APX-ODE.

\section{Technical overview}
\label{sec:methods}

This section sketches main ideas used in the proof of Theorem~\ref{thm:informal}.
We defer formal proofs of parts (i),(ii),(iii) of Theorem~\ref{thm:informal}
to Sections~\ref{sec:i},\ref{sec:ii},\ref{sec:iii} respectively.
We also  explain why nonlinearity is essential 
for the observed complexity separation between the noisy and noise-free problems, deferring the formal proof to Section~\ref{sec:ZNE}.

\subsection*{Quantum algorithm for APX-SDE}

Let $\pi_t \, : \, \RR^N \to \RR_{\ge 0}$ be the probability density function (PDF) describing  the state vector $X(t)$
solving the SDE Eq.~(\ref{SDE_eq1}). The probability is over Wiener and initialization noise.
By definition, the initial PDF is a Gaussian, $\pi_0=\calN(Y,pI)$.
Here $Y$ is the noise-free initial condition and $\calN(Y,C)$ denotes the $N$-variate Gaussian PDF
with mean vector $Y$ and covariance matrix $C$.
Wiener noise maps Gaussian PDFs to Gaussian PDFs
 increasing the variance by $qt$ without changing the mean.  Thus, in the absence of drift, one would have $\pi_t=\calN(Y,(p+qt)I)$. 
 
We remove the diffusive broadening  $p+qt$ 
by rewriting the SDE in an expanding coordinate frame. 
For each $t\ge0 $ define a time-dependent spatial scale
\[
\gamma(t)=\sqrt{p+qt}
\]
and its growth  rate
\[
\lambda(t)=\frac{\dot{\gamma}(t)}{\gamma(t)}=
\frac{q}{2(p+qt)}.
\]
We call this an expanding coordinate frame because one unit of distance in the rescaled coordinates corresponds to a distance $\gamma(t)$ in the original coordinates, which grows with time.
Define the {\em rescaled process} $\widetilde X(t)$ as 
\[
\widetilde X(t)=\frac{X(t)}{\gamma(t)},
\]
where $X(t)$ solves the SDE Eq.~(\ref{SDE_eq1}).
The product rule for differentiation  and quadratic homogeneity of $f$ show that
the SDE Eq.~(\ref{SDE_eq1}) is equivalent to
\[
 d\widetilde X(t)
 =\Bigl[
   \underbrace{-\lambda(t)\widetilde X(t)}_{\text{damping}}
   +\underbrace{\gamma(t)\,f(\widetilde X(t))}_{\text{rescaled drift}}
  \Bigr]dt
  +\underbrace{ \sqrt{2\lambda(t)}\,dW(t)}_{\text{rescaled Wiener noise}}
\]
with $t\in [0,T]$. Thus the growing spatial unit produces a linear damping
term $-\lambda(t)\widetilde X(t)\,dt$ that pulls the rescaled process toward the origin.
The function $\lambda(t)$ can be considered as the damping rate.
The original observable is recovered by evaluating
$u_0(\gamma(T)\,\widetilde X(T))$. The rescaled SDE has  the  initial condition 
\[
\widetilde X(0)=\frac{Y}{\sqrt p}+Z, \qquad Z\sim \calN(0,I).
\]
Let $\widetilde\pi_t(x)$ be the PDF describing the rescaled process  $\widetilde X(t)$.
Its time evolution
 is governed by the forward Kolmogorov equation,
also known as the Fokker--Planck equation,
\be
\label{overview_KE}
 \frac{\partial\widetilde\pi_t(x)}{\partial t}
 =\lambda(t)
   \Bigl[
     \underbrace{\Delta\widetilde\pi_t(x)}_{\substack{\text{rescaled}\\\text{Wiener}\\\text{noise}}}
     +\underbrace{\nabla\cdot\bigl(x\widetilde\pi_t(x)\bigr)}_{\text{damping}}
   \Bigr]
   -\underbrace{\gamma(t)\,\nabla\cdot\bigl(f(x)\widetilde\pi_t(x)\bigr)}_{\text{rescaled drift}}
\ee
with initial condition
\be
\label{overview_initial}
 \widetilde\pi_0=\calN\!\left(\frac{Y}{\sqrt p},I\right).
\ee
Here $\Delta=\sum_{i=1}^N\partial^2/\partial x_i^2$
is the Laplacian, 
$\nabla=(\partial/\partial x_1,\ldots, \partial/\partial x_N)$ is the gradient.
The main advantage of describing the evolution through the Kolmogorov equation 
is that this equation is linear in the unknown function
$\widetilde\pi_t$, even though $f$ is quadratic. This is the linearization step in the
linearize-and-project framework.

The key implication of the norm- and volume-preservation conditions is that 
the drift term in the Kolmogorov equation vanishes for any zero-mean isotropic Gaussian PDF.
Indeed, if $\mu=\calN(0,wI)$, then $f(x)$ is orthogonal to $\nabla\mu(x)$ since $x\cdot f(x)=0$
and $\nabla \cdot f(x)=0$ due to volume-preservation. 
The noise plus damping term in the Kolmogorov equation vanishes for the standard Gaussian
\[
\mu(x)= \frac{e^{-\|x\|^2/2}}{(2\pi)^{N/2}}.
\]
As a consequence, the standard Gaussian $\mu(x)$ is a stationary PDF
 for the Kolmogorov equation Eq.~(\ref{overview_KE})
for any norm- and volume-preserving drift $f$. 
This was the main motivation for considering the expanding coordinate frame: in this frame
the damping term pulling the state towards the origin exactly compensates the diffusive broadening due to noise.

In the special case $Y=0$, the standard Gaussian $\mu(x)$ also satisfies  the initial condition Eq.~(\ref{overview_initial}),
meaning that $\widetilde\pi_t(x)=\mu(x)$ for all $t\ge0$ solves the Kolmogorov equation.
Thus the expected value of the observable functions $u_0(x)=x_i$ and $u_0(x)=x_ix_j$ 
to be estimated in APX-SDE 
is given by expected value over the standard Gaussian PDF (after the rescaling) which gives
\be
\label{overview_ubar}
\bar{u}=
\EE_{\mathrm{noise}} u_0(X(T)) =
\EE_{x\sim \calN(0,(p+qT)I)}\; u_0(x)=
 \left\{
\begin{array}{rcl}
0 &\mbox{if} & u_0(x)=x_i\\
(p+qT)\delta_{i,j} & \mbox{if} & u_0(x)=x_i x_j\\
\end{array}
\right.
\ee
The quantity $\bar{u}$ is the expected value to be computed in APX-SDE for the special case $Y=0$.

To  motivate what comes next, consider first the case $N=1$ and $f=0$.
Then the solution of the Kolmogorov equation is
\[
 \widetilde\pi_t
 =\calN\!\left(\frac{Y}{\gamma(t)},I\right).
\]
Thus   $ \widetilde\pi_t(x)$ approaches the standard Gaussian $\mu(x)$
in the limit $t\to \infty$.
Consider the expansion
\[
\begin{aligned}
 \widetilde\pi_t(x)
 &=\mu(x)\exp\!\left(
       \frac{Yx}{\gamma(t)}-\frac{Y^2}{2\gamma^2(t)}
                    \right)\\
 &=\mu(x)\left[
      1+\frac{Y}{\gamma(t)}x
       +\frac{Y^2}{2\gamma^2(t)}(x^2-1)+\cdots
                    \right].
\end{aligned}
\]
The polynomials in $x$ appearing in this expansion are Hermite
polynomials. With our normalization, the first three are
$H_0(x)=1$, $H_1(x)=x$, and
$H_2(x)=(x^2-1)/\sqrt2$. The Hermite polynomials $H_n$ are orthonormal with respect to the Gaussian measure $\mu(x)dx$.
These polynomials also have a direct dynamical meaning.
For every $n\geq0$,
\[
 \frac{d^2}{dx^2}\bigl(\mu(x)H_n(x)\bigr)
 +\frac{d}{dx}\bigl(x\mu(x)H_n(x)\bigr)
 =-n\mu(x)H_n(x).
\]
Here the two terms on the left-hand side correspond to 
the terms  $\Delta\widetilde\pi_t(x)$
and $\nabla\cdot\bigl(x\widetilde\pi_t(x)\bigr)$ respectively in the Kolmogorov equation
Eq.~(\ref{overview_KE}) with $N=1$, $f=0$, and ignoring the  factor $\lambda(t)$.
Thus each component $\mu(x) H_n(x)$ evolves independently
under the combined damping and Wiener noise, retaining
its shape while its coefficient decays at rate
$n\lambda(t)$.
Higher-degree components therefore decay faster.
Gaussian times Hermite polynomials play a role analogous
to Fourier modes for ordinary diffusion.

In $N$ dimensions, the corresponding Hermite polynomials are products
of the one-dimensional polynomials $H_n(x)$, and their decay rates
are proportional to the total Hermite degree.
The nonlinear drift can  change the Hermite degree by $\pm 1$,
 while damping
and Wiener noise continue to suppress high-degree components.
This competition motivates the Hermite expansion considered below
and the subsequent projection onto low degrees.

In the general case, we   represent the PDF $\widetilde\pi_t(x)$ as the standard Gaussian $\mu(x)$  times a multiplicative correction
function expanded in the basis of $N$-variate Hermite polynomials,
\be
\label{overview_hermite_expansion}
 \widetilde\pi_t(x)
 =\mu(x)
  \left[
    1+\sum_{\substack{\mathbf m\in\ZZ_{\geq0}^N\\\mathbf m\ne\mathbf 0}}
       \psi_{\mathbf m}(t)H_{\mathbf m}(x)
  \right].
\ee
Here $\mathbf m=(m_1,\ldots,m_N)$ has nonnegative integer
entries, $\psi_{\mathbf m}(t)$ are real coefficients, 
and  the multivariate Hermite polynomials are defined by
\[
 H_{\mathbf m}(x)=\prod_{i=1}^N H_{m_i}(x_i)
\]
and are orthonormal with respect to the Gaussian measure
$\mu(x)\,dx$.
We will show that, for every $t\in[0,T]$, the Hermite expansion
Eq.~(\ref{overview_hermite_expansion}) converges absolutely
for every $x\in\RR^N$ and uniformly on compact subsets of $\RR^N$.

We associate each polynomial $H_{\mathbf m}$ with a basis
state $|m_1,\ldots,m_N\ra$ of $N$ quantum harmonic oscillators,
with $m_i$ particles in oscillator $i$.
Equivalently, $H_{\mathbf m}(x)$
has degree $m_i$ in the variable $x_i$.
The expansion coefficients in Eq.~(\ref{overview_hermite_expansion}) define a vector 
\[
 |\psi(t)\ra
 =\sum_{\substack{\mathbf m\in\ZZ_{\geq0}^N\\\mathbf m\ne\mathbf 0}}
   \psi_{\mathbf m}(t)|m_1,\ldots,m_N\ra,
\]
whose norm is finite
but need not equal one.
By orthonormality of the Hermite polynomials, the desired
expected value is
\be
\label{overview_inner_product}
\begin{aligned}
 \EE_{\mathrm{noise}}u_0(X(T))
 &=\int_{\RR^N} dx\,\widetilde\pi_T(x)\,
       u_0(\gamma(T)\,x)\\
 &=\bar u+\la\psi_{\mathrm{out}}|\psi(T)\ra,
\end{aligned}
\ee
where $\bar u$ is the expected value in the special case $Y=0$ defined
in Eq.~(\ref{overview_ubar}) and
$|\psi_{\mathrm{out}}\ra$ consists of the Hermite
coefficients of
$u_0(\gamma(T)x)-\bar u$.
Thus $|\psi(0)\ra$ encodes the Gaussian initial PDF
$ \widetilde\pi_0=\calN\!\left(\frac{Y}{\sqrt p},I\right)$
while $|\psi_{\mathrm{out}}\ra$ encodes the observable.
Since our observables have degree at most two,
the readout vector is supported on states with at most
two particles.

Time evolution of $|\psi(t)\ra$ is governed by
the second-quantized version of the Kolmogorov equation
Eq.~(\ref{overview_KE}).
We shall express it in terms of 
the ladder operators $a_i^\dagger$ and $a_i$ that create and annihilate a particle
in oscillator $i$ respectively, such that 
\[
a_i |m_1,\ldots,m_i,\ldots, m_N\ra = \left\{
\begin{array}{rcl}
\sqrt{m_i} |m_1,\ldots,m_i-1,\ldots, m_N\ra &\mbox{if} & m_i\ge 1,\\
0 && \mbox{else}.\\
\end{array}
\right.
\]
The total Hermite degree is measured by the particle number operator 
\[
A=\sum_{i=1}^N a_i^\dagger a_i
\]
which is diagonal in the occupation basis $|m_1,\ldots,m_N\ra$
with eigenvalues  $\sum_{i=1}^N m_i$.
The second-quantized Kolmogorov equation  has the form
\be
\label{overview_second_quantized_KE}
 \frac{d}{dt}|\psi(t)\ra
 =K(t)|\psi(t)\ra,
 \qquad
 K(t)=-\lambda(t)A+\gamma(t)C,
\ee
where
\[
  C=
 \sum_{i,j,k=1}^N c_{ijk}
 \left(
   a_i^\dagger a_j a_k
   -a_k^\dagger a_j^\dagger a_i
 \right).
\]
Here the term $-\lambda(t)A$ describes evolution due to damping and
Wiener noise, whereas $\gamma(t)C$ describes evolution under the
rescaled drift.
We call $K(t)$ the \emph{Kolmogorian}.
The above expression for $C$ holds only for  norm- and volume-preserving quadratic drifts.
The matrix of $C$ in the occupation basis is real and skew-symmetric.
Hence the evolution generated by $\gamma(t)C$
is unitary.
Furthermore, $C$ couples only sectors whose total particle numbers differ
by one.
The term $-\lambda(t)A$ damps the $n$-particle sector at rate
$n\lambda(t)$, suppressing components of high Hermite degree (large number of particles).

At this point we already have a typical quantum simulation setup: initialization in a 
simple initial state, unitary time evolution with an extra damping term, and a readout. 
The main technical challenge is that this evolution occurs in an infinite-dimensional Hilbert space,
 it is governed by unbounded operators, and it does not preserve the particle number.
A priori, it is not even clear that the considered time evolution is well-defined. 
 
 We address all these challenges in the 
 projection step of linearize-and-project.  
We first obtain a finite-dimensional evolution by imposing a cutoff on the 
total particle number (i.e. the total Hermite degree). Given an integer $k\ge2$,
let $\Pi_k$ project onto the subspace spanned by occupation
states $|m_1,\ldots,m_N\ra$ with $1\leq\sum_{i=1}^N m_i\leq k$.
We define the projected Kolmogorian
\[
 K_k(t)=\Pi_kK(t)\Pi_k
\]
and consider the projected evolution
\[
 \frac{d}{dt}|\psi_k(t)\ra=K_k(t)|\psi_k(t)\ra,
 \qquad
 |\psi_k(0)\ra=\Pi_k|\psi(0)\ra.
\]
This is a finite system of linear differential equations
and therefore has a unique solution.
It gives an approximation
\[
 v_k=\bar u+\la\psi_{\mathrm{out}}|\psi_k(T)\ra
\]
to the desired expected value.

The main question is how large the cutoff  $k$ must be to achieve
the required approximation error.
The drift can move amplitudes toward higher particle numbers,
while damping becomes stronger as the particle number grows.
Our analysis quantifies this competition.
We prove that the projected evolutions converge to
$|\psi(t)\ra$ and that the error in the expected value
decays as $\exp[-\Omega(\sqrt{k})]$, with an explicit
prefactor and explicit dependence on the problem parameters.
This  analysis serves two purposes: it demonstrates that the 
infinite-dimensional evolution in Eq.~(\ref{overview_second_quantized_KE})
can be defined as the $k\to \infty$ limit of the projected evolutions 
and determines the cutoff $k$ needed for the quantum algorithm to achieve the desired error tolerance. 
More precisely, it suffices to choose
\[
 k=\poly{(T,J,s,q^{-1},\|Y\|^2/p,\log(\epsilon^{-1}))}.
\]
Importantly, the cutoff  has no direct dependence on the dimension $N$.

Our algorithm simulates the projected Kolmogorov equation. The projected subspace can be expressed using $O(k\log N)$ qubits.
Indeed,
an occupation state $|m_1,\ldots,m_N\ra$ with $\sum_{i=1}^N m_i\leq k$
can be encoded
by a sorted list of oscillator indices $i$ with $m_i\ne 0$, with repetitions
representing multiple occupancy and empty entries providing
padding, using $O(k\log N)$ bits.

The algorithm 
consists of three steps.
First, we prepare the normalized initial vector
$|\psi_k(0)\ra/\|\psi_k(0)\|$.
The initial Gaussian PDF  $\widetilde\pi_0=\calN\!\left(\frac{Y}{\sqrt p},I\right)$
has explicit Hermite coefficients
\[
 \psi_{\mathbf m}(0)
 =\prod_{i=1}^N
   \frac{(Y_i/\sqrt p)^{m_i}}{\sqrt{m_i!}},
\]
which allow efficient state preparation starting from the classical
circuits specifying $Y$.
The initial vector has norm
\[
 \|\psi_k(0)\|\le 
 \|\psi(0)\|=\sqrt{\exp(\|Y\|^2/p)-1}.
\]
Although we prepare a normalized version of $|\psi_k(0)\ra$,
the final estimate of the observable 
must restore the normalization factor $\|\psi_k(0)\|$.
When this factor is large, it amplifies the measurement error,
requiring more repetitions of the Hadamard test.
This explains the exponential dependence on $\|Y\|^2/p$
in the runtime of our algorithm.

Second, we simulate  the projected evolution generated by
$K_k(t)$ using the linear-combination-of-Hamiltonian-simulations
 framework~\cite{an2023linear,an2026quantum},
with the improved construction of Low and
Somma~\cite{low2025optimal}.
This method constructs a unitary circuit on the data register
and additional ancilla qubits.
A designated block of this unitary approximates the projected
evolution from time $0$ to time $T$, up to a known normalization
factor.
The sparsity of the drift and the particle-number cutoff
allow the block encodings needed for this simulation
to be implemented efficiently using our input access model
for the drift function $f$.

Third, we estimate the inner product that determines the desired observable
using
Hadamard tests.
For our observable class, the normalized readout vector
$|\psi_{\mathrm{out}}\ra/\|\psi_{\mathrm{out}}\|$
is a single occupation basis state with one or two particles
for $u_0(x)=x_i$ or $u_0(x)=x_ix_j$ respectively.
The Hadamard tests estimate the transition amplitude from
the normalized initial vector to the normalized readout
vector under the simulation circuit.
Multiplying by the known block encoding normalization and the norms
$\|\psi_k(0)\|$ and $\|\psi_{\mathrm{out}}\|$, then adding
$\bar u$, gives an estimate of $v_k$.

We choose the cutoff $k$ and the accuracies of state preparation,
simulation, and measurement so that the combined error is at
most $\epsilon$ with probability at least $2/3$.
This gives the desired approximation to
${\mathbb E}_{\mathrm{noise}}u_0(X(T))$ and solves APX-SDE.

\subsection*{BQP-hardness of APX-SDE}

Let $U$ be a quantum circuit
on $n$  qubits with $\ell\le poly(n)$ gates. We use only Toffoli and Hadamard gates.
Define the acceptance probability
\[
p_U =  \la 0^n|U^\dag (|0\ra\la 0|_{out} \otimes I_{else})U|0^n\ra.
\]
Here the projector $|0\ra\la 0|_{out}$ acts on some designated output qubit, say the first one,
and $I_{else}$ is the identity operator on all remaining qubits.
Thus $p_U$ is
the probability of measuring '0' on the output qubit upon executing $U$.
Approximating the acceptance probability $p_U$ with a small additive error is a canonical BQP-complete problem~\cite{kitaev2002classical}.
Thus it suffices to give a polynomial time reduction from this problem to APX-SDE.
We give a circuit-to-SDE map converting  $U$ to an instance of APX-SDE
  such that the
resulting expected value of the observable $\EE_{\mathrm{noise}} u_0(X(T))$
is simply related to the acceptance probability $p_U$.
The map consists of three steps.

\noindent
{\em (1) Circuit-to-Hamiltonian map.}
Instead of using the standard Feynman-Kitaev Hamiltonian~\cite{kitaev2002classical} encoding
computational history of a quantum circuit in its ground state,
we chose an alternative circuit-to-Hamiltonian
map proposed by  Wocjan and Zhang~\cite{WocjanZhang}.
It converts the input circuit  $U$
 to  a sparse Hamiltonian $H\in \CC^{D\times D}$ with $D\propto \ell 2^n$
 such that the acceptance probability $p_U$ is encoded
in the probability distribution obtained by measuring an eigenvalue of $H$ on the initial basis state $|0\ra\in \CC^D$.
In particular, any measured eigenvalue of $H$ is labelled as even or odd and the probability of measuring
an even eigenvalue  coincides with $p_U$.

\noindent
{\em (2) random-time Hamiltonian simulation.}
We show that  the acceptance  probability $p_U$
 can be efficiently estimated
by simulating time evolution under the Wocjan-Zhang Hamiltonian $H$ with a random evolution time.
More precisely, consider a mean value
\[
M_U(\mu,\sigma)=
\EE_{\tau \sim \calN(\mu,\sigma^2)} \la 0|e^{-i\tau H}|0\ra.
\]
Here $\tau$ is Gaussian with mean $\mu$ and variance $\sigma^2$.
The role of the random evolution time is to implement a spectral filter: after averaging over $\tau$, the even and odd eigenvalue sectors of $H$ acquire different weights. Since the Wocjan--Zhang construction encodes the acceptance probability $p_U$ as the total spectral weight of the even sector in the initial state $|0\ra$, the mean value $M_U(\mu,\sigma)$
contains enough information to estimate $p_U$.
More precisely, we choose $\mu\propto  \ell$ and $\sigma \propto \ell/\sqrt{\log{\ell}}$, where $\ell$ is the number of gates in $U$.
For this choice of parameters, we prove that
$M_U(\mu,\sigma)=\alpha + \beta  p_U$ for certain easy-to-compute coefficients $\alpha$ and $\beta$ such that 
$|\beta|=\Omega(\sqrt{\log{\ell}}/\ell)$.

\noindent
{\em (3) Nonlinearization.} Here we perform linearization in reverse: we convert a linear time evolution under the Wocjan-Zhang Hamiltonian $H$
to a quadratic SDE of the type considered in APX-SDE.
To this end we  introduce one  extra variable called a catalyst
whose time evolution is governed only by  Wiener
noise and noise in the initial condition. In addition, we  have $D$ data variables used to simulate time evolution under $H$.
The total number of variables is $N=1+D$.
Here we only need real data variables since step~(1) produces a Hamiltonian $H$ with purely imaginary matrix elements such that 
$iH$ is a real skew-symmetric matrix.
We choose a quadratic 
norm- and volume-preserving
 drift $f\, : \, \RR^N\to \RR^N$ such that $f_1\equiv 0$ and the remaining components $f_2,\ldots,f_N$ couple the 
catalyst with  the data variables.
The equation of motion for the catalyst $X_1(t)$ can be integrated explicitly since it is linear and it is decoupled from all other variables.
For any fixed catalyst trajectory, the mean of the data variables follows a deterministic 
Hamiltonian evolution, since their  initialization and Wiener noise have zero mean (and since the noise affecting data variables is independent
from the noise affecting the catalyst).
The effective evolution time for the data variables  is proportional to $\int_0^T X_1(t)\,dt$, which is Gaussian because the catalyst follows a Gaussian process.
Thus the considered quadratic SDE can simulate linear time evolution under $H$ for a random evolution time.
The evolution time is Gaussian, as required for step~(2).
We choose a linear observable $u_0(x)=x_2$ and the  noise-free initial condition $Y=(1,1,0,\ldots,0)$
such that the mean value $\EE_{\mathrm{noise}}u_0(X(T))$ coincides with the mean value $M_U(\mu,\sigma)$,
defined at step~2.

\subsection*{$\PP$-hardness of APX-ODE}

To prove part (iii) we consider  the
majority problem: given a Boolean function $F:\{0,1\}^n\to\{0,1\}$ specified by a circuit of size $\operatorname{poly}(n)$, decide whether $F$ accepts more than half of its inputs. 
This is a canonical $\PP$-complete problem. Thus it suffices to give a polynomial time reduction from the majority problem to APX-ODE.

The key idea is that a nonlinear dynamics can be used to exponentially amplify small signals.
A simple example is  a ball balanced at the top of a hill separating two valleys. Suppose the ball is subject
to a  time-dependent force which plays the role of a signal.  If the force is exactly zero,
the ball stays at the top forever.  However, even a tiny nonzero force
can start a motion that accelerates away from the top
until the ball lands in one of the two valleys, depending on the direction of the force.

We construct a quadratic norm- and volume-preserving ODE
with a constant number of variables that serves as an amplifier in the above example.
One of these variables represents the signal to be amplified.
Norm and volume preservation is compatible with the amplification: 
nearby state vectors can separate exponentially with time without changing their norm. Likewise,
expansion in one direction can be balanced by contraction in another, so that volumes are preserved.
 A designated readout variable records the direction in which the amplifier moves away from the initial state.
The amplifier only needs time  logarithmic  in the inverse magnitude of the input signal 
 to resolve its sign.

The remaining task is to generate a signal whose sign encodes solution of the majority problem.
To this end we construct an auxiliary sparse, norm-preserving linear ODE whose designated coordinate is proportional to the gap $\sum_{x\in\{0,1\}^n}  (2F(x)-1)$,
with a time-dependent proportionality factor,
which is 
positive for all  times $0<t\le T$.
The resulting signal is therefore positive for YES-instances and negative for NO-instances of the majority problem\footnote{We modify the input  instance of the majority problem such that  the gap $\sum_{x\in\{0,1\}^n}  (2F(x)-1)$ is never zero.},
although its magnitude can be exponentially small.
As in the  $\BQP$-hardness construction, a constant catalyst variable turns this linear ODE into a homogeneous quadratic one. 

We feed this exponentially small signal into the amplifier and fine-tune all parameters.
Starting from an instance of the majority problem with an $n$-bit Boolean function,
we obtain an instance of APX-ODE with  $N=O(n2^n)$ variables,  a linear observable $u_0(x)=x_i$,  evolution time $T=O(n^2)=O((\log N)^2)$, with constant drift strength $J$ and drift sparsity $s$. 
The final observable value $u_0(X(T))$ is at least $1/2$ for YES-instances and at most $-1/2$ for NO-instances. Thus estimating 
the observable  to any fixed additive error below $1/2$ 
determines the answer of the majority problem. We emphasize that the resulting ODE has time-independent coefficients, even though our
informal sketch of the construction may suggest otherwise.

\subsection*{Why nonlinearity is essential}

Suppose the drift function $f\, : \, \RR^N\to \RR^N$ is linear and the observable $u_0\, : \, \RR^N\to \RR$ is a polynomial of bounded degree.
We do not assume that $f$ obeys the norm- and volume-preservation conditions.
We claim that an efficient algorithm for APX-SDE would imply an efficient algorithm for APX-ODE.
Thus linear drifts cannot exhibit the claimed complexity separation between noisy and noise-free problems.
Indeed, let $X_{p}(t)\in \RR^N$ be a state vector solving the SDE Eq.~(\ref{SDE_eq1})
with noise rates $p=q$. Linearity of $f$ gives
$X_p(t)=X_0(t) + \sqrt{p} \xi(t)$, where $X_0(t)$ solves the linear ODE $dX_0(t)/dt=f(X_0(t))$ and
$\xi(t)$ is a zero-mean Gaussian process that accounts
for the initialization and Wiener noise.
Furthermore, the distribution of $\xi(t)$ does not depend on $p$.
For a fixed noise realization, the final observable value $u_0(X_p(T))$ 
is therefore a bounded degree polynomial in $\sqrt{p}$.
Consider a function $v(p)= {\mathbb E}_{\mathrm{noise}}\; u_0(X_p(T))$.
By definition, $v(p)$ with $p>0$ and $v(0)$ are the quantities to be approximated in APX-SDE 
and APX-ODE respectively. 
Since $\xi(T)$ is a zero-mean Gaussian vector, all
its odd-degree moments vanish. Thus $v(p)$ is a
bounded degree polynomial in $p$.
Let $D$ be an upper bound on the degree of $v(p)$.
Estimating $v(p)$ at $D+1$ fixed positive noise rates,
say $p=j/(D+1)$ for $j=1,\ldots,D+1$, allows us to
extrapolate to the zero-noise value $v(0)$.
Since $D=O(1)$, this requires only a constant number
of estimates and amplifies their errors by at most
a constant factor.
Thus, calling a subroutine solving APX-SDE $D+1$ times is enough to solve APX-ODE.
For a formal statement see Lemma~\ref{lem:linear-noise} in Section~\ref{sec:ZNE}.
We note that a similar zero noise extrapolation method is often used in quantum error mitigation~\cite{temme2017error}.

\section{Input data access models}
\label{sec:input}

The input to our problems APX-ODE and APX-SDE includes
the drift function, the
initial condition, the observable, and the scalar parameters.
We shall consider two models: the succinct input model
where   the drift function $f\, : \, \RR^N\to \RR^N$ and the initial condition $Y\in \RR^N$
are specified by classical circuits of size  $\poly{(\log{N})}$ 
and the oracle-based model where $f$ and $Y$
are specified by quantum oracles (unitary operators) on $\poly{(\log{N})}$  qubits.
Our quantum algorithm for APX-SDE only accesses $f$ and $Y$ via these oracles, as well as  their inverse and controlled versions.
The succinct input model allows us to implement all required oracles
 by quantum circuits of size $\poly{(\log{N})}$.
The  succinct input model will be used for sparse drifts satisfying $s\le \poly{(\log{N})}$
and the
oracle-based model will be used for dense drifts that only satisfy the bound on the number of drift channels
$r\le \poly{(\log{N})}$ without any restrictions on the sparsity $s$.

In both models the observable is specified by its type, $u_0(x)=x_i$ or
$u_0(x)=x_ix_j$, and the coordinate indices; $i=j$ is allowed.
The dimension $N$, drift parameters $s,r,J$,
noise rates $p,q$, final time $T$, and error tolerance $\epsilon$ are supplied
explicitly in binary with $\poly{(\log N)}$ bits. 
We assume $J,r,s>0$ since otherwise $f\equiv 0$ and the considered problems become trivial. 

We shall aggregate the drift coefficients $c_{ijk}$ into 
a matrix $c$ of size $N\times N^2$
with row indices $i\in [N]$ and columns indexed by ordered pairs of indices $j,k \in [N]$.
We use the lexicographic order for the column indices. 
For example, if $N=2$, the drift matrix is 
\[
c=\left[ \begin{array}{cccc}
c_{111} & c_{112} & c_{121} & c_{122}\\
c_{211} & c_{212} & c_{221} & c_{222}\\
\end{array} \right].
\]
Then
any row of $c$ has at most $s$ nonzeros and any column of $c$ has at most $r$ nonzeros,
where $s$ is the drift sparsity and $r$ is the number of drift channels.
Any row has Euclidean norm at most $J$, where $J$ is the drift strength.
The symmetry $c_{ijk}=c_{ikj}$, norm-preservation, and volume-preservation conditions
are promises that $c$ must satisfy. 
For future use, 
let us record  the coefficient-wise form of
 the norm- and volume-preservation, and  the proof of the bound $r\le 2s$ claimed in the introduction.
\begin{lemma}
\label{lemma:r_vs_s}
For any indices $i,j,k\in [N]$ one has
\be
\label{cyclic_symmetry}
c_{ijk} +c_{jki} + c_{kij}=0.
\ee
For any index $i\in[N]$ one has
\be
\label{volume_coefficients}
\sum_{j=1}^N c_{jji}=0 \quad \mbox{and} \quad 
\sum_{j=1}^N c_{ijj}=0.
\ee
Furthermore, any column of $c$ contains at most $2s$ nonzeros.
Thus we can assume wlog $r\le 2s$.
\end{lemma}
\begin{proof}
Norm-preservation and the symmetry $c_{ijk}=c_{ikj}$ give
\be
\label{cyclic_symmetry1}
0=x\cdot f(x)=\sum_{i,j,k=1}^N c_{ijk} x_i x_j x_k =\frac13  \sum_{i,j,k=1}^N (c_{ijk} +c_{jki} + c_{kij}) x_i x_j x_k
\ee
for all $x\in \RR^N$.
The quantity
$c_{ijk}+c_{jki}+c_{kij}$ is invariant under all
permutations of $i,j,k$ due to the symmetry  $c_{ijk}=c_{ikj}$.
Grouping terms in Eq.~(\ref{cyclic_symmetry1}) corresponding to the same monomial
and comparing coefficients of the distinct cubic
monomials gives Eq.~(\ref{cyclic_symmetry}).
Rewriting Eq.~(\ref{cyclic_symmetry}) as
 $c_{ijk}=-c_{jki}-c_{kij}$ shows that each nonzero entry in a given column $(j,k)$ originates from 
 a nonzero entry $c_{jki}$ in the $j$-th row or from a nonzero entry $c_{kij}$ in the $k$-th row, or from both.
 Since each row contains at most $s$ nonzeros, one gets $r\le 2s$.
 
Volume preservation and the symmetry $c_{ijk}=c_{ikj}$
give
\[
0=\nabla\cdot f(x)
=2\sum_{i=1}^N\left(\sum_{j=1}^N c_{jji}\right)x_i
\]
for all $x\in\RR^N$.
Comparing coefficients proves the first identity in
Eq.~(\ref{volume_coefficients}).
Setting $k=j$ in Eq.~(\ref{cyclic_symmetry}) gives
$c_{ijj}=-2c_{jji}$.
Summing over $j$ proves the second identity in Eq.~(\ref{volume_coefficients}).
\end{proof}

\subsection{Succinct input model}

Here we use the sparsity bound $s\le \poly{(\log{N})}$.
We specify $c$ by a classical circuit $\mathsf{DriftRow}$ of size $\poly{(\log{N})}$
that takes as input a row index $i\in [N]$
and outputs a pair of  length-$s$ arrays that contain positions and values of nonzero entries in the $i$-th row of $c$,
with the binary  representation of real numbers. 
If the row has less than $s$ nonzeros, the arrays are padded with the blank symbol.

The bound $r\le 2s$ and proof of Lemma~\ref{lemma:r_vs_s} show that the row-computing circuit  can be converted 
to a column-computing circuit   $\mathsf{DriftColumn}$  of size $\poly{(\log{N})}$
 that takes as input a column index $(j,k)$
and outputs a pair of  length-$2s$ arrays that contain positions and values of nonzero entries in this column,
possibly padded with the blank symbol if the number of nonzeros
in this column is less than $2s$.

The  initial condition $Y\in \RR^N$ is specified by two classical
circuits $\mathsf{InitSign}$ and $\mathsf{InitPrefix}$ of size $\poly{(\log{N})}$.
These circuits take as input an index $i\in[N]$ and return the sign of $Y_i$
and the binary representation of the prefix sum
\begin{equation}\label{input:prefix}
 \sum_{j=1}^iY_j^2.
\end{equation}
We can assume wlog that $Y\ne 0$.
Otherwise, APX-ODE has the trivial solution $X(t)\equiv 0$ and the observable value is zero.
APX-SDE with $Y=0$ can be solved analytically, see Section~\ref{sec:methods}.

\subsection{Oracle-based model}

Here we assume that the number of drift channels obeys $r\le \poly{(\log{N})}$
and do not impose any restrictions on the sparsity $s$.
We specify
$c$ by a pair of unitary operators $\mathsf{Val}_c$ and
$\mathsf{Pos}_c$ that determine values and positions
of nonzero coefficients $c_{ijk}$. We shall refer to them as the value and the position oracle respectively.
These oracles act on three index registers $\mathsf I$, $\mathsf J$, and $\mathsf K$
such that each index register has a Hilbert space 
$\operatorname{span}\{|0\rangle,|1\rangle,\ldots,|N\rangle\}$.
Here $0$ is a blank symbol that does not represent any tensor index. 
One can express  this Hilbert space using
$\lceil\log_2(N+1)\rceil$ qubits. 
The value and position oracles are unitary operators on
$\mathsf I$, $\mathsf J$, and $\mathsf K$, together with 
an ancillary register $\mathsf A$
of  $\poly{(\log{N})}$ qubits
initialized  in the all-zero state.
Their required actions are
\be
 \mathsf{Val}_c
 |i\rangle_{\mathsf I}|0\rangle_{\mathsf J}|0\rangle_{\mathsf K}|0\rangle_{\mathsf A}
 =\frac1J\sum_{j,k=1}^Nc_{ijk}
       |i\rangle_{\mathsf I}|j\rangle_{\mathsf J}|k\rangle_{\mathsf K}|0\rangle_{\mathsf A}
+|\mathsf{junk}_i\rangle_{\mathsf I\mathsf J\mathsf K\mathsf A},
       \label{input:val}
\ee
for all $i\in [N]$ and
\be
 \mathsf{Pos}_c
 |0\rangle_{\mathsf I}|j\rangle_{\mathsf J}|k\rangle_{\mathsf K}|0\rangle_{\mathsf A}
 =\frac1{\sqrt r}\sum_{i=1}^N\chi_{ijk}
       |i\rangle_{\mathsf I}|j\rangle_{\mathsf J}|k\rangle_{\mathsf K}|0\rangle_{\mathsf A}
+|\mathsf{junk}_{j,k}\rangle_{\mathsf I\mathsf J\mathsf K\mathsf A},
       \label{input:pos}
\ee
for all $j,k\in [N]$,
where 
\[
\chi_{ijk} = \left\{ \begin{array}{rcl}
1 &\mbox{if}& c_{ijk}\ne 0,\\
0 &\mbox{if}&  c_{ijk}=0. \\
\end{array}\right.
\]
We shall consider $\chi$ as a matrix of size $N\times N^2$ using the same convention as for $c$.
By assumption, any column of $c$ has at most $r$ nonzeros.
Hence any column of $\chi$ also has at most $r$ nonzeros.
Each junk vector must be orthogonal to the subspace
$(\CC^{N+1})^{\otimes 3}\otimes |0\ra_{\mathsf A}$,
but is otherwise arbitrary, provided that the two oracles are unitary.
The output of an oracle
with the register ${\mathsf A}$
orthogonal to $|0\ra$ corresponds
to raising a failure flag.
We also assume access to the inverses and controlled versions of the oracles.

The initial condition $Y\ne0$
is specified by its  norm $\|Y\|$, supplied
classically, and a unitary operator $\mathsf{Val}_Y$ 
acting on the index register $\mathsf I$ such that 
\begin{equation}\label{input:init}
\mathsf{Val}_Y
|0\rangle_{\mathsf I}
=
 \frac{1}{\|Y\|}\sum_{i=1}^N Y_i|i\rangle_{\mathsf I}.
\end{equation}

\subsection{Implementing the oracles in the succinct input model}

\begin{lemma}
\label{input:sparse-oracles}
Consider the succinct input model.
The oracles $\mathsf{Val}_c$, $\mathsf{Pos}_c$, and  $\mathsf{Val}_Y$ can be implemented 
with operator-norm error at most
$\delta\in(0,1/2)$ by quantum circuits using 
\begin{equation}\label{input:oracle-cost}
 \operatorname{poly}\bigl(\log N,\log(\delta^{-1})\bigr)
\end{equation}
quantum gates and ancillary qubits.
\end{lemma}
\begin{proof}
A classical circuit computing a Boolean function $F$ can be evaluated on a coherent superposition of inputs with polynomial
overhead. To do so, compute its intermediate bits into work
registers, copy the output, and reverse the computation to clear
the work registers. This implements a unitary operator
\[
 |z\rangle|b\rangle|0_{\mathrm{work}}\rangle
 \longmapsto
 |z\rangle|b\mathbin\oplus F(z)\rangle
 |0_{\mathrm{work}}\rangle.
\]
Below we implicitly use this implementation.
For $\mathsf{Pos}_c$ and $\mathsf{Val}_c$, all work
registers are included in the register $\mathsf A$.

\emph{Implementing $\mathsf{Pos}_c$.}
Consider a column index $(j,k)$ stored in $\mathsf J$ and $\mathsf K$.
Calling
$\mathsf{DriftColumn}$ on the input $(j,k)$
gives a list of row indices 
$i_1,\ldots,i_m$ for which $c_{ijk}\ne0$.
Here $m\le r$.
Since $r\le 2s\le\poly(\log N)$, this list has polynomial
length in $\log N$.
Conditioned on this list, 
prepare a work register in the normalized  state
\begin{equation}\label{input:channel-preparation}
 \frac1{\sqrt r}\sum_{a=1}^m|a\rangle
 +\sqrt{1-\frac mr}\,|0\rangle.
\end{equation}
If $a=0$,  leave the  register  $\mathsf I$ blank and
raise a failure flag in $\mathsf A$ (this gives the junk state output of the oracle).
For  $a\ne 0$,
write  $i_a$ into $\mathsf I$.
Since all row indices $i_1,\ldots,i_m$ are distinct, 
a reversible lookup can be used to uncompute the value of $a\in \{1,\ldots,m\}$ stored in the work  register
using the value of $i_a$ stored in $\mathsf I$. 
This returns the work register to $|0\ra$.
Finally, uncompute the 
list $i_1,\ldots,i_m$  using the retained column index $(j,k)$ in $\mathsf J$ and $\mathsf K$.

\emph{Implementing $\mathsf{Val}_c$.}
Consider a row index $i\in [N]$ stored in $\mathsf I$.
Calling  $\mathsf{DriftRow}$ on the input $i$ gives
a list 
\[
 (j_a,k_a,b_a),\qquad
 b_a=c_{i j_a k_a}\ne0,\qquad
 1\le a\le s_i\le s.
\]
Here $b_a$ is the $a$-th nonzero entry of the $i$-th row and $(j_a,k_a)$ is the column index of this entry. 
Since $s_i\le s\le\poly(\log N)$, this list has polynomial
length in $\log N$.
Conditioned on this list, prepare a work register
in the state
\begin{equation}\label{input:row-preparation}
|\varphi_i\ra=
 \frac1J\sum_{a=1}^{s_i}b_a|a\rangle
 +\sqrt{1-\frac{\sum_{a=1}^{s_i}b_a^2}{J^2}}\,|0\rangle.
\end{equation}
This is a normalized state because any row of $c$ has  norm
at most $J$.  
The state $|\varphi_i\ra$  has at most $s_i+1\le s+1=\poly(\log N)$
nonzero amplitudes, which can be computed from the list above.
A quantum state specified by its nonzero amplitudes and their
indices can be prepared with a number of gates polynomial
in its sparsity and number of qubits~\cite{gleinig2021efficient}.
Thus $|\varphi_i\ra$  can be prepared using
$\poly(\log N)$ gates.

For $a=0$, leave $\mathsf J$ and $\mathsf K$ blank and raise a
failure flag in $\mathsf A$  (this gives the junk state output of the oracle).
For $a\ne 0$, write $j_a$ into $\mathsf J$ and $k_a$ into $\mathsf K$. Since all  column indices  in the list are distinct,
a reversible lookup can be used to uncompute the value of $a\in \{1,\ldots,s_i\}$ stored in the work register
using the value  $(j_a,k_a)$ stored in $\mathsf J$ and $\mathsf K$.
This returns the work register to $|0\ra$.
Finally, uncompute the list $(j_a,k_a,b_a)$ using the retained row
index $i$ in $\mathsf I$.

\emph{Implementing $\mathsf{Val}_Y$.}
First, $\mathsf{InitPrefix}(N)$ supplies the squared norm
$\|Y\|^2$.
The prefix-sum circuit also gives the weight of any interval:
\[
 \sum_{i=a}^bY_i^2
 =\mathsf{InitPrefix}(b)-\mathsf{InitPrefix}(a-1),
\]
where $\mathsf{InitPrefix}(0)$ is defined to be zero.
These interval weights allow us to prepare
\[
 \frac1{\|Y\|}\sum_{i=1}^N|Y_i|\,|i\rangle
\]
using the Grover--Rudolph method~\cite{grover2002creating}.
Finally, use the circuit $\mathsf{InitSign}$
to insert the sign of $Y_i$.

\emph{Precision and cost.}
The lists have polynomial length in $\log N$, and all classical
computations above have polynomial cost in $\log N$.
Square roots, ratios, and rotation angles 
used in the auxiliary state preparations
can be computed
to the required precision with cost polynomial in
$\log N$ and $\log(\delta^{-1})$.
We choose the accuracy of each rotation so that the sum
of the gate errors is at most $\delta$.
\end{proof}

\section{Quantum algorithm for APX-SDE}
\label{sec:i}

Throughout this section, we assume $0<\epsilon\leq1$ without loss of generality
(if $\epsilon>1$, set $\epsilon=1$).
The main result of this section is the following.

\begin{theorem}\label{qa:main}
There is a quantum algorithm that takes as input an instance
of APX-SDE in the oracle-based input model of
Section~\ref{sec:input} and outputs a real number 
$\widehat v$ such that 
\[
\Pr\left[
 \left|\widehat v-
 {\mathbb E}_{\mathrm{noise}}u_0(X(T))\right|
 \leq\epsilon
\right]\geq\frac23
\]
using
\begin{equation}\label{qa:runtime}
 \poly\bigl(T,\log N,J,r,\epsilon^{-1},p^{-1},q^{-1}\bigr)
 \exp\!\left(\frac{2\|Y\|^2}{p}\right)
\end{equation}
elementary quantum gates and oracle queries. The algorithm uses
\begin{equation}\label{qa:qubits}
 \poly\bigl(T,\log N,J,r,\log(\epsilon^{-1}),
                   p^{-1},q^{-1},\|Y\|\bigr)
\end{equation}
qubits, including ancillas. 
\end{theorem}
Recall that $r$ is the number of drift channels. It can   be upper bounded as $r\le 2s$,
where $s$ is the drift sparsity, see Lemma~\ref{lemma:r_vs_s}.
In the succinct input model one has $s\le\poly{(\log N)}$ and
the required
oracles can be implemented efficiently using
Lemma~\ref{input:sparse-oracles}.
By definition, any drift function $f\in \calD$ obeys
$J,s\le\poly(\log N)$ and we obtain
 the runtime and qubit bounds claimed in
Theorem~\ref{thm:informal}.

\begin{figure}[p]
\centering
\begingroup
\definecolor{qaAnalysis}{RGB}{50,82,115}
\definecolor{qaQuantum}{RGB}{34,105,94}
\definecolor{qaArrow}{RGB}{85,92,102}
\newcommand{\qachartref}[2]{\hyperref[#2]{\textbf{#1~\ref*{#2}}}}
\begin{tikzpicture}[
  x=1cm,y=1cm,
  every node/.style={font=\fontsize{10}{12}\selectfont,align=center},
  result/.style={draw=qaAnalysis,fill=qaAnalysis!4,line width=.65pt,
    rounded corners=2pt,text width=3.4cm,minimum height=1.45cm,
    inner xsep=5pt,inner ysep=7pt},
  analysis/.style={result},
  quantum/.style={result,draw=qaQuantum,fill=qaQuantum!4},
  dependency/.style={-{Stealth[length=2.1mm,width=1.4mm]},
    draw=qaArrow,line width=.65pt,rounded corners=3pt},
  heading/.style={font=\small\bfseries,text=qaArrow}
]
\node[heading] at (3.0,1.45) {Mathematical analysis};
\node[heading] at (10.4,1.45) {Quantum implementation};

\node[analysis,text width=3.8cm] (basic) at (0,0)
  {SDE well-posedness\\SDE density for $Y=0$\\[3pt]
   \qachartref{Lemma}{lemma:basic}};
\node[analysis,text width=4cm] (blocks) at (5.2,0)
  {Hermite representation\\and coupling bound\\[3pt]
   \qachartref{Lemma}{qa:blocks}};
\node[quantum] (encoding) at (10.4,0)
  {Projected generator\\block-encodings\\[3pt]
   Eqs.~\eqref{qa:hermitian-block},~\eqref{qa:diagonal-block}};

\node[analysis,text width=3.2cm] (density) at (0,-2.7)
  {SDE density\\correction for $Y\ne 0$\\[3pt]
   \qachartref{Lemma}{qa:density}};
\node[analysis,text width=2.6cm] (energy) at (3.6,-2.7)
  {Bounds in the\\$S$-norm\\[3pt]
   \qachartref{Lemma}{qa:weighted-energy}};
\node[analysis,text width=2.6cm] (domain) at (6.8,-2.7)
  {Domains of\\$A$ and $C$\\[3pt]
   \qachartref{Lemma}{lemma:Sobolev}};
\node[quantum] (lchs) at (10.4,-2.7)
  {LCHS simulation\\[3pt]
   \qachartref{Lemma}{qa:lchs}};

\node[analysis,text width=4cm,line width=1pt] (projection) at (5.2,-5.4)
  {Projection error bound\\Kolmogorov equation\\in the Fock space\\[3pt]
   \qachartref{Theorem}{qa:projection}};
\node[quantum] (simulation) at (10.4,-5.4)
  {Time evolution\\circuit\\[3pt]
   Eq.~\eqref{qa:evolution-block}};

\node[analysis,text width=3.2cm] (identification) at (0,-5.4)
  {Hermite coefficients\\of the SDE density\\[3pt]
   \qachartref{Lemma}{qa:identification}};

\node[analysis,text width=3.4cm,minimum height=1.6cm,line width=1pt]
  (regularity) at (0,-7.8)
  {Kolmogorov equation\\for the SDE density\\[3pt]
   \qachartref{Theorem}{qa:classical-ke}};
\node[analysis,text width=4cm,minimum height=1.6cm] (pde-to-sde) at (5.2,-7.8)
  {SDE density\\[3pt]
   \hyperref[lemma:basic]{\textbf{Lemma~\ref*{lemma:basic}(ii)}}};

\node[analysis,text width=4cm] (observable) at (5.2,-10.2)
  {Approximation error\\Particle number cutoff\\[3pt]
   Eqs.~\eqref{qa:scalar-error},~\eqref{qa:cutoff-scaling}};
\node[quantum] (preparation) at (10.4,-10.2)
  {Initial and readout\\state preparation\\[3pt]
   Eqs.~\eqref{qa:initial-preparation},~\eqref{qa:readout-preparation}};

\node[result,text width=7.3cm,minimum height=1.6cm,
  draw=qaQuantum,fill=qaQuantum!9,line width=1.1pt] (main) at (7.5,-12.8)
  {Quantum algorithm for APX-SDE\\
   Accuracy, runtime, and qubit bounds\\[4pt]
   \qachartref{Theorem}{qa:main}};

\draw[dependency] (basic.south) -- (density.north);
\draw[dependency] (blocks.south) -- ++(0,-.6) -| (energy.north);
\draw[dependency] (blocks.south) -- ++(0,-.6) -| (domain.north);
\draw[dependency] (energy.south) -- ++(0,-.5)
  -| ([xshift=-9mm]projection.north);
\draw[dependency] (domain.south) -- ++(0,-.5)
  -| ([xshift=9mm]projection.north);
\draw[dependency] (projection.west) -- (identification.east);
\draw[dependency] (density.south) -- (identification.north);
\draw[dependency] (identification.south) -- (regularity.north);
\draw[dependency] (regularity.east) -- (pde-to-sde.west);
\draw[dependency] (pde-to-sde.south) -- (observable.north);

\draw[dependency] (blocks.east) -- (encoding.west);
\draw[dependency] (encoding.east) -- ++(.45,0)
  |- ([yshift=3mm]simulation.east);
\draw[dependency] (lchs.south) -- (simulation.north);
\draw[dependency] (observable.east) -- (preparation.west);
\draw[dependency] (observable.south) -- (observable.south |- main.north);
\draw[dependency] (preparation.south) -- (preparation.south |- main.north);
\draw[dependency] ([yshift=-3mm]simulation.east) -- ++(.45,0)
  |- (main.east);
\end{tikzpicture}
\endgroup
\caption{Logical structure of Section~\ref{sec:i}. Arrows indicate dependencies
and applications of earlier results.
The term density refers to the probability density function describing
the SDE solution.}
\label{qa:proof-map}
\end{figure}
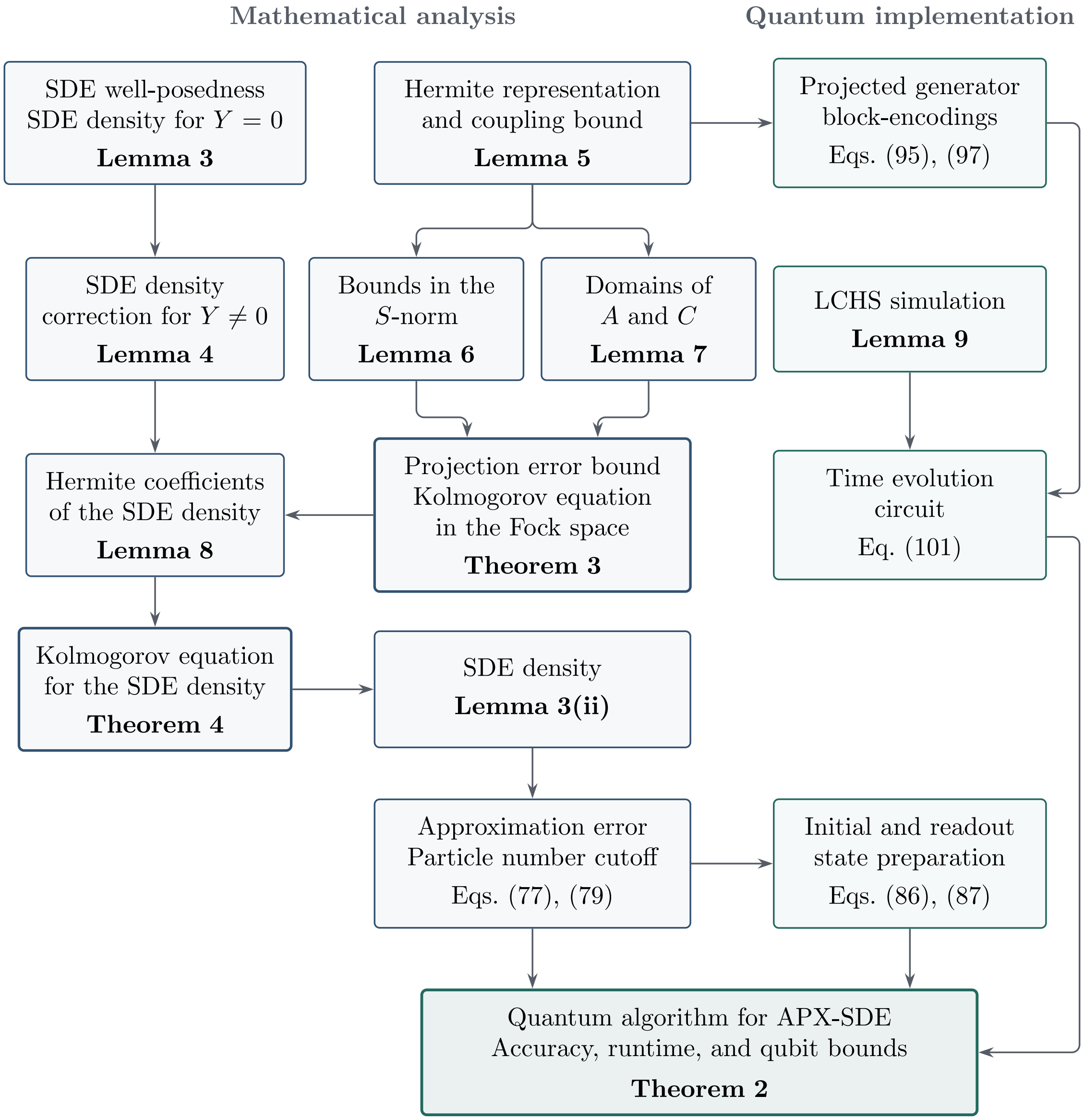

Figure~\ref{qa:proof-map} provides a roadmap for the proof of
Theorem~\ref{qa:main}, showing logical dependencies between the main
results of this section.

Let us first introduce some  notations and collect known results used in the proof.
Let 
\[
\mu(x)=(2\pi)^{-N/2}e^{-\|x\|^2/2}
\]
denote the standard Gaussian PDF  on $\RR^N$. 
Let $L^2(\mu)$ be the Hilbert space  of functions $g\, : \, \RR^N\to\CC$ with a finite norm 
\[
 \|g\|_{L^2(\mu)}
=\left(\int_{\RR^N}|g(x)|^2\mu(x)\,dx\right)^{1/2} <\infty.
\]
The corresponding inner product is defined as
\[
\ip{g}{h}_{\mu}=\int_{\RR^N} \overline{g(x)}h(x)\mu(x)\,dx.
\]
Below we only consider real-valued functions in $L^2(\mu)$.

The normalized one-dimensional Hermite polynomials are specified by
\be
\label{hermite_generating_fun}
 e^{zx-z^2/2}=\sum_{n=0}^{\infty}\frac{z^n}{\sqrt{n!}}H_n(x).
\ee
Thus $H_0=1$, $H_1=x$, and $H_2=(x^2-1)/\sqrt2$.
Given a tuple of $N$ non-negative integers $\mm=(m_1,\ldots,m_N)$,
let $H_\mm(x)$ be the corresponding $N$-variate Hermite polynomial,
\[
 H_{\mm}(x)=\prod_{i=1}^NH_{m_i}(x_i).
\]
The polynomials $H_{\mm}(x)$ form an orthonormal basis of $L^2(\mu)$.
We shall use shorthands
\[
 |\mm|=\sum_{i=1}^N m_i,\quad \mm!=\prod_{i=1}^N m_i!,\quad
 y^{\mm}=\prod_{i=1}^N y_i^{m_i}.
\]

\begin{fact}[Mehler formula]
\label{qa:mehler-fac}
    \begin{equation}\label{qa:mehler}
     \sum_{n=0}^{\infty}u^n\sum_{\substack{\mm\in\ZZ_{\geq0}^N\\|\mm|=n}}|H_{\mm}(x)|^2
     =(1-u^2)^{-N/2}
           \exp\!\left(\frac{u\|x\|^2}{1+u}\right),\qquad 0<u<1.
    \end{equation}
\end{fact}
\begin{proof}
This follows by rescaling the one-dimensional identity
\cite[Eq.~18.18.28]{dlmf} and taking products over the $N$ coordinates.
\end{proof}

Recall that the forward Kolmogorov equation, also called the
Fokker--Planck equation, associated with the SDE Eq.~(\ref{SDE_eq1}) governs  time evolution of the PDF
$\pi_t\, : \, \RR^N \to \RR_{\ge0}$  describing the state vector $X(t)$.
The Kolmogorov equation is formally defined as
\begin{equation}\label{qa:general-forward-ke}
 \partial_t\pi_t(x)
 =-\nabla\cdot\bigl(f(x)\pi_t(x)\bigr)
   +\frac q2\Delta\pi_t(x),
\end{equation}
with $t\ge0$ and a given initial PDF $\pi_0$.  For our Gaussian initialization noise one has 
\be
\label{qa:general-forward-ke1}
\pi_0=\calN(Y,pI),
\ee
where $Y\in \RR^N$ is the noise-free initial condition.
Specializing known existence and uniqueness results for SDEs to our class of drift functions gives the following. 
\begin{lemma}
\label{lemma:basic}
The following is true for  any norm- and volume-preserving quadratic drift function $f\, : \, \RR^N\to \RR^N$.

\noindent
(i) The SDE Eq.~(\ref{SDE_eq1}) has a unique global strong solution $X(\cdot)$ for any initial condition $Y$. 

\noindent
(ii) Suppose a family of PDFs  $\pi_t\, : \, \RR^N\to \RR_{\ge 0}$  has one continuous time derivative,
two continuous spatial derivatives,
satisfies the Kolmogorov equation~(\ref{qa:general-forward-ke},\ref{qa:general-forward-ke1}) 
and obeys
\[
 \int_0^T\int_{\RR^N}
 \|f(x)\|\pi_t(x)\,dx\,dt<\infty.
\]
Then the solution $X(t)$
of the SDE Eq.~(\ref{SDE_eq1})
has 
the PDF
$\pi_t$ 
for every $t\in[0,T]$.

\noindent
(iii) If $Y=0$ (the all-zero vector) then the solution $X(t)$
of the SDE Eq.~(\ref{SDE_eq1})
has 
the PDF
\be
\label{PDF_zero_Y}
\pi_t=\calN(0,(p+qt)I)
\ee
for every $t\ge0$.
\end{lemma}
\begin{proof}
\noindent
(i) Since $f$ is locally Lipschitz and $x\cdot f(x)=0$,
existence and uniqueness of a global strong solution follow
from \cite[Remark~2.5 and Corollary~2.6]{GyongyKrylov2021}.

\noindent
(ii)
By \cite[Theorem~2.5]{trevisan2016well}, the stated
conditions on $\pi_t$ imply that there exists a weak
solution of the SDE with PDF $\pi_t$ at every time
$t\in[0,T]$. The probability distributions of solutions to our SDE
are uniquely determined by the initial PDF.
Thus $X(t)$ has PDF $\pi_t$ for every $t\in[0,T]$.

\noindent (iii)
Define
\[
 \pi_t(x)=
 \frac{1}{(2\pi(p+qt))^{N/2}}
 \exp\!\left(-\frac{\|x\|^2}{2(p+qt)}\right).
\]
This family of PDFs has the required continuous derivatives
and the correct initial PDF $\pi_0=\calN(0,pI)$.
A direct calculation gives
\[
 \partial_t\pi_t=\frac q2\Delta\pi_t,
 \qquad
 \nabla\pi_t=-\frac{x}{p+qt}\pi_t.
\]
Norm and volume preservation imply
\[
 \nabla\cdot(f\pi_t)
 =(\nabla\cdot f)\pi_t+f\cdot\nabla\pi_t
 =\left(\nabla\cdot f-\frac{x\cdot f(x)}{p+qt}\right)\pi_t
 =0.
\]
Thus $\pi_t$ satisfies the Kolmogorov equation
Eq.~(\ref{qa:general-forward-ke}).
Since $f$ is quadratic and these Gaussian PDFs have
bounded second moments on every finite time interval,
the required integrability condition also holds.
Part~(ii) therefore shows that $X(t)$
has PDF $\pi_t$, proving Eq.~(\ref{PDF_zero_Y}).
\end{proof}

\subsection{Expanding coordinate frame}
\label{qa:gaussian-reference}

Define a time-dependent spatial scale
\be
\label{gamma(t)}
\gamma(t)=\sqrt{p+qt}
\ee
and its growth  rate
\be
\label{lambda(t)}
\lambda(t)=\frac{d\gamma(t)/dt}{\gamma(t)}=
\frac{q}{2(p+qt)}.
\ee
Suppose $X(t)$ solves the SDE Eq.~(\ref{SDE_eq1}). Define the {\em rescaled process} $\widetilde X(t)$
as 
\begin{equation}\label{qa:scales}
\widetilde X(t)=\frac{X(t)}{\gamma(t)}
\end{equation}
Differentiating the time-dependent scale factor  gives
\[
 d\widetilde X(t)
 =\frac{dX(t)}{\gamma(t)}
 +\left(\frac{d}{dt} \frac1{\gamma(t)}\right) X(t)dt
 =\frac{dX(t)}{\gamma(t)}
  -\lambda(t)\widetilde X(t)\,dt.
\]
Using the homogeneity of the quadratic drift $f$,
we obtain the rescaled SDE
\begin{equation}\label{qa:rescaled-sde}
 d\widetilde X(t)=
 \bigl[-\lambda(t)\widetilde X(t)+\gamma(t)f(\widetilde X(t))\bigr]dt
 +\sqrt{2\lambda(t)}\,dW(t),\qquad
 \widetilde X(0)\sim \calN(\widetilde Y,I),
\end{equation}
where
\be
\label{Yrescaled}
\widetilde Y =\frac{Y}{\sqrt{p}}.
\ee
The rescaled process has a time-dependent Wiener noise rate $2\lambda(t)$,
unit initialization noise rate, and the noise-free initial condition $\widetilde Y$.
The original observable is recovered as
$u_0(\gamma(T)\,\widetilde X(T))$.
By definition, the initial PDF describing the rescaled state vector at time $t=0$ is $\mu(x-\widetilde Y)$. 
In the special case when $\widetilde Y=0$, the rescaled process has PDF
$\mu(x)$ at every time due to  part~(iii) of Lemma~\ref{lemma:basic}.
The next lemma shows that in the general case $\widetilde Y\ne0$, the rescaled process $\widetilde X(t)$
has a time-dependent   PDF $\widetilde \pi_t$  that can be represented as a multiplicative correction  of $\mu$.
Later (in Section~\ref{qa:pointwise}), we will analyze this correction; computing it will be the main task of the quantum algorithm.

\begin{lemma}\label{qa:density}
For every $t\geq0$,  the rescaled process $\widetilde X(t)$ admits a PDF
with respect to Lebesgue measure on $\RR^N$. This PDF, denoted by
$\widetilde\pi_t$, can be written as
\begin{equation}\label{qa:relative-density}
 \widetilde\pi_t(x)=\mu(x)(1+h_t(x)),
\end{equation}
where $h_t\, : \, \RR^N\to \RR$ is a correction function satisfying
\begin{equation}
 \label{qa:relative-density1}
 \int_{\RR^N} h_t(x)\mu(x)\,dx=0 \quad \mbox{and} \quad
 \|h_t\|_{L^2(\mu)}\leq \sqrt{e^{\|\widetilde Y\|^2}-1}.
\end{equation}
The initial correction is 
\be
\label{h0}
h_0(x)=\frac{\mu(x-\widetilde Y)}{\mu(x)}-1.
\ee
For every finite-degree polynomial observable $u\, : \, \RR^N\to \RR$, the function
$t\mapsto\ip{u}{h_t}_{\mu}$ is continuously differentiable and satisfies
\begin{equation}\label{qa:moment-equation}
 \frac{d}{dt}\ip{u}{h_t}_{\mu}
 =\ip{G_t u}{h_t}_{\mu},
\end{equation}
where
\[
 G_t u=\lambda(t)(\Delta u-x\cdot\nabla u)
                 +\gamma(t)f\cdot\nabla u.
\]
\end{lemma}
\begin{proof}
Define the {\em reference process} $\widetilde X^R(t)$ as a solution of the SDE
\begin{equation}\label{qa:rescaled-sde-reference}
 d\widetilde X^R(t)=
 \bigl[-\lambda(t)\widetilde X^R(t)+\gamma(t) f(\widetilde X^R(t))\bigr]dt
 +\sqrt{2\lambda(t)}\,dW(t),\qquad
 \widetilde X^R(0)\sim \calN(0,I).
\end{equation}
It is obtained from  the SDE Eq.~\eqref{qa:rescaled-sde} by setting $\widetilde Y=0$. 
By part~(iii) of
Lemma~\ref{lemma:basic} and the rescaling Eq.~\eqref{qa:scales}, the 
solution $\widetilde X^R(t)$  
has PDF
 $\mu$ at every time $t\ge 0$.  For every observable $v_0\, : \, \RR^N\to \RR$
 with 
$v_0\in L^2(\mu)$, define a linear functional
\[
 \ell_t(v_0)=\EE_{\mathrm{noise}}\bigl[
 h_0(\widetilde X^R(0))v_0(\widetilde X^R(t))\bigr].
\]
Here $h_0$ is the function defined in Eq.~(\ref{h0})
and $\EE_{\mathrm{noise}}$ averages over both Wiener
noise and initialization noise in the reference process.
We claim that 
both factors $ h_0(\widetilde X^R(0))$ and $v_0(\widetilde X^R(t))$ have finite second moments.
Indeed,
the explicit Gaussian PDF gives
\begin{equation}\label{qa:likelihood}
\begin{gathered}
 \frac{\mu(x-\widetilde Y)}{\mu(x)}=e^{\widetilde Y\cdot x-\|\widetilde Y\|^2/2},\\
 \int_{\RR^N}\frac{\mu(x-\widetilde Y)}{\mu(x)}\mu(x)\,dx=1,
 \qquad
 \|h_0\|_{L^2(\mu)}^2=e^{\|\widetilde Y\|^2}-1.
\end{gathered}
\end{equation}
To obtain the norm identity, substitute Eq.~\eqref{h0} into
$\|h_0\|_{L^2(\mu)}^2$, expand the square, and use
\[
 \frac{\mu(x-\widetilde Y)^2}{\mu(x)}=e^{\|\widetilde Y\|^2}\mu(x-2\widetilde Y),
\]
together with the fact that each shifted Gaussian PDF integrates to one.
By part~(iii) of Lemma~\ref{lemma:basic} and the rescaling
Eq.~\eqref{qa:scales}, both $\widetilde X^R(0)$ and $\widetilde X^R(t)$
have PDF $\mu$. Hence
\begin{align*}
 \EE_{\mathrm{noise}}[|h_0(\widetilde X^R(0))|^2]
 &=\|h_0\|_{L^2(\mu)}^2=e^{\|\widetilde Y\|^2}-1<\infty,\\
 \EE_{\mathrm{noise}}[|v_0(\widetilde X^R(t))|^2]
 &=\|v_0\|_{L^2(\mu)}^2<\infty.
\end{align*}
Cauchy--Schwarz therefore gives
\[
 |\ell_t(v_0)|
 \leq\|h_0\|_{L^2(\mu)}\|v_0\|_{L^2(\mu)}
 =\sqrt{e^{\|\widetilde Y\|^2}-1}\|v_0\|_{L^2(\mu)}.
\]
Thus $\ell_t$ is a bounded real linear functional on $L^2(\mu)$.
It depends only on the equivalence class of $v_0$, since
$\widetilde X^R(t)$ has PDF $\mu$ by part~(iii) of Lemma~\ref{lemma:basic}.
The Riesz representation theorem gives a unique real-valued
$h_t\in L^2(\mu)$ such that
\[
 \ell_t(v_0)=\ip{v_0}{h_t}_{\mu}
 =\int_{\RR^N}v_0(x)h_t(x)\mu(x)\,dx
 \qquad\text{for every real }v_0\in L^2(\mu).
\]
Taking $v_0=h_t$ in the preceding bound yields
\[
 \|h_t\|_{L^2(\mu)}\leq\sqrt{e^{\|\widetilde Y\|^2}-1}.
\]

We now show that $\widetilde X(t)$ admits the PDF defined in Eq.~(\ref{qa:relative-density}).
Indeed, the reference process and the rescaled process obey the same SDE
Eq.~\eqref{qa:rescaled-sde};
only their initial PDFs differ. Weighting the realizations of the reference  process
by $1+h_0(\widetilde X^R(0))$ replaces the initial PDF $\mu(x)$ by
$\mu(x-\widetilde Y)$ and leaves the independent Wiener noise unchanged.
The weight $1+h_0(\widetilde X^R(0))$ is nonnegative since it is equal to the ratio of two exponential functions. 
This weight has expectation one by
Eq.~\eqref{qa:likelihood}. Part~(i) of Lemma~\ref{lemma:basic} and the
rescaling Eq.~\eqref{qa:scales} ensure that the SDE solution is uniquely
determined by the initial condition and Wiener noise. Thus this weighting converts
expected values over the reference process into expected values over 
$\widetilde X(t)$.
Moreover, Cauchy--Schwarz with $1+h_0$ in place of $h_0$ shows that
the weighted expectation of $|v_0(\widetilde X^R(t))|$ is finite
for every $v_0\in L^2(\mu)$. Consequently,
\begin{align*}
 \EE_{\mathrm{noise}}[v_0(\widetilde X(t))]
 &=\EE_{\mathrm{noise}}\bigl[
 (1+h_0(\widetilde X^R(0)))v_0(\widetilde X^R(t))\bigr]\\
 &=\int_{\RR^N}v_0(x)\mu(x)\,dx+\ell_t(v_0)\\
 &=\int_{\RR^N}v_0(x)(1+h_t(x))\mu(x)\,dx.
\end{align*}
Taking $v_0$ to be indicators of measurable sets proves that
$\widetilde \pi_t(x)=\mu(x)(1+h_t(x))$ is the PDF of $\widetilde X(t)$, as claimed.
 Taking $v_0=1$ to be constant unit function gives
\[
 \int_{\RR^N}h_t(x)\mu(x)\,dx=\ell_t(1)
 =\int_{\RR^N}h_0(x)\mu(x)\,dx=0.
\]
At $t=0$, the definition of $\ell_0$ gives
$\ell_0(v_0)=\ip{v_0}{h_0}_{\mu}$, so the correction has the stated
initial value. This proves
Eqs.~\eqref{qa:relative-density} and~\eqref{qa:relative-density1}.

It remains to prove Eq.~\eqref{qa:moment-equation}.
For any real polynomial observable $u$, the PDF just obtained and
Cauchy--Schwarz give
\[
\begin{aligned}
 \EE_{\mathrm{noise}}[|u(\widetilde X(t))|]
 &=\int_{\RR^N}|u(x)|(1+h_t(x))\mu(x)\,dx\\
 &\leq\|u\|_{L^2(\mu)}\|1+h_t\|_{L^2(\mu)}\\
 &\leq\left(1+\sqrt{e^{\|\widetilde Y\|^2}-1}\right)\|u\|_{L^2(\mu)}.
\end{aligned}
\]
Taking $u(x)=(1+\|x\|^2)^m$ for each integer $m\geq1$ shows that
all finite-degree moments of $\widetilde X(t)$ are bounded uniformly in time.

Now fix a real finite-degree polynomial observable $u$. 
Then $G_s u$ is a real finite-degree polynomial.
The above moment bounds make the
expected absolute value of $(G_s u)(\widetilde X(s))$ bounded on every
finite time interval. They also imply
\[
 \EE_{\mathrm{noise}}\!\left[\int_0^T
 2\lambda(s)\|\nabla u(\widetilde X(s))\|^2\,ds\right]<\infty,
\]
so the stochastic integral in It\^o's formula is square-integrable
and has zero expectation. Applying It\^o's formula to the rescaled
SDE Eq.~\eqref{qa:rescaled-sde} and taking expectations
\cite{oksendal2013stochastic} therefore yields
\[
 \EE_{\mathrm{noise}}[u(\widetilde X(t))]
 -\EE_{\mathrm{noise}}[u(\widetilde X(0))]
 =\int_0^t\EE_{\mathrm{noise}}[(G_s u)(\widetilde X(s))]\,ds.
\]
The integrand is continuous in $s$. Indeed, the trajectories and the
coefficients of $G_s$ are continuous, and the polynomial moment bounds
also bound the second moments of $(G_s u)(\widetilde X(s))$ uniformly
on finite time intervals. These second-moment bounds give uniform
integrability, so expectations preserve this continuity. Consequently,
\[
 \frac{d}{dt}\EE_{\mathrm{noise}}[u(\widetilde X(t))]
 =\EE_{\mathrm{noise}}[(G_t u)(\widetilde X(t))].
\]

Finally, $\nabla\mu(x)=-x\mu(x)$ and norm and volume preservation imply
\[
 \nabla\cdot(\mu f)(x)
 =\mu(x)\bigl(\nabla\cdot f(x)-x\cdot f(x)\bigr)=0.
\]
Integration by parts against the Gaussian PDF therefore gives
\[
 \int_{\RR^N}(G_t u)(x)\mu(x)\,dx=0.
\]
Substituting $\widetilde\pi_t(x)=\mu(x)(1+h_t(x))$ into the
expectation identity above and subtracting the constant reference
expectation gives
\[
 \frac{d}{dt}\ip{u}{h_t}_{\mu}=\ip{G_t u}{h_t}_{\mu}.
\]
The derivative is continuous by the argument above (with a right
derivative at $t=0$). This proves Eq.~\eqref{qa:moment-equation}.
\end{proof}

\subsection{Kolmogorian representation}
\label{qa:hermite}

Our goal is to represent the correction function $h_t(x)$
from Lemma~\ref{qa:density} as a Hermite expansion
\be
\label{correction_hermite_expansion}
 h_t(x)=\sum_{\substack{\mm\in\ZZ_{\geq0}^N\\\mm\ne0}} \la \mm|\psi(t)\ra H_{\mm}(x),
\ee
where $H_{\mm}(x)=H_{m_1}(x_1)\cdots H_{m_N}(x_N)$ are  Hermite polynomials, $\psi(t)$ is a vector of Hermite coefficients,
and  $\la \mm|\psi(t)\ra$ is the coefficient of $H_{\mm}(x)$ at time $t$.
The constant term is absent because
$\int_{\RR^N}h_t(x)\mu(x)\,dx=0$.
We first analyze the time evolution of the coefficients $ \la \mm|\psi(t)\ra$
and then prove
that it gives the above representation of $h_t(x)$  in $L^2(\mu)$,
see Lemma~\ref{qa:identification}.

We shall identify the Hermite polynomial $H_{\mm}(x)$  with the occupation basis
$|\mm\ra$ of the bosonic Fock space of $N$ quantum harmonic oscillators. The Fock space is defined as
\begin{align*}
    \calF = \left\{\sum_{\mm\in \ZZ_{\ge 0}^N }\;  v_\mm  |\mm\ra 
     \,:\, \sum_{\mm\in\ZZ_{\geq 0}^N} |v_\mm|^2 < \infty\right\},
\end{align*}
where $v_\mm$ are complex amplitudes.
The Hermite degree $m_i$ corresponds to the number of particles in the $i$-th oscillator. 
Let $|\mathbf{0}\ra \in \calF$ be the vacuum state in which every oscillator is empty.
Let
\[
\calF_{\mathrm{poly}}
=\operatorname{span}_{\CC}\{|\mm\ra:\mm\in\ZZ_{\geq0}^N\}
\]
denote the subspace of finite linear combinations of occupation-basis
vectors. Under the identification $|\mm\ra\leftrightarrow H_\mm(x)$,
this subspace corresponds to finite-degree  polynomials. It is dense in
$\calF$ and inherits its inner product, but is not complete. All bosonic operators
considered in this section are initially defined as
linear maps from $\calF_{\mathrm{poly}}$ to itself; they need not be
defined on all of $\calF$. Likewise, algebraic operator identities stated below are
understood on the domain $\calF_{\mathrm{poly}}$, with daggers denoting formal adjoints with
respect to the inherited inner product of $\calF$.
We say that an operator on $\calF_{\mathrm{poly}}$ 
represents a differential operator on polynomials
when their actions agree under the identification $|\mm\ra\leftrightarrow H_\mm(x)$
and its linear extension to finite sums.

Recall that the annihilation and the creation operators for the $i$-th oscillator are defined as 
\[
 a_i|\mm\ra=\sqrt{m_i}|\mm-e_i\ra\quad \mbox{and} \quad
 a_i^\dagger|\mm\ra=\sqrt{m_i+1}|\mm+e_i\ra
 \]
with annihilation $a_i|\mm\ra$  equal to zero when $m_i=0$. Here $e_i\in \ZZ_{\ge0}^N$ has one at the $i$-th coordinate and zeros elsewhere.
The particle number operator is defined as 
\[
A=\sum_{i=1}^N a_i^\dagger a_i.
\]
Thus $A|\mm\ra=(m_1+\ldots+m_N)|\mm\ra\equiv |\mm|\, |\mm\ra$ for all $\mm$. 
Let
$Q_n$  be the  projector  onto the subspace of $\calF$ with exactly $n$ particles,
\be
\label{Q_n}
Q_n = \sum_{\mm \in \ZZ_{\ge 0}^N\, : \, |\mm|=n}\; \; |\mm\ra\la \mm|.
\ee
This subspace corresponds to Hermite degree $n$.
Since the Hermite polynomials satisfy
\begin{align*}
    \frac{\partial}{\partial x_i }H_\mm(x) = \sqrt{m_i} H_{\mm - e_i}(x), \qquad (x_i- \frac{\partial}{\partial x_i })H_\mm(x) = \sqrt{m_i+1}H_{\mm + e_i}(x),
\end{align*}
we conclude that $a_i$, $a_i^\dagger$, and $A$ represent,
respectively, the differential operators
$\frac{\partial}{\partial x_i}$,
$x_i-\frac{\partial}{\partial x_i}$, and
$x\cdot\nabla-\Delta$ on polynomials.
Finally define an operator
\begin{equation}\label{qa:kolmogorian}
 K(t)=-\lambda(t)A+\gamma(t)C,
 \end{equation}
 where
 \begin{equation}\label{qa:kolmogorianC}
 C=\sum_{i,j,k=1}^Nc_{ijk}
       (a_i^\dagger a_j a_k-a_k^\dagger a_j^\dagger a_i).
\end{equation}
We call $K(t)$ the \emph{Kolmogorian}. The following lemma relates it to our SDE.

\begin{lemma}\label{qa:blocks}
The operator $C$ represents $-f\cdot\nabla$ on polynomials and $C$  is
skew-symmetric.  In particular, $K(t)^\dagger$ represents $G_t$ from
Eq.~\eqref{qa:moment-equation} on polynomials. 
The operator $C$ annihilates the
vacuum $|\mathbf{0}\ra$. For all integers $n,k\ge 0$ one has 
$Q_n C Q_k=0$ if $|n-k|\ne 1$ and  
\begin{equation}\label{qa:block-bound}
 \|Q_{n+1}CQ_n\| = \| Q_n C Q_{n+1}\| \leq J\sqrt r\,n\sqrt{n+1}.
\end{equation}
\end{lemma}
We shall refer to Eq.~(\ref{qa:block-bound}) as the coupling bound.
\begin{proof}
Identifying Fock space operators and the corresponding differential operators, one gets
  $x_j=a_j+a_j^\dagger$ and $ \frac{\partial}{\partial x_i }=a_i$. Thus
\[
f\cdot\nabla
=\sum_{i,j,k=1}^Nc_{ijk}
(a_j+a_j^\dagger)(a_k+a_k^\dagger)a_i =\sum_{i,j,k=1}^Nc_{ijk}
\left(a_j^\dagger a_k^\dagger a_i
+2a_j^\dagger a_k a_i
+a_j a_k a_i+\delta_{jk}a_i\right).
\]
Using the symmetry $c_{ijk}=c_{ikj}$, and the coefficient-wise form of  norm- and volume-preservation, see
 Eqs.~(\ref{cyclic_symmetry},\ref{volume_coefficients}) one gets
\[
\begin{aligned}
\sum_{i,j,k=1}^Nc_{ijk}a_j a_k a_i
&=\frac13\sum_{i,j,k=1}^N
(c_{ijk}+c_{jik}+c_{kij})a_i a_j a_k=0,\\
2\sum_{i,j,k=1}^Nc_{ijk}a_j^\dagger a_k a_i
&=-\sum_{i,j,k=1}^Nc_{ijk}a_i^\dagger a_j a_k,\\
\sum_{j=1}^N c_{ijj}
&=-2\sum_{j=1}^N c_{jji}=0.
\end{aligned}
\]
Consequently, if we define an operator
\[
D =\sum_{i,j,k=1}^Nc_{ijk}a_k^\dagger a_j^\dagger a_i
\]
then
\[
C = D^\dag - D = - f\cdot\nabla.
\]
Thus  $C$ represents $-f\cdot\nabla$ on polynomials and
$C^\dag = -C$.
Since
$A^\dagger=A$ and $C^\dagger=-C$, we have
\[
K(t)^\dagger
=-\lambda(t)A-\gamma(t)C =\lambda(t)(\Delta-x\cdot\nabla)
+\gamma(t)f\cdot\nabla
=G_t,
\]
where we used $A=x\cdot\nabla-\Delta$. Thus $K(t)^\dagger$ represents $G_t$ on polynomials.
Since $D$ raises the particle number by one,
$D^\dagger$ lowers it by one, the operator $Q_n C Q_k$ vanishes unless  $|n-k|= 1$.
We have $D|\mathbf 0\ra=0$ since $a_i|\mathbf 0\ra=0$ for all $i$.
We have $D^\dagger|\mathbf 0\ra=0$ since $D^\dagger$ lowers the particle number by one
and the vacuum has no particles.  This proves $C|\mathbf 0\ra=0$.
Let us prove Eq.~\eqref{qa:block-bound}.
Consider any vectors $u,v\in \calF$ such that $u=Q_{n+1} u$ and $v=Q_n v$.
Then 
\begin{align*}
 |\ip{u}{Dv}|
 &\leq
 \left(\sum_{i,j,k=1}^N|c_{ijk}|^2\|a_i v\|^2\right)^{1/2}
 \left(\sum_{\substack{1\leq i,j,k\leq N\\c_{ijk}\ne0}}\|a_j a_k u\|^2\right)^{1/2} \leq J\sqrt n\,\|v\|\sqrt{r n(n+1)}\,\|u\|.
\end{align*}
Here we  used $\sum_{i=1}^N\|a_i v\|^2=\la v|A|v\ra = n\|v\|^2$ and
$\sum_{j,k=1}^N\|a_j a_k u\|^2=\la u|A(A-I)|u\ra=n(n+1)\|u\|^2$.
This proves Eq.~\eqref{qa:block-bound}. 
\end{proof}

Let  $\calF_0\subset \calF$  be the subspace orthogonal to the vacuum  $|0,\dots,0\rangle$.
Lemma~\ref{qa:blocks} implies that $C$ preserves $\calF_0 \cap \calF_{\poly}$. Since the particle number operator $A$ is diagonal in the Fock basis,
the Kolmogorian $K(t)$ preserves $\calF_0 \cap \calF_{\poly}$ for all $t\ge 0$.
Since the vacuum state plays no role in what follows, let us agree that the operators $A$ and $C$ have domain $\calF_0 \cap \calF_{\poly}$.

Using Eq.~(\ref{h0}) specifying the initial correction $h_0(x)$ and applying the identity Eq.~(\ref{hermite_generating_fun}) to each of $N$ coordinates
gives 
\[
h_0(x)
=e^{\widetilde Y\cdot x-\|\widetilde Y\|^2/2}-1
=\sum_{\substack{\mathbf m\in\mathbb Z_{\ge0}^N\\\mathbf m\ne0}}
\frac{\widetilde Y^{\mathbf m}}{\sqrt{\mathbf m!}}H_{\mathbf m}(x).
\]
Thus the initial state $\psi(0)$
encoding the correction $h_0(x)$ is 
\begin{equation}\label{qa:initial-vector}
 |\psi(0)\ra=\sum_{\substack{\mm\in\ZZ_{\geq0}^N\\\mm\ne0}}\frac{\widetilde Y^{\mm}}{\sqrt{\mm!}}|\mm\ra \in \calF_0.
\end{equation}
It satisfies
\[
\|Q_n\psi(0)\|^2=\frac{\|\widetilde Y\|^{2n}}{n!} \quad\mbox{and} \quad \|\psi(0)\|=\sqrt{e^{\|\widetilde Y\|^2}-1}.
\]
Here the first identity assumes $n\ge 1$.

We will now define projected Kolmogorov equations describing a truncated  time evolution of the coefficients $\la\mm|\psi(t)\ra$.
Fix an integer cutoff $k\ge 2$. The projected subspace $\calH_k \subseteq \calF_0$  is spanned by Fock basis vectors $|\mm\ra$ with at most $k$ particles
and at least one particle. Let $\Pi_k$ be the projector onto $\calH_k$ and $K_k(t)$ be the {\em projected Kolmogorian}:
\begin{equation}\label{qa:projection-definition}
 \calH_k=\operatorname{span}\{|\mm\ra:1\leq|\mm|\leq k\},\qquad
 \Pi_k=\sum_{n=1}^kQ_n,\qquad K_k(t)=\Pi_k K(t)\Pi_k.
\end{equation}
Writing $A_k=\Pi_kA\Pi_k$ and $C_k=\Pi_kC\Pi_k$, we have
$K_k(t)=-\lambda(t)A_k+\gamma(t)C_k$.
The projected Kolmogorian $K_k(t)$ leaves $\calH_k$ invariant
and vanishes on the orthogonal complement to $\calH_k$.
Thus the action of $K_k(t)$ is well defined on the full Hilbert space $\calF_0$.
The projected Kolmogorov equation  is the linear ODE
\begin{equation}\label{qa:projected-ode}
 \frac{d\psi_k(t)}{dt}=K_k(t)\psi_k(t),\qquad \psi_k(0)=\Pi_k\psi(0).
\end{equation}
Since $\psi_k(0)\in\calH_k$, the solution $\psi_k(t)$
remains in $\calH_k$ for all $t\in[0,T]$. Thus one can view Eq.~(\ref{qa:projected-ode}) as a finite-dimensional linear ODE.
In particular, it has a unique solution.  The projected time evolution operator is
\[
\calV_k(t,u)=\mathcal T\exp\left[\int_u^t K_k(s)\,ds\right],
\qquad 0\leq u\leq t\leq T,
\]
where $\mathcal T$ denotes time ordering.
This operator is a
contraction, $\|\calV_k(t,u)\|\le 1$, 
because
\[
 \frac{d}{dt}\|\psi_k\|^2
       =-2\lambda(t)\|\sqrt A\psi_k\|^2\leq0.
\]

\subsection{Projection error}
\label{qa:projection-subsection}

Here we use solutions $\psi_k(t)$ of the projected Kolmogorov equation 
to define a  differentiable  vector-valued function $\psi(t)$ 
such that $\psi(t)=\lim_{k\to \infty} \psi_k(t)$. We will show that $d\psi(t)/dt$ and $K(t)\psi(t)$ belong to $\calF_0$
and $d\psi(t)/dt = K(t)\psi(t)$. Thus $\psi(t)$ solves the original unprojected Kolmogorov equation.

The key technical ingredient will be  an upper bound on the projection error $\|\psi(t)-\psi_k(t)\|$.
To derive a sufficiently strong upper bound, we shall use an auxiliary weighted norm on vectors of Hermite coefficients that gives a larger weight to basis vectors with a large number of particles.
This weighted norm is only used in the proof and it should not be confused with the standard norm on $\calF_0$.

To choose the weights, we first bound the damping rate $\lambda(t)=q/(2(p+qt))$ from below
and the couplings due to $C$ from above, uniformly for $t\in[0,T]$:
\begin{equation}\label{qa:projection-parameters}
 \lambda(t)\geq\lambda(T)\quad\mbox{and} \quad
 \gamma(t)\|Q_{n+1}CQ_n\|\leq J\sqrt{r(p+qT)}\, n\sqrt{n+1}.
\end{equation}
Here the second bound follows from $\gamma(t)=\sqrt{p+qt}\le \sqrt{p+qT}$ and  Eq.~\eqref{qa:block-bound}.

For $n \geq 1$, set
 \begin{equation}\label{qa:weight}
 S(n)=2(\sqrt n-1)\theta,\quad\mbox{where} \quad
 \theta=\frac18\min\left\{
 1,\frac{q}{2J\sqrt{2r}(p+qT)^{3/2}}
 \right\}.
\end{equation}
Define the $S$-norm of a vector $v\in\calF_0$ as
\begin{equation}\label{qa:weighted-norm}
 \|v\|_S:=\left( \sum_{n=1}^{\infty}e^{2S(n)}\|Q_nv\|^2\right)^{1/2}
\end{equation}
if the above sum is convergent and set  $ \|v\|_S=\infty$ otherwise.
Since $\theta\leq1/8<\log2/4$, we have
$4(\sqrt n-1)\theta\leq(n-1)\log2$, so the initial vector satisfies
\begin{equation}\label{qa:initial-weight}
 \|\psi(0)\|_S^2
 =\sum_{n=1}^{\infty}e^{4(\sqrt n-1)\theta}\frac{\|\widetilde Y\|^{2n}}{n!}
 \leq\sum_{n=1}^{\infty}2^{n-1}\frac{\|\widetilde Y\|^{2n}}{n!}
 =\frac{e^{2\|\widetilde Y\|^2}-1}{2}\leq e^{2\|\widetilde Y\|^2}-1.
\end{equation}
We now bound its evolution as well in the $S$-norm.

\begin{lemma}\label{qa:weighted-energy}
For every finite cutoff $\ell$, the projected solutions satisfy
\begin{align}
 \|\psi_\ell(t)\|_S^2&\leq \bigl(e^{2\|\widetilde Y\|^2}-1\bigr)e^{-\lambda(T)t},
 \label{qa:uniform-weight}\\
 \int_0^T\sum_{n=1}^\ell n e^{2S(n)}\|Q_n\psi_\ell(t)\|^2\,dt
 &\leq \frac{e^{2\|\widetilde Y\|^2}-1}{\lambda(T)}.
 \label{qa:integrated-weight}
\end{align}
Moreover, for any fixed $t\in[0,T]$, the solution of
\[
 \frac{dv(s)}{ds}
 =\bigl[-\lambda(t-s)A_\ell-\gamma(t-s)C_\ell\bigr]v(s),
 \qquad 0\leq s\leq t,
\]
with $v(0)\in\calH_\ell$ satisfies
$\|v(s)\|_S^2\leq e^{-\lambda(T)s}\|v(0)\|_S^2$
for all $s\in[0,t]$.
\end{lemma}

\begin{proof}
We first show that the solution of $dv(t)/dt=K_\ell(t)v(t)$ with $v(0)\in \calH_\ell$ satisfies
\begin{equation}\label{qa:energy-inequality}
 \frac{d}{dt}\|v(t)\|_S^2
 \leq-\lambda(T)\sum_{n=1}^\ell n e^{2S(n)}\|Q_nv(t)\|^2.
\end{equation}
Write $g_n=e^{S(n)}Q_nv$ and $\delta_n=S(n+1)-S(n)$.
Using $C^\dagger=-C$ to combine the two contributions from
each pair of adjacent degrees gives
\begin{equation}\label{qa:weighted-identity}
\begin{aligned}
 \frac{d}{dt}\sum_{n=1}^\ell\|g_n\|^2
 &=-2\lambda(t)\sum_{n=1}^\ell n\|g_n\|^2 + 4\gamma(t)\sum_{n=1}^{\ell-1}\sinh(\delta_n)
       \operatorname{Re}\ip{g_{n+1}}{Q_{n+1}CQ_ng_n}.
\end{aligned}
\end{equation}
The increments of $S$ obey
\[
 \delta_n=S(n+1)-S(n)=\frac{2\theta}{\sqrt{n+1}+\sqrt n}
 \leq\frac{\theta}{\sqrt n},\qquad
 \sinh(\delta_n)\leq\frac{\sinh\theta}{\sqrt n},
\]
where the second inequality follows from convexity of $\sinh$ on
$[0,\infty)$ and $\sinh0=0$. Since $\theta\leq1/8$, we have
$\sinh\theta\leq2\theta$. Using Eq.~\eqref{qa:weight} and
$\lambda(T)=q/[2(p+qT)]$, we obtain
\begin{align*}
 4\sinh(\delta_n)\gamma(t)\|Q_{n+1}CQ_n\|
 &\leq4J\sqrt{\frac{rq}{2\lambda(T)}}\,\sinh\theta\sqrt{n(n+1)}\\
 &\leq8J\sqrt{\frac{rq}{2\lambda(T)}}\,\theta\sqrt{n(n+1)}\\
 &\leq\frac{\lambda(T)}{\sqrt2}\sqrt{n(n+1)}
 \leq\lambda(T)\sqrt{n(n+1)}.
\end{align*}
Consequently each summand in the second sum of
Eq.~\eqref{qa:weighted-identity} is bounded by
\[
 \lambda(T)\sqrt{n(n+1)}\|g_n\|\|g_{n+1}\|
 \leq\frac{\lambda(T)}{2}
       \bigl(n\|g_n\|^2+(n+1)\|g_{n+1}\|^2\bigr).
\]
Each degree occurs in at most two of these bounds. Summing them and
using $\lambda(t)\geq\lambda(T)$ proves
Eq.~\eqref{qa:energy-inequality}.
Since $\sum_{n=1}^\ell n\|g_n\|^2\geq\sum_{n=1}^\ell\|g_n\|^2$,
Eq.~\eqref{qa:energy-inequality} implies
\[
 \frac{d}{dt}\left(e^{\lambda(T)t}\|v(t)\|_S^2\right)\leq0.
\]
Thus
$\|v(t)\|_S^2\leq e^{-\lambda(T)t}\|v(0)\|_S^2$.
Applying this bound to $v=\psi_\ell$ and using
Eq.~\eqref{qa:initial-weight} proves
Eq.~\eqref{qa:uniform-weight}.
Integrating Eq.~\eqref{qa:energy-inequality} gives
Eq.~\eqref{qa:integrated-weight}.
For the last claim, $\lambda(t-s)$ and $\gamma(t-s)$ satisfy the bounds
in Eq.~\eqref{qa:projection-parameters} for $0\leq s\leq t$.
Changing the sign of $C_\ell$ leaves the coupling norms unchanged.
The same argument therefore gives the stated $S$-norm bound.
\end{proof}

So far the domain of the operators $A$ and $C$ was defined as $\calF_0\cap \calF_{\mathrm{poly}}$.
From now on we extend the domain of $A$ and $C$ to vectors $v\in \calF_0$ satisfying condition of the following lemma. 
\begin{lemma}
\label{lemma:Sobolev}
For any  vector $v\in\calF_0$ satisfying
\be
\label{domain_def}
\sum_{n=1}^{\infty}(n+1)^3\|Q_nv\|^2<\infty
\ee
 there exist limits
\[
Av:=\lim_{k\to\infty}A\Pi_kv
\quad \mbox{and} \quad
Cv:=\lim_{k\to\infty}C\Pi_kv.
\]
The limits are taken in the norm of $\calF_0$.
\end{lemma}
For any vector $v\in \calF_0$ satisfying Eq.~(\ref{domain_def}) we set
$K(t)v=-\lambda(t)Av+\gamma(t)Cv$.
\begin{proof}[\bf Proof of Lemma~\ref{lemma:Sobolev}]
Fix integers $k\geq2$ and $\ell\ge k+2$.
Since $AQ_n=nQ_n$ and the $n$-particle subspaces are pairwise orthogonal, one has
\[
\|A(\Pi_\ell-\Pi_k)v\|^2
=\sum_{n=k+1}^\ell n^2\|Q_nv\|^2
\leq\sum_{n=k+1}^{\infty}(n+1)^3\|Q_nv\|^2.
\]
The righthand side goes to zero in the limit $k\to \infty$ due to Eq.~(\ref{domain_def}), proving existence of 
the limit $Av=\lim_{k\to\infty}A\Pi_kv$.

Consider now the limit $Cv=\lim_{k\to\infty}C\Pi_kv$. Pairwise orthogonality of $n$-particle subspaces gives
\[
\|C(\Pi_\ell-\Pi_k)v\|^2 = \| \sum_{n=0}^{\infty} Q_n C(\Pi_\ell-\Pi_k)v\|^2 = \sum_{n=0}^{\infty} \|Q_n C(\Pi_\ell-\Pi_k)v \|^2.
\]
By Lemma~\ref{qa:blocks}, $Q_n C Q_m =0$ unless $|n-m|=1$. Thus 
\[
Q_nC(\Pi_\ell-\Pi_k)v=
\begin{cases}
Q_nCQ_{n+1}v,& n=k,\ k+1,\\
Q_nC(Q_{n-1}+Q_{n+1})v,& k+2\le n\le \ell-1,\\
Q_nCQ_{n-1}v,& n=\ell,\ \ell+1,\\
0,&\text{otherwise}.
\end{cases}
\]
Using the triangle inequality and 
bounding the norms $\|Q_n C Q_{n-1}\|$ and $\|Q_n C Q_{n+1}\|$ using Eq.~\eqref{qa:block-bound}, gives
\[
\|C(\Pi_\ell-\Pi_k)v\|^2
\leq 4J^2r\sum_{n=k+1}^{\infty}(n+1)^3\|Q_nv\|^2.
\]
The righthand side goes to zero in the limit $k\to \infty$ due to Eq.~(\ref{domain_def}),
proving existence of 
the limit $Cv=\lim_{k\to\infty}C\Pi_kv$.
\end{proof}

The following theorem is the main technical result of this section.
It shows that the projection error $\|\psi(t)-\psi_k(t)\|$ decays
as  $\exp[-\Omega(\sqrt{k})]$, with a prefactor and decay rate
independent of the dimension $N$.
Below we say that a sequence of vector-valued functions $\psi_k:[0,T]\to\calF_0$ converges uniformly 
to $\psi:[0,T]\to\calF_0$ if
\[
 \lim_{k\to\infty} \; \sup_{t\in[0,T]} \;
 \|\psi(t)-\psi_k(t)\|=0,
\]
where $\|v\|^2=\sum_{\substack{\mm\in\ZZ_{\geq0}^N\\\mm\ne0}}|v_{\mm}|^2$
is the Hilbert-space norm on $\calF_0$.

\begin{theorem}[\bf projection error]\label{qa:projection}
The sequence of functions $\psi_k\, : \, [0,T]\to \calF_0$ defined in Eq.~(\ref{qa:projected-ode})
converges uniformly to some function $\psi\, : \, [0,T] \to \calF_0$.
For every $k\geq2$ and $0\leq t\leq T$,
\begin{align}
 \|\psi(t)-\psi_k(t)\|
 &\leq \frac{\sqrt{e^{2\|\widetilde Y\|^2}-1}}{16\theta^2}\,e^{-(\sqrt{k+1}-1)\theta},
 \label{qa:projection-simple}
\end{align}
where $\theta>0$ is defined by Eq.~(\ref{qa:weight}).
Moreover, $\|\psi(t)\|_S^2\leq \bigl(e^{2\|\widetilde Y\|^2}-1\bigr)e^{-\lambda(T)t}$, and $\psi$ is
the unique solution of
\begin{equation}\label{qa:second-quantized-ke}
 \frac{d\psi(t)}{dt}=K(t)\psi(t),\qquad
 \psi(0)\text{ given by Eq.~\eqref{qa:initial-vector}},
\end{equation}
among all functions $v\in C^1([0,T],\calF_0)$ satisfying, for every
$t\in[0,T]$,
\begin{align}
 \sum_{n=1}^{\infty}(n+1)^3\|Q_nv(t)\|^2&<\infty\quad \mbox{and} \quad
 \lim_{s\to t}\sum_{n=1}^{\infty}(n+1)^3
       \|Q_n(v(s)-v(t))\|^2=0.\label{qa:dm}
\end{align}
\end{theorem}

\begin{proof}
Before showing Eq.~\eqref{qa:projection-simple}, we first show the sharper statement
\begin{align}
    \|\psi(t)-\psi_k(t)\|
 &\leq \sqrt{e^{2\|\widetilde Y\|^2}-1}\sqrt{1+\frac{J^2rqk}{2\lambda(T)^3}}\,
                 e^{-2(\sqrt{k+1}-1)\theta}.
 \label{qa:projection-sharp}
\end{align}
Fix $\ell>k$. The projected initial vectors satisfy
$\Pi_k\psi_\ell(0)=\psi_k(0)$. Since $C$ couples only adjacent degrees by Lemma~\ref{qa:blocks},
\[
 \frac{d}{dt}(\Pi_k\psi_\ell-\psi_k)
 =K_k(t)(\Pi_k\psi_\ell-\psi_k)
   +\gamma(t)\Pi_k CQ_{k+1}\psi_\ell.
\]
The second term lies in the subspace with exactly $k$ particles, so
\begin{align*}
 \frac{d}{dt}\|\Pi_k\psi_\ell-\psi_k\|^2
 &=-2\lambda(t)\|\sqrt A(\Pi_k\psi_\ell-\psi_k)\|^2 +2\gamma(t)\operatorname{Re}
       \ip{Q_k(\psi_\ell-\psi_k)}{CQ_{k+1}\psi_\ell}.
\end{align*}
By Eq.~\eqref{qa:block-bound}, skew-symmetry of $C$, and $2uv\leq u^2+v^2$,
\begin{align*}
 2\gamma(t)\left|\ip{Q_k(\psi_\ell-\psi_k)}{CQ_{k+1}\psi_\ell}\right|
 &\leq\lambda(T)k\|Q_k(\psi_\ell-\psi_k)\|^2 +\frac{J^2rqk(k+1)}{2\lambda(T)^2}
                  \|Q_{k+1}\psi_\ell\|^2.
\end{align*}
Since $k\|Q_k(\psi_\ell-\psi_k)\|^2
\leq\|\sqrt A(\Pi_k\psi_\ell-\psi_k)\|^2$ and
$\lambda(t)\geq\lambda(T)$, it follows that
\begin{align*}
 \frac{d}{dt}\|\Pi_k\psi_\ell-\psi_k\|^2
 &\leq-\lambda(T)\|\sqrt A(\Pi_k\psi_\ell-\psi_k)\|^2 +\frac{J^2rqk(k+1)}{2\lambda(T)^2}
                  \|Q_{k+1}\psi_\ell\|^2.
\end{align*}
Integrating and applying Eq.~\eqref{qa:integrated-weight} yields
\begin{align*}
 \|\Pi_k\psi_\ell(t)-\psi_k(t)\|^2
 &\leq\frac{J^2rqk(k+1)}{2\lambda(T)^2}
       \frac{\bigl(e^{2\|\widetilde Y\|^2}-1\bigr)e^{-2S(k+1)}}{\lambda(T)(k+1)}\\
 &=\bigl(e^{2\|\widetilde Y\|^2}-1\bigr)\frac{J^2rqk}{2\lambda(T)^3}\,e^{-2S(k+1)}.
\end{align*}
The remaining degrees satisfy
\[
 \|(I-\Pi_k)\psi_\ell(t)\|^2
 \leq e^{-2S(k+1)}\|\psi_\ell(t)\|_S^2
 \leq \bigl(e^{2\|\widetilde Y\|^2}-1\bigr)e^{-2S(k+1)}.
\]
These two errors have orthogonal supports, so
\begin{equation}\label{qa:finite-comparison}
 \|\psi_\ell(t)-\psi_k(t)\|^2
 \leq \bigl(e^{2\|\widetilde Y\|^2}-1\bigr)\left(1+\frac{J^2rqk}{2\lambda(T)^3}\right)e^{-2S(k+1)}.
\end{equation}
The right-hand side tends to zero as $k\to\infty$, uniformly in
$\ell>k$ and $t\in[0,T]$. Thus $\psi_k$ has a uniform limit $\psi$,
and Eq.~\eqref{qa:projection-sharp} follows by taking $\ell\to\infty$.
Passing to the limit in each finite sum  also gives
\be
\label{psi(t)_S_norm}
\|\psi(t)\|_S^2\leq \bigl(e^{2\|\widetilde Y\|^2}-1\bigr)e^{-\lambda(T)t}.
\ee 
To deduce Eq.~\eqref{qa:projection-simple}
from Eq.~\eqref{qa:projection-sharp}, we use
\[
 \sqrt{1+\frac{J^2rqk}{2\lambda(T)^3}}\leq1+\frac{J\sqrt{rq(k+1)}}{\sqrt2\,\lambda(T)^{3/2}},\qquad
 (\sqrt{k+1}-1)e^{-(\sqrt{k+1}-1)\theta}\leq\frac1{e\theta}.
\]
By Eq.~\eqref{qa:weight},
\[
 \frac{J\sqrt{rq}}{\sqrt2\,\lambda(T)^{3/2}}
 \leq\frac1{8\sqrt2\,\theta},\qquad \theta\leq\frac18.
\]
Hence
\begin{align*}
 1+\frac{J\sqrt{rq}}{\sqrt2\,\lambda(T)^{3/2}}
       \left(1+\frac1{e\theta}\right)
 &\leq\frac1{\theta^2}
       \left(\frac1{64}+\frac1{64\sqrt2}+\frac1{8e\sqrt2}\right)\\
 &\leq\frac1{16\theta^2}.
\end{align*}
These estimates prove Eq.~\eqref{qa:projection-simple}.

In fact, the convergence is uniform even after weighting
the squared norm of each $n$-particle  component by $(n+1)^3$:
\begin{align}
 \lim_{k\to\infty}\sup_{0\leq t\leq T}
 \sum_{n=1}^{\infty}(n+1)^3
 \|Q_n(\psi_k(t)-\psi(t))\|^2=0.\label{qa:weighted-cube}
\end{align}
Indeed, for any integer $d\geq1$, the bounds Eqs.~(\ref{qa:uniform-weight},\ref{psi(t)_S_norm})  imply
\[
 \sum_{n=d+1}^{\infty}(n+1)^3\|Q_n(\psi_k(t)-\psi(t))\|^2
 \leq4\bigl(e^{2\|\widetilde Y\|^2}-1\bigr)\sup_{n>d}(n+1)^3e^{-2S(n)}.
\]
The right-hand side tends to zero as $d\to\infty$, uniformly in
$k$ and $t$. On the finitely many degrees $n\leq d$, convergence
follows from Eq.~\eqref{qa:projection-sharp}. This implies Eq.~\eqref{qa:weighted-cube}; since each $\psi_k$ is continuous and has finite degree support, this also proves Eq.~\eqref{qa:dm} in the theorem.

We now show Eq.~\eqref{qa:second-quantized-ke}. 
For every $v\in\calF_0$ satisfying Eq.~\eqref{domain_def},
the coupling  bound Eq.~\eqref{qa:block-bound} implies
\begin{equation}\label{qa:operator-domain}
 \|Cv\|\leq2J\sqrt r\,
 \left(\sum_{n=1}^{\infty}(n+1)^3\|Q_nv\|^2\right)^{1/2}.
\end{equation}
Since $\psi_k(t)\in\calH_k$ and $C$ couples only particle numbers
differing by one, we have
\[
 K_k(t)\psi_k(t)-K(t)\psi(t)
 =K(t)(\psi_k(t)-\psi(t))
  -\gamma(t)Q_{k+1}CQ_k\psi_k(t).
\]
The first term tends uniformly to zero by Eqs.~\eqref{qa:weighted-cube}
and~\eqref{qa:operator-domain}, together with $AQ_n=nQ_n$ and the
boundedness of $\lambda(t)$ and $\gamma(t)$ on $[0,T]$.
For the second term, Eq.~\eqref{qa:projection-parameters} and
Eq.~\eqref{qa:uniform-weight} with $\ell=k$ give
\[
 \|\gamma(t)Q_{k+1}CQ_k\psi_k(t)\|
 \leq J\sqrt{r(p+qT)}\,k\sqrt{k+1}\,e^{-S(k)}
       \sqrt{e^{2\|\widetilde Y\|^2}-1}.
\]
The right-hand side tends to zero as $k\to\infty$, independently of $t$.
Thus $K_k(t)\psi_k(t)\to K(t)\psi(t)$ uniformly on $[0,T]$.

For each finite cutoff $k$, Eq.~\eqref{qa:projected-ode}
is a finite-dimensional linear ODE with continuous coefficients.
By the fundamental theorem of calculus, it is equivalent to
the integral equation
\[
 \psi_k(t)=\psi_k(0)+\int_0^tK_k(u)\psi_k(u)\,du.
\]
Taking the limit $k\to\infty$ in this identity proves
Eq.~\eqref{qa:second-quantized-ke} and continuous differentiability.

Finally, Lemma~\ref{qa:blocks} shows that $C$ is
skew-symmetric on $\calF_0\cap\calF_{\mathrm{poly}}$.
Let $u,v\in\calF_0$ satisfy Eq.~\eqref{domain_def}.
Their truncations $\Pi_k u$ and $\Pi_k v$ belong to
$\calF_0\cap\calF_{\mathrm{poly}}$, so
\[
 \ip{\Pi_k u}{C\Pi_k v}=-\ip{C\Pi_k u}{\Pi_k v}.
\]
By Lemma~\ref{lemma:Sobolev}, $\Pi_k u\to u$ and
$C\Pi_k u\to Cu$ in norm, and likewise for $v$.
Taking the limit gives $\ip{u}{Cv}=-\ip{Cu}{v}$.
In particular, taking $u=v=w$ gives $\operatorname{Re}\ip{w}{Cw}=0$.
The difference $w$
of two solutions of Eq.~\eqref{qa:second-quantized-ke} in the stated class therefore satisfies
\[
      \frac{d}{dt}\|w(t)\|^2
      =-2\lambda(t)\sum_{n=1}^{\infty}n\|Q_nw(t)\|^2
      \le0.
      \]
If the initial vectors agree, then $w(0)=0$ and hence $w(t)=0$
for every $t\in[0,T]$.
\end{proof}

The constants in Eqs.~\eqref{qa:projection-simple} and \eqref{qa:projection-sharp} 
 depend on $J,r,p,q,T$, and $\|Y\|$,
but not on $N$.

\subsection{Probability density and regularity}
\label{qa:pointwise}

We next show that the Hermite coefficients
of the correction $h_t(x)$ in Lemma~\ref{qa:density} are given by $\psi(t)$.

\begin{lemma}\label{qa:identification}
For every $t\in[0,T]$, $\psi(t)$ is the vector of Hermite
coefficients of the correction function $h_t(x)$ from
Lemma~\ref{qa:density}, that is,
\[
 \la\mm|\psi(t)\ra=\ip{H_{\mm}}{h_t}_{\mu}
 \qquad\text{for all }\mm\ne0.
\]
Consequently, the PDF $\widetilde\pi_t(x)$ describing the rescaled process $\widetilde X(t)$ satisfies
\begin{equation}\label{qa:pdf-expansion}
 \widetilde\pi_t(x)=\mu(x)
 \left[1+\sum_{\substack{\mm\in\ZZ_{\geq0}^N\\\mm\ne0}}\la\mm|\psi(t)\ra H_{\mm}(x)\right]
\end{equation}
almost everywhere, where the series converges in $L^2(\mu)$.
Moreover,
$\|\psi(t)\|=\|h_t\|_{L^2(\mu)}\leq \sqrt{e^{\|\widetilde Y\|^2}-1}$.
\end{lemma}

\begin{proof}
Let $\xi(t)$ be the Hermite coefficient vector of $h_t$.
Lemma~\ref{qa:density} gives
$\|\xi(t)\|\leq \sqrt{e^{\|\widetilde Y\|^2}-1}$ and, for every 
polynomial  $\phi$,
\begin{equation}\label{qa:coefficient-moments}
 \frac{d}{dt}\ip{\phi}{\xi(t)}
 =\ip{K(t)^\dagger\phi}{\xi(t)}.
\end{equation}
Fix $t\leq T$ and a vector $\phi$ supported in degrees
$1,\ldots,d_\phi$. For $k\geq\max\{2,d_\phi\}$, define
\[
 z_k(u)=\calV_k(t,u)^\dagger\phi,
 \qquad \frac{dz_k(u)}{du}=-K_k(u)^\dagger z_k(u),\qquad z_k(t)=\phi.
\]
With the change of variables $s=t-u$, its equation becomes
\[
 \frac{d}{ds}z_k(t-s)
 =\bigl[-\lambda(t-s)A_k-\gamma(t-s)C_k\bigr]z_k(t-s).
\]
Lemma~\ref{qa:weighted-energy} thus implies
\[
 \|z_k(u)\|_S\leq\|\phi\|_S
 \leq e^{S(d_\phi)}\|\phi\|,\qquad
 \|Q_kz_k(u)\|\leq e^{S(d_\phi)-S(k)}\|\phi\|.
\]
Applying Eq.~\eqref{qa:coefficient-moments} to the coefficients of
$z_k(u)$ and differentiating the inner product gives
\begin{align*}
 \frac{d}{du}\ip{z_k(u)}{\xi(u)}
 &=\ip{\frac{dz_k(u)}{du}+K(u)^\dagger z_k(u)}{\xi(u)} = \ip{(I-\Pi_k)K(u)^\dagger z_k(u)}{\xi(u)}.
\end{align*}
The Hermite generating function gives $\Pi_k\xi(0)=\psi_k(0)$.
Integration therefore yields
\[
 \ip{\phi}{\xi(t)-\psi_k(t)}
 =\int_0^t\ip{(I-\Pi_k)K(u)^\dagger z_k(u)}{\xi(u)}\,du.
\]
The operator in the integrand only couples degree $k$ to degree
$k+1$. Therefore
\[
 \left|\ip{\phi}{\xi(t)-\psi_k(t)}\right|
 \leq TJ\sqrt{\frac{rq}{2\lambda(T)}}\, k\sqrt{k+1}\sqrt{e^{\|\widetilde Y\|^2}-1}\,
       e^{S(d_\phi)-S(k)}\|\phi\|.
\]
The right-hand side tends to zero as $k\to\infty$. By
Theorem~\ref{qa:projection}, $\psi_k(t)\to\psi(t)$, so
$\ip{\phi}{\xi(t)}=\ip{\phi}{\psi(t)}$ for every 
 $\phi\in \calF_{\poly}$. Since $\calF_{\poly}$ is  dense in $\calF_0$, this proves
$\xi(t)=\psi(t)$.
\end{proof}

The bound of Theorem~\ref{qa:projection} also gives
convergence of the Hermite expansion and its derivatives, as we now show.

\begin{theorem}[\bf Kolmogorov equation]\label{qa:classical-ke}
The series in Eq.~\eqref{qa:pdf-expansion} converges absolutely and
uniformly on $[0,T]\times B$ for every compact $B\subset\RR^N$.
The same holds after any fixed number of spatial derivatives, and
after one time derivative together with any fixed number of spatial
derivatives. The resulting PDF $\widetilde\pi_t(x)$  is nonnegative, continuously
differentiable in time, and smooth in space. It satisfies
\begin{equation}\label{qa:forward-ke}
 \partial_t\widetilde\pi_t
 =\lambda(t)\bigl[\Delta\widetilde\pi_t+
                          \nabla\cdot(x\widetilde\pi_t)\bigr]
   -\gamma(t)f\cdot\nabla\widetilde\pi_t
\end{equation}
for every $x\in\RR^N$ and $t\in[0,T]$, with initial density
$\mu(x-\widetilde Y)$ and one-sided time derivatives at the endpoints.
The projected Hermite sums converge locally uniformly with the same
derivatives.
\end{theorem}

\begin{proof}
For $n\geq1$, we apply Fact~\eqref{qa:mehler-fac} with $u=n/(n+1)$. Since
$u^{-n}\leq e$, $(1-u^2)^{-1}\leq n+1$, and $u/(1+u)\leq1/2$,
keeping the degree-$n$ term on the left-hand side gives
\begin{equation}\label{qa:hermite-compact}
 \sum_{\substack{\mm\in\ZZ_{\geq0}^N\\|\mm|=n}}|H_{\mm}(x)|^2
 \leq e(n+1)^{N/2}e^{R^2/2},\qquad \|x\|\leq R.
\end{equation}
The same bound holds for $n=0$.
For a multi-index $\alpha$, repeated differentiation gives
\[
 \partial^\alpha H_{\mm}
 =\sqrt{\frac{\mm!}{(\mm-\alpha)!}}H_{\mm-\alpha}
\]
when $\mm\geq\alpha$, and zero otherwise. The factorial ratio is
at most $n^{|\alpha|}$ when $|\mm|=n$. Applying
Eq.~\eqref{qa:hermite-compact} at degree $n-|\alpha|$ therefore yields
\begin{equation}\label{qa:hermite-derivatives}
 \sum_{\substack{\mm\in\ZZ_{\geq0}^N\\|\mm|=n}}|\partial^\alpha H_{\mm}(x)|^2
 \leq e(n+1)^{N/2+|\alpha|}e^{R^2/2}.
\end{equation}
By Cauchy--Schwarz and Theorem~\ref{qa:projection},
\begin{equation}\label{qa:absolute-derivative-tail}
\begin{aligned}
 \sup_{t\leq T,\,\|x\|\leq R}
 \sum_{\substack{\mm\in\ZZ_{\geq0}^N\\|\mm|=n}}|\la\mm|\psi(t)\ra\partial^\alpha H_{\mm}(x)|
 &\leq e^{1/2+R^2/4}(n+1)^{N/4+|\alpha|/2}
          \sup_{t\leq T}\|Q_n\psi(t)\|\\
 &\leq e^{1/2+R^2/4}\sqrt{e^{2\|\widetilde Y\|^2}-1}(n+1)^{N/4+|\alpha|/2}e^{-S(n)}.
\end{aligned}
\end{equation}
The last expression is summable in $n$, proving absolute and locally
uniform convergence of every spatially differentiated series.

To bound the time derivative, use $d\psi(t)/dt=K(t)\psi(t)$ and
Eq.~\eqref{qa:block-bound}:
\begin{align*}
 \left\|Q_n\frac{d\psi(t)}{dt}\right\|
 &\leq\lambda(0)n\|Q_n\psi(t)\|
      +J\sqrt{\frac{rq}{2\lambda(T)}}\,(n-1)\sqrt n\,\|Q_{n-1}\psi(t)\|\\
 &\quad +J\sqrt{\frac{rq}{2\lambda(T)}}\, n\sqrt{n+1}\,\|Q_{n+1}\psi(t)\|.
\end{align*}
The second term is absent when $n=1$. Consecutive weights have
bounded ratios, since $0\leq S(n+1)-S(n)\leq\theta$. Thus there
is a constant $c$ depending only on $\lambda(0),J,r,q,\lambda(T),\theta$ such that
\[
 \sup_{t\leq T}\left\|Q_n\frac{d\psi(t)}{dt}\right\|
 \leq c\sqrt{e^{2\|\widetilde Y\|^2}-1}(n+1)^{3/2}e^{-S(n)}.
\]
Combining this estimate with Eq.~\eqref{qa:hermite-derivatives}
gives a summable bound for the series after one time derivative and
any fixed spatial derivatives. This justifies differentiating the
Hermite expansion term by term. The same estimates hold uniformly
for $\psi_k$ and $d\psi_k/dt$. Their convergence on each finite set of
degrees, together with the summable bounds, proves the stated
convergence of the projected sums and their derivatives.

Set $h(t,x)=\sum_{\substack{\mm\in\ZZ_{\geq0}^N\\\mm\ne0}}\la\mm|\psi(t)\ra H_{\mm}(x)$.
Lemma~\ref{qa:blocks} and the termwise differentiations give
\[
 \partial_t h=\lambda(t)(\Delta-x\cdot\nabla)h
                   -\gamma(t)f\cdot\nabla h.
\]
Since $\nabla\mu=-x\mu$ and $x\cdot f(x)=0$,
\[
 \Delta(\mu h)+\nabla\cdot(x\mu h)
 =\mu(\Delta h-x\cdot\nabla h),\qquad
 f\cdot\nabla\mu=0.
\]
Also $\Delta\mu+\nabla\cdot(x\mu)=0$. Multiplying the equation
for $h$ by $\mu$ proves Eq.~\eqref{qa:forward-ke} for
$\widetilde\pi_t=\mu(1+h)$.
At $t=0$, the Hermite generating function gives
\[
 1+h(0,x)
 =\sum_{\mm\in\ZZ_{\geq0}^N}\frac{\widetilde Y^{\mm}}{\sqrt{\mm!}}H_{\mm}(x)
 =e^{\widetilde Y\cdot x-\|\widetilde Y\|^2/2}
 =\frac{\mu(x-\widetilde Y)}{\mu(x)},
\]
which establishes the initial condition.
By Lemma~\ref{qa:identification}, $\widetilde\pi_t$ agrees almost
everywhere with the SDE density. Its continuity then implies
nonnegativity everywhere, and $\int h(t,x)\mu(x)\,dx=0$ gives
$\int\widetilde\pi_t(x)\,dx=1$.
\end{proof}

\subsection{Observable estimation}
\label{qa:readout}

Let $|\psi_{\mathrm{out}}\ra$ be the vector of Hermite coefficients of
$u_0(\sqrt{\frac{q}{2\lambda(T)}}\,x)-\bar u$, where
\[
 \bar u=\int u_0(\sqrt{\frac{q}{2\lambda(T)}}\,x)\mu(x)\,dx.
\]
Using $H_1(x)=x$ and $H_2(x)=(x^2-1)/\sqrt2$, the three possible
observables give
\begin{equation}\label{qa:readout-table}
\begin{array}{c|c|c}
 u_0(x)&\bar u&|\psi_{\mathrm{out}}\ra\\ \hline
 x_i&0&\sqrt{\frac{q}{2\lambda(T)}}\,|e_i\ra\\
 x_ix_j,\ i\ne j&0&\frac{q}{2\lambda(T)}\,|e_i+e_j\ra\\
 x_i^2&\frac{q}{2\lambda(T)}&\frac{q}{\sqrt2\,\lambda(T)}\,|2e_i\ra
\end{array}
\end{equation}
Thus $|\psi_{\mathrm{out}}\ra\in\calH_k$ for every $k\geq2$, and
its norm $B=\|\psi_{\mathrm{out}}\|$ satisfies
$B\leq\sqrt2(1+T)$ because $\frac{q}{2\lambda(T)}\leq1+T$.
Orthonormality of the Hermite polynomials and
Lemma~\ref{qa:identification} imply
\begin{equation}\label{qa:readout-identity}
\begin{aligned}
 v&=\int\widetilde\pi_T(x)u_0(\sqrt{\frac{q}{2\lambda(T)}}\,x)\,dx
    =\bar u+\ip{\psi_{\mathrm{out}}}{\psi(T)},\\
 v_k&=\bar u+\ip{\psi_{\mathrm{out}}}{\psi_k(T)}.
\end{aligned}
\end{equation}
Consequently, Cauchy--Schwarz and Eq.~\eqref{qa:projection-simple} give
\begin{equation}\label{qa:scalar-error}
\begin{aligned}
 |v-v_k|
 &\leq B\|\psi(T)-\psi_k(T)\|\\
 &\leq \frac{B\sqrt{e^{2\|\widetilde Y\|^2}-1}}{16\theta^2}
       e^{-(\sqrt{k+1}-1)\theta}.
\end{aligned}
\end{equation}
For $Y\ne0$, choose the smallest integer $k\geq2$ satisfying
\begin{equation}\label{qa:explicit-cutoff}
 (\sqrt{k+1}-1)\theta
 \geq\|\widetilde Y\|^2+\log\!\left(\frac{3B}{16\epsilon\theta^2}\right).
\end{equation}
Since $\sqrt{e^{2\|\widetilde Y\|^2}-1}\leq e^{\|\widetilde Y\|^2}$,
Eqs.~\eqref{qa:scalar-error} and~\eqref{qa:explicit-cutoff} give
$|v-v_k|\leq\epsilon/3$. To determine the size of the cutoff, use
$B\leq\sqrt2(1+T)$ and
\[
 \theta^{-1}=O\!\left(1+\frac{J\sqrt{rq}}{\sqrt2\,\lambda(T)^{3/2}}\right).
\]
These estimates and Eq.~\eqref{qa:explicit-cutoff} yield
\begin{equation}\label{qa:cutoff-scaling}
\begin{aligned}
 k=O\!\Bigg(&\left(1+\frac{J\sqrt{rq}}{\sqrt2\,\lambda(T)^{3/2}}\right)^2 \left[1+\|\widetilde Y\|^2+\log(1+T)
    +\log\!\left(1+\frac{J\sqrt{rq}}{\sqrt2\,\lambda(T)^{3/2}}\right)
    +\log(\epsilon^{-1})\right]^2\Bigg).
\end{aligned}
\end{equation}
Using
\[
 \|\widetilde Y\|^2=\|Y\|^2/p,\qquad
 \lambda(T)^{-1}=2(p+qT)/q,
\]
we conclude that $k$ is
polynomial in $T,J,r,p^{-1},q^{-1},\|Y\|$, and
$\log(\epsilon^{-1})$.

\subsection{Quantum implementation}
\label{qa:quantum-implementation}

Before describing the algorithm, we recall the quantum algorithmic primitives that we will use. A \emph{block-encoding} of matrix $A$ is a unitary $U$ acting on a data
register and $b$ ancilla qubits such that
\[
 (\la0^b|\otimes I)U(|0^b\ra\otimes I)=A/\alpha
\]
for normalization $\alpha > 0$. The \emph{linear combination of Hamiltonian simulations} (LCHS) method allows us to implement dissipative evolution using ordinary Hamiltonian
simulation \cite{an2023linear}. Consider the nonunitary evolution
\[
 \frac{d}{dt}v(t)=-(L(t)+iH(t))v(t),
\]
where $L(t)$ and $H(t)$ are Hermitian and
$L(t)\succeq0$. The LCHS method expresses
its propagator as a weighted integral of unitary
evolutions generated by Hermitian matrices
$zL(t)+H(t)$ with real $z$: in the identity
\begin{align*}
 \mathcal T\exp\left(
   -\int_0^T(L(t)+iH(t))\,dt\right) =\int_{-\infty}^{\infty}
   \frac{dz}{\pi(1+z^2)}
   \mathcal T\exp\left(
     -i\int_0^T(zL(t)+H(t))\,dt\right),
\end{align*}
the inner integrand is unitary for every real $z$. We use the improved LCHS construction of Low and Somma
\cite{low2025optimal}, which shows the following result.

\begin{lemma}[\bf LCHS simulation]\label{qa:lchs}
Let $L(t)\succeq0$ and $H(t)=H(t)^\dagger$ be
continuously differentiable, and assume we are given access to controlled block encodings of
$L(t)$ and $H(t)$ with normalization at most
$\alpha$ and with known bounds on their time derivatives. For any $0<\eta<1/2$, there is a quantum circuit
$U$ acting on the data register and $b$ ancilla
qubits such that
\begin{align}
 \bigg\|
 &\nu(\la0^b|\otimes I)U(|0^b\ra\otimes I) -\mathcal T\exp\left(
   -\int_0^T(L(t)+iH(t))\,dt\right)
 \bigg\|\leq\eta
 \label{qa:lchs-block}
\end{align}
for a known normalization $\nu = O(1)$ bounded by a universal constant independent of $T$, $\alpha$, and $\eta$. The circuit uses $\widetilde O(1+T\alpha)$ queries to the block-encodings, where the tilde suppresses polylogarithmic factors in the accuracy and simulation parameters. Its additional gate and space costs are polynomial in the precision and the
cost of implementing the controlled encodings.
\end{lemma}

For any input $|\phi\ra$, the output of the circuit in Lemma~\ref{qa:lchs} has the form
\begin{align*}
 U(|0^b\ra|\phi\ra)
 &=\frac{1}{\nu}|0^b\ra\left(
   \mathcal T\exp\left(
   -\int_0^T(L(t)+iH(t))\,dt\right)|\phi\ra
   +|\mathrm{err}\ra\right)
   +|\!\perp\ra,
\end{align*}
where $\|\mathrm{err}\|\leq\eta$, and
$(\la0^b|\otimes I)|\!\perp\ra=0$.
Thus matrix elements of the evolution
can be estimated using a Hadamard test.

We now describe a quantum algorithm for estimating
$\ip{\psi_{\mathrm{out}}}{\psi_k(T)}$.  Throughout this subsection, we restrict the projected operators and the time evolution operator 
to the finite-dimensional Hilbert space $\calH_k$. 
This will give us the observable for the SDE since, by Eq.~\eqref{qa:readout-identity}, the observable is given by
\begin{align}
 v&=\bar u+\ip{\psi_{\mathrm{out}}}{\psi(T)},&
 v_k&=\bar u+\ip{\psi_{\mathrm{out}}}{\psi_k(T)}.
 \label{qa:implementation-target}
\end{align}
for $\bar u$ defined in Eq.~\eqref{qa:readout-table}. Throughout this subsection, assume
$Y\ne0$ and $Jr>0$, and choose $k$ as in Eq.~\eqref{qa:explicit-cutoff}, so that
$|v-v_k|\leq\epsilon/3$. It therefore suffices to estimate the matrix element $\ip{\psi_{\mathrm{out}}}{\psi_k(T)}$ to additive error $2\epsilon/3$ and add $\bar u$.

We refer to the main register for the algorithm as the \emph{data register} $\mathsf D=(\mathsf D_1,\ldots,\mathsf D_k)$. It consists of $k$ registers of $d = \lceil\log_2(N+1)\rceil$ qubits each, and it encodes $|\mm\ra_{\mathsf D}$ with a sorted list containing $m_i$ copies of $i$ and $k-|\mm|$ zeros. (Recall that the quantum states used for evolution lie in $\calH_k$.) We also use a register $\mathsf N$ of $\lceil\log_2(k+1)\rceil$ qubits
to store $|\mm|$, and a register $\mathsf R$ of
$\lceil\log_2(k!)\rceil$ qubits to store a permutation rank. Additional temporary work registers will be denoted by $\mathsf W$; they will start in the all zeros state and are uncomputed after use.

All projected operators are understood to act as zero outside the
subspace encoding $\calH_k$.
This convention can be enforced by coherent input and output validity
checks, included in the block-encoding success flags, with
$\poly(k,\log N)$ overhead.

\paragraph{Prepare the initial condition $Y$.}
The oracle-based input model supplies $\|Y\|$ classically
and provides the unitary $\mathsf{Val}_Y$.
Applying this oracle to an index register $\mathsf Q$ gives
\begin{equation}\label{qa:Y-state}
 \mathsf{Val}_Y|0\ra_{\mathsf Q}
 =|Y\ra_{\mathsf Q}
 =\frac1{\|Y\|}\sum_{i=1}^N Y_i|i\ra_{\mathsf Q}.
\end{equation}
Below we apply this oracle to individual registers
$\mathsf D_a$, using its controlled version when needed.
In the succinct input model, this oracle is implemented
as described in Lemma~\ref{input:sparse-oracles}.

\paragraph{Prepare the initial and readout vectors.}

We will use the following standard state-preparation
procedure~\cite{grover2002creating}.
Given nonnegative weights on binary labels, let $w_z$
be the total weight of labels beginning with the prefix $z$.
Starting with an all-zero register, prepare its bits successively.
Conditioned on the previously prepared prefix $z$, apply
the rotation
\begin{equation}\label{qa:prefix-rotation}
 |0\ra\longmapsto
 \sqrt{\frac{w_{z0}}{w_z}}|0\ra
 +\sqrt{\frac{w_{z1}}{w_z}}|1\ra.
\end{equation}
If $w_z=0$, use the identity.
The weights and rotation angles are computed reversibly
in work registers, which are uncomputed after each rotation.
The resulting amplitudes are proportional to the square
roots of the weights.
The norm of the projected initial vector is
\begin{equation}\label{qa:projected-initial-norm}
 R_k=\|\psi_k(0)\|
 =\left(\sum_{n=1}^k\frac{\|\widetilde Y\|^{2n}}{n!}\right)^{1/2}
 \leq \sqrt{e^{\|\widetilde Y\|^2}-1}.
\end{equation}
Applying this procedure to register $\mathsf N$ with weights
$\|\widetilde Y\|^{2n}/n!$ for $n=1,\ldots,k$, we prepare a state
\begin{align*}
 \frac1{R_k}\sum_{n=1}^k\frac{\|\widetilde Y\|^n}{\sqrt{n!}}
 |n\ra_{\mathsf N}.
\end{align*}
For each $a=1,\ldots,k$, apply our unitary that prepares $Y$ to $\mathsf D_a$ controlled
on $a\leq n$. With $\mathsf R$ and all work registers still zero,
the state on $\mathsf N\mathsf D$ becomes
\begin{align}
 \frac1{R_k}\sum_{n=1}^k\frac{\|\widetilde Y\|^n}{\sqrt{n!}}
 |n\ra_{\mathsf N}
 \sum_{i_1,\ldots,i_n=1}^N
 \left(\prod_{a=1}^n\frac{Y_{i_a}}{\|Y\|}\right)
 |i_1,\ldots,i_n,0,\ldots,0\ra_{\mathsf D}.
 \label{qa:ordered-initial-state}
\end{align}
We sort the nonzero indices in $\mathsf D$,
storing in $\mathsf R$ the lexicographic rank
(starting at zero) of their original ordering among
the distinct orderings of the same multiset.
For an occupation vector $\mm$ of degree $n$, there are
$n!/\mm!$ distinct orderings, all with the same amplitude
in Eq.~\eqref{qa:ordered-initial-state}.
Thus, conditioned on $\mm$, the register $\mathsf R$ is
in a uniform superposition over these orderings.
Since their number can be computed from $\mm$, we can
uncompute $\mathsf R$ by reversing a uniform-state preparation
using Eq.~\eqref{qa:prefix-rotation}.
We then uncompute $\mathsf N$ by counting the nonzero entries
in $\mathsf D$. These operations require $\poly(k,\log N)$ gates.
The resulting unitary $P_{\mathrm{in}}$ satisfies
\begin{align}
 P_{\mathrm{in}}
 |0\ra_{\mathsf D}|0\ra_{\mathsf N}|0\ra_{\mathsf R}|0\ra_{\mathsf W}
 =\frac{|\psi_k(0)\ra_{\mathsf D}}{R_k}
 |0\ra_{\mathsf N}|0\ra_{\mathsf R}|0\ra_{\mathsf W}.
 \label{qa:initial-preparation}
\end{align}
Here $\mathsf W$ includes all temporary registers.
For state error at most $\delta$, this preparation uses
$O(k)$ controlled calls to $\mathsf{Val}_Y$ and
$\poly(k,\log N,\log(\delta^{-1}))$ additional gates.

Recall that we are also given access to the observable type and the indices $i,j$. Thus Eq.~\eqref{qa:readout-table} gives a unitary $P_{\mathrm{out}}$ on $\mathsf D$:
\begin{align}
 P_{\mathrm{out}}|0\ra_{\mathsf D}
 =\frac{|\psi_{\mathrm{out}}\ra_{\mathsf D}}B
 =\begin{cases}
 |e_i\ra_{\mathsf D},&u_0(x)=x_i,\\
 |e_i+e_j\ra_{\mathsf D},&u_0(x)=x_ix_j,\quad i\ne j,\\
 |2e_i\ra_{\mathsf D},&u_0(x)=x_i^2.
 \end{cases}
 \label{qa:readout-preparation}
\end{align}
The corresponding values of $B$ and $\bar u$ are computed from
$\frac{q}{2\lambda(T)}=p+qT$ following Eq.~\eqref{qa:readout-table}.

\paragraph{Block-encode the drift tensor.}
The oracle-based input model supplies oracles
$\mathsf{Val}_c$ and $\mathsf{Pos}_c$  defined in Section~\ref{sec:input}.
We shall write $\mathsf A_V$ and $\mathsf A_P$ for the two ancilla registers
used by $\mathsf{Val}_c$ and $\mathsf{Pos}_c$ respectively, so that the oracle action is
\begin{align}
 \mathsf{Val}_c
 |i\ra_{\mathsf I}|0\ra_{\mathsf J}|0\ra_{\mathsf K}|0\ra_{\mathsf A_V}
 &=\frac1J\sum_{a,b=1}^Nc_{iab}
 |i\ra_{\mathsf I}|a\ra_{\mathsf J}|b\ra_{\mathsf K}|0\ra_{\mathsf A_V}
 +|\mathsf{junk}_i\ra_{\mathsf I\mathsf J\mathsf K\mathsf A_V},\nonumber\\
 \mathsf{Pos}_c
 |0\ra_{\mathsf I}|a\ra_{\mathsf J}|b\ra_{\mathsf K}|0\ra_{\mathsf A_P}
 &=\frac1{\sqrt r}\sum_{\substack{1\leq i\leq N\\c_{iab}\ne0}}
 |i\ra_{\mathsf I}|a\ra_{\mathsf J}|b\ra_{\mathsf K}|0\ra_{\mathsf A_P}
 +|\mathsf{junk}_{a,b}\ra_{\mathsf I\mathsf J\mathsf K\mathsf A_P}.
 \label{qa:tensor-oracles}
\end{align}
The junk components have nonzero auxiliary registers $\mathsf A_V, \mathsf A_P$. The unitary $\mathsf{Pos}_c^\dagger\mathsf{Val}_c$ is a block-encoding of $B_c/(J\sqrt r)$ for
\begin{equation}\label{qa:tensor-map}
 B_c|i\ra_{\mathsf I}
 =\sum_{a,b=1}^Nc_{iab}|a\ra_{\mathsf J}|b\ra_{\mathsf K}
\end{equation}
since
\begin{align}
 &\bigl(\la0|_{\mathsf I}\la a|_{\mathsf J}\la b|_{\mathsf K}
        \la0|_{\mathsf A_V}\la0|_{\mathsf A_P}\bigr)
 \mathsf{Pos}_c^\dagger\mathsf{Val}_c
 \bigl(|i\ra_{\mathsf I}|0\ra_{\mathsf J}|0\ra_{\mathsf K}
       |0\ra_{\mathsf A_V}|0\ra_{\mathsf A_P}\bigr)
 =\frac{c_{iab}}{J\sqrt r}.
 \label{qa:tensor-block}
\end{align}
In the succinct input model,
Lemma~\ref{input:sparse-oracles} implements these
oracles and their controlled inverses to error $\delta$
using $\poly(\log N,\log(\delta^{-1}))$ gates.

\paragraph{Block-encode annihilation operators.}
We need to implement the raising and lowering operator $D$ used in the proof of Lemma~\ref{qa:blocks}. To do this it will be useful to implement
\begin{align}
 E_1|\mm\ra_{\mathsf D}
 &=\sum_{i=1}^N\sqrt{m_i}|i\ra_{\mathsf I}|\mm-e_i\ra_{\mathsf D},\nonumber\\
 E_2|\mm\ra_{\mathsf D}
 &=\sum_{a,b=1}^N\sqrt{m_a(m_b-\delta_{ab})}
 |a\ra_{\mathsf J}|b\ra_{\mathsf K}|\mm-e_a-e_b\ra_{\mathsf D},
 \label{qa:removal-maps}
\end{align}
which act on $\calH_k$ together with the vacuum state. 
For $1\le h\le k$ and occupation states with
$n=|\mm|\le h$, we describe a unitary $U_{E,h}$
that implements
\begin{align}
 &U_{E,h}|0\ra_{\mathsf I}|\mm\ra_{\mathsf D}
             |0\ra_{\mathsf F}|0\ra_{\mathsf W}=\sum_{i=1}^N\sqrt{\frac{m_i}{h}}
 |i\ra_{\mathsf I}|\mm-e_i\ra_{\mathsf D}
 |0\ra_{\mathsf F}|0\ra_{\mathsf W}
 +\sqrt{1-\frac nh}
 |0\ra_{\mathsf I}|\mm\ra_{\mathsf D}
 |1\ra_{\mathsf F}|0\ra_{\mathsf W}.
 \label{qa:single-removal-circuit}
\end{align}
Here $\mathsf F$ is one qubit. This unitary will help us implement both $E_1$ and $E_2$. The circuit is as follows:
\begin{enumerate}[label=(\roman*)]
\item From $\mathsf D$, compute into $\mathsf W$ the distinct
occupied indices $i_1,\ldots,i_{d_{\mm}}$ and their multiplicities.
In a temporary register $\mathsf R_E$, use
Eq.~\eqref{qa:prefix-rotation} with weights $m_{i_a}$ for labels
$a=1,\ldots,d_{\mm}$ and weight $h-n$ for label $0$. The resulting
amplitudes are $\sqrt{m_{i_a}/h}$ and $\sqrt{1-n/h}$.
\item For $a\ne0$, write $i_a$ into $\mathsf I$. For $a=0$,
leave $\mathsf I$ zero and set $\mathsf F$ to one. The retained
list and $\mathsf I$ determine $a$, so a reversible lookup erases
$\mathsf R_E$. Reverse the computation in $\mathsf W$.
\item Controlled on $\mathsf F=0$, delete one occurrence of the
index in $\mathsf I$ from $\mathsf D$. Explicitly, compute the
shortened list into a second register $\mathsf D'$, swap
$\mathsf D$ and $\mathsf D'$, and reconstruct the original list
by inserting the retained index. XOR that reconstructed list
into $\mathsf D'$ to return $\mathsf D'$ to zero. On
$\mathsf F=1$, leave $\mathsf D$ unchanged.
\end{enumerate}
The registers $\mathsf R_E,\mathsf D'$ are included in
$\mathsf W$ in Eq.~\eqref{qa:single-removal-circuit}.

Projecting
$\mathsf F$ onto zero gives $E_1/\sqrt k$ when $h=k$. To implement $E_2$, first apply $U_{E,k}$ using
$\mathsf J$ and a flag $\mathsf F_{2,1}$. Controlled on
$\mathsf F_{2,1}=0$, apply $U_{E,k-1}$ using $\mathsf K$ and a
second flag $\mathsf F_{2,2}$. The block with both flags zero is $E_2/\sqrt{k(k-1)}$, since its
coefficient for removing $a$ followed by $b$ is
\begin{align*}
 \sqrt{\frac{m_a}{k}}
 \sqrt{\frac{m_b-\delta_{ab}}{k-1}}
 =\frac{\sqrt{m_a(m_b-\delta_{ab})}}{\sqrt{k(k-1)}}.
\end{align*}
These unitaries and their inverses have cost polynomial in
$k,\log N$.

\paragraph{Block-encode the projected generator.}
Let $D$ be the raising operator from Lemma~\ref{qa:blocks}, and
write $D_k=\Pi_kD\Pi_k$. Equation~\eqref{qa:removal-maps} gives
\begin{equation}\label{qa:factorization}
 D_k=E_2^\dagger(B_c\otimes I_{\mathsf D})E_1.
\end{equation}
The product rule for block encodings~\cite{gilyen2019quantum} gives a unitary $U_D$ on
$\mathsf D\mathsf A_D$ such that
\begin{align}
 (\la0|_{\mathsf A_D}\otimes I_{\mathsf D})U_D
 (|0\ra_{\mathsf A_D}\otimes I_{\mathsf D})
 &=\frac{D_k}{J\sqrt r\,k\sqrt{k-1}}
 \label{qa:raising-block}
\end{align}
for ancillas $\mathsf A_D$ associated with implementing $E_1, E_2$. Since $C=D^\dagger-D$, set
\begin{align*}
 H_k(t)=i\gamma(t)C_k=i\gamma(t)(D_k^\dagger-D_k).
\end{align*}
We block-encode $i(D_k^\dagger-D_k)/(2J\sqrt r\,k\sqrt{k-1})$ in the unitary
\begin{align}
 U_{H,0}={}&(\mathsf H_{\mathsf S_D}\otimes I_{\mathsf D\mathsf A_D})
 \bigl(|0\ra\la0|_{\mathsf S_D}\otimes iU_D^\dagger
       +|1\ra\la1|_{\mathsf S_D}\otimes(-iU_D)\bigr)
 (\mathsf H_{\mathsf S_D}\otimes I_{\mathsf D\mathsf A_D}),
 \label{qa:hermitian-block}
\end{align}
where $\mathsf H_{\mathsf S_D}$
denotes a Hadamard gate on ancilla qubit $\mathsf S_D$. 
Append to $U_{H,0}$ a rotation on an independent qubit
$\mathsf F_H$ whose $|0\ra_{\mathsf F_H}$ amplitude is
$2J\sqrt r\,k\sqrt{k-1}\gamma(t)/\alpha_k$ for normalization
\begin{equation}\label{qa:alpha}
 \alpha_k=\frac{qk}{2p}
             +2J\sqrt{\frac{rq}{2\lambda(T)}}\,k^{3/2}.
\end{equation}
The first term bounds $\lambda(t)\|A_k\|$, while the second
bounds the normalization of the block encoding of
$H_k(t)$ uniformly over $t\in[0,T]$.
This gives a block encoding
$U_H(t)$ of $H_k(t)/\alpha_k$.
To block-encode $\lambda(t)A_k=\lambda(t)\Pi_kA\Pi_k$, compute
$n=|\mm|$ into $\mathsf N$, apply the rotation
\begin{align}
 |0\ra_{\mathsf F_A}\longmapsto
 \frac{\lambda(t)n}{\alpha_k}|0\ra_{\mathsf F_A}
 +\sqrt{1-\left(\frac{\lambda(t)n}{\alpha_k}\right)^2}
      |1\ra_{\mathsf F_A},
 \label{qa:diagonal-block}
\end{align}
and uncompute $\mathsf N$. This gives a block encoding $U_A(t)$
of $\lambda(t)A_k/\alpha_k$.

\paragraph{Implement time evolution.}
We discretize times $t_\tau\in[0,T]$, with $\tau=0,\ldots,\dim(\mathsf T)-1$
labeling the computational basis of the time register $\mathsf T$, and compute
$\lambda(t_\tau)=q/[2(p+qt_\tau)]$ and $\gamma(t_\tau)=\sqrt{q/[2\lambda(t_\tau)]}$ to implement coherent time-controlled encodings
\begin{align}
 \sum_{\tau=0}^{\dim(\mathsf T)-1}|\tau\ra\la\tau|_{\mathsf T}\otimes U_A(t_\tau),
 \qquad
 \sum_{\tau=0}^{\dim(\mathsf T)-1}|\tau\ra\la\tau|_{\mathsf T}\otimes U_H(t_\tau)
 \label{qa:time-controlled-blocks}
\end{align}
on a time register $\mathsf T$.
We now implement the projected propagator
\begin{equation}\label{qa:propagator}
 \calV_k(T,0)=\mathcal T\exp\left(\int_0^T K_k(t)\,dt\right)
\end{equation}
for projected Kolmogorian $K_k(t)=-\lambda(t)A_k-iH_k(t)$. Apply Lemma~\ref{qa:lchs} with
$L(t)=\lambda(t)A_k,H(t)=H_k(t),\alpha=\alpha_k$ using Eq.~\eqref{qa:time-controlled-blocks} and the derivative
bounds
\begin{align}
 \left|\frac{d\lambda(t)}{dt}\right|\,\|A_k\|&\leq\frac{q^2k}{2p^2},
 \qquad \left\|\frac{dH_k(t)}{dt}\right\|\leq\frac{qJ\sqrt r\,k\sqrt{k-1}}{\sqrt p}
 \label{qa:operator-time-derivatives}
\end{align}
since $\frac{q}{2\lambda(t)}\geq p$.
This gives a unitary $U_k$ on $\mathsf A\mathsf D$ and a
known normalization $\nu=O(1)$ such that
\begin{equation}\label{qa:evolution-block}
 \left\|\nu(\la0|_{\mathsf A}\otimes I_{\mathsf D})U_k
              (|0\ra_{\mathsf A}\otimes I_{\mathsf D})
                -\calV_k(T,0)\right\|\leq\eta
\end{equation}
for ancilla register $\mathsf A$. Lemma~\ref{qa:lchs} gives the query bound $\widetilde O(1+T\alpha_k)$. Together with the
explicit controlled encodings above, this gives gate and
workspace costs polynomial in those parameters and their encoding costs.

\paragraph{Hadamard test.}
Extend $P_{\mathrm{in}}$ and $P_{\mathrm{out}}$ to
$\mathsf A\mathsf D$, so that each maps the all-zero state to
the corresponding normalized vector in $\mathsf D$ with
$\mathsf A$ zero. Introduce one qubit $\mathsf Q$. Starting from
$|0\ra_{\mathsf Q}|0\ra_{\mathsf A}|0\ra_{\mathsf D}$, apply Hadamard
$\mathsf H_{\mathsf Q}$, then the controlled unitary
\begin{align*}
 |0\ra\la0|_{\mathsf Q}\otimes I_{\mathsf A\mathsf D}
 +|1\ra\la1|_{\mathsf Q}\otimes
       (P_{\mathrm{out}}^\dagger U_kP_{\mathrm{in}}),
\end{align*}
then $\mathsf H_{\mathsf Q}$ again. Measure $\mathsf Q$ in the
computational basis and output $X=(-1)^b$ for outcome $b$.
Its expectation is the real part of
\begin{equation}\label{qa:measured-amplitude}
 \left(\la0|_{\mathsf A}\otimes
       \frac{\la\psi_{\mathrm{out}}|_{\mathsf D}}B\right)
 U_k
 \left(|0\ra_{\mathsf A}\otimes
       \frac{|\psi_k(0)\ra_{\mathsf D}}{R_k}\right).
\end{equation}
Since $\psi_k(T)=\calV_k(T,0)\psi_k(0)$ and the target matrix
element is real, Eq.~\eqref{qa:evolution-block} implies
\begin{align}
 \left|\nu BR_k\,\EE X
       -\ip{\psi_{\mathrm{out}}}{\psi_k(T)}\right|
 \leq BR_k\eta,
 \label{qa:measurement-bias}
\end{align}
recalling that $B = \norm{\psi_{\rm out}}$ and $R_k = \norm{\psi_k(0)}$.
Choose
\begin{align*}
 \delta=\frac{\epsilon}{100(1+\nu)(1+BR_k)}.
\end{align*}
Implement each state preparation with state error at most
$\delta$, and the complete evolution circuit with
$\eta\leq\delta$ in Eq.~\eqref{qa:evolution-block}.
The error in each state-preparation circuit is at most the
sum of its gate errors, which we choose to be at most $\delta$.
The errors in preparing the initial and readout states then
change the expected estimate by at most $2\nu BR_k\delta$.

Compute classical approximations to $\bar u$ and $\nu BR_k$
such that
\begin{align*}
 |\widehat{\bar u}-\bar u|
 +|\widehat{\nu BR_k}-\nu BR_k|\leq\epsilon/12.
\end{align*}
For $m$ independent repetitions, return
\begin{align}
 \widehat v=\widehat{\bar u}
        +\widehat{\nu BR_k}\,\frac1m\sum_{a=1}^m X_a.
 \label{qa:final-estimator}
\end{align}
Because $|X_a|=1$, the numerical bias in this estimator relative
to $v_k$ is at most
\begin{align*}
 BR_k\delta+2\nu BR_k\delta+\epsilon/12<\epsilon/3.
\end{align*}
Since $R_k\leq e^{\|\widetilde Y\|^2/2}$, we have
$\log(1+BR_k)\leq\log(1+B)+\|\widetilde Y\|^2/2$.
Using $B\leq\sqrt2(1+T)$ and $\nu=O(1)$, the chosen accuracy therefore satisfies
\[
 \log(\delta^{-1})
 =O\!\left(1+\log(1+T)+\|\widetilde Y\|^2+\log(\epsilon^{-1})\right).
\]

Hoeffding's inequality gives, when $\widehat{\nu BR_k}\ne0$,
\begin{align*}
 \Pr\left[
 |\widehat{\nu BR_k}|\left|
 \frac1m\sum_{a=1}^mX_a-\EE X_1\right|>\epsilon/3\right]
 \leq2\exp\left(-\frac{m\epsilon^2}
                         {18|\widehat{\nu BR_k}|^2}\right).
\end{align*}
Choose $m=\max\{1,\lceil18|\widehat{\nu BR_k}|^2
\epsilon^{-2}\log6\rceil\}$ samples, which satisfies
\begin{equation}\label{qa:sample-count}
 m=O\left(1+\frac{B^2R_k^2}{\epsilon^2}\right)
  =O\left(1+\frac{B^2e^{\|\widetilde Y\|^2}}{\epsilon^2}\right).
\end{equation}
Each repetition reuses the same quantum registers.

\begin{proof}[Proof of Theorem~\ref{qa:main}]
 Choose $k$ as in
Eq.~\eqref{qa:explicit-cutoff}. Equation~\eqref{qa:scalar-error}
bounds the projection error by $\epsilon/3$. The preceding
construction bounds the numerical bias by $\epsilon/3$ and
the statistical error by $\epsilon/3$, with the latter event
having probability at least $2/3$. Adding these three errors
proves the required accuracy of Eq.~\eqref{qa:final-estimator}.

By Eq.~\eqref{qa:cutoff-scaling}, the cutoff $k$ is polynomial in
the displayed parameters. The state preparations, operator
encodings, application of Lemma~\ref{qa:lchs}, and one Hadamard
test have gate and workspace costs polynomial in
\begin{align*}
 T,\log N,J,r,p^{-1},q^{-1},\|\widetilde Y\|^2,
 \log(\epsilon^{-1}).
\end{align*}
Multiplying the gate cost by Eq.~\eqref{qa:sample-count} gives
\begin{align*}
 e^{\|\widetilde Y\|^2}\poly\bigl(T,\log N,J,r,p^{-1},q^{-1},
                      \epsilon^{-1},\|\widetilde Y\|^2\bigr).
\end{align*}
For every fixed integer $a\geq0$,
$\|\widetilde Y\|^{2a}\leq a!e^{\|\widetilde Y\|^2}$ by the exponential series.
Absorbing the polynomial in $\|\widetilde Y\|^2$ into this exponential and
using $\|\widetilde Y\|^2=\|Y\|^2/p$ proves Eq.~\eqref{qa:runtime}.
The registers are reused between repetitions, so the workspace
remains polynomial in the per-test parameters. Substituting
$\|\widetilde Y\|^2=\|Y\|^2/p$ gives Eq.~\eqref{qa:qubits}.
\end{proof}

\section{$\BQP$-hardness of APX-SDE}
\label{sec:ii}

This section  proves part (ii) of Theorem~\ref{thm:informal}.
Below we consider quantum circuits built from Toffoli gates and pairs
of Hadamard gates acting on two distinct qubits.
The advantage of this convention is that every gate has
real entries in $\{0,\pm\tfrac12,\pm1\}$, so the resulting drift
coefficients can be specified exactly by finite binary numbers.
Any circuit composed of Toffoli and Hadamard gates can be transformed into this form:
 introduce one ancilla qubit initially prepared in $|0\ra$ and pair every Hadamard gate of the original
circuit with a Hadamard gate on the ancilla. The ancilla remains 
unentangled with the other qubits and is not measured at the end. Thus it
does not affect the acceptance probability of the circuit.
It is well known that Toffoli  and Hadamards form a universal gate set~\cite{shi2002both}.

Let $n$ be the number of qubits and $\ell\leq\poly(n)$ the gate count
of the resulting circuit $U$. We allow identity gates and pad the circuit with the identity gates
if necessary so that $\ell\geq16$. 
Recall that the acceptance probability of $U$ is
\[
 p_U=\la0^n|U^\dag
       (|0\ra\la0|_{\mathrm{out}}\otimes I_{\mathrm{else}})
       U|0^n\ra.
\]
Here the projector $|0\ra\la0|_{\mathrm{out}}$ acts on a designated output qubit, say the first one.
The following theorem provides a reduction from the $\BQP$-hard problem of approximating $p_U$
with a small additive error to APX-SDE, proving that the latter is $\BQP$-hard.
\begin{theorem}
\label{thm:BQP}
There is a classical algorithm running in time $\poly(n)$ that takes
as input a quantum circuit $U$ as above and outputs a binary representation of real numbers $\alpha,\beta$ with 
\[
 \beta=\Omega\!\left(\frac{\sqrt{\log\ell}}{\ell}\right)
\]
and 
an instance of APX-SDE
with
\[
 N=1+4\ell2^n,\qquad
 Y=(1,1,0,\ldots,0),\qquad
 u_0(x)=x_2,\qquad T=1.
\]
The instance has drift strength $J\leq3\ell$, drift sparsity $s\leq16$,
and noise rates
\[
 p=q=\Theta(1/\log\ell).
\]
The expected value of the observable satisfies
\begin{equation}\label{bqp:affine}
 \EE_{\mathrm{noise}}u_0(X(1))=\alpha+\beta p_U.
 \qquad
\end{equation}
Thus estimating the expected value with an error tolerance
$\epsilon=\Theta(1/\ell)$ suffices to recover $p_U$ with a fixed
constant additive error.
\end{theorem}

Since $\log N=\Theta(n)$ and $\ell\leq\poly(n)$, the output  instance of APX-SDE
falls into the parameter regime Eq.~(\ref{parameter_regime}) claimed in the introduction. In particular,
$\|Y\|=\sqrt2$, the noise rates are at least
$\Omega(1/\log\log N)$, and error tolerance $\epsilon$ inverse-polynomial in
$\log N$.

The proof follows the three steps sketched in Section~\ref{sec:methods}. First, the Wocjan--Zhang map encodes
$p_U$ in the spectral weights of a sparse Hamiltonian. Next, averaging
Hamiltonian evolution over a random evolution  time
separates the two sets of
spectral weights. Finally, a catalyst variable produces this random evolution 
time within a quadratic SDE. We give the details below.

\subsection{Wocjan--Zhang circuit-to-Hamiltonian map}
\label{subs:WZ}

We use a variant of the construction of~\cite{WocjanZhang}
with purely imaginary Hamiltonian entries. This makes the corresponding time evolution
unitary operator 
real and allows us to use one real data variable per basis state.
First, let us introduce some notations and terminology. Let
\[
L=4\ell, \qquad D=L2^n, \qquad  \rho_k=2\cos\!\left(\frac{\pi k}{L}\right).
\]
Here $n$ and $\ell$ are the number of qubits and gates in the input circuit $U$.
Let $|0\ra,\ldots,|D-1\ra$ be the standard basis of $\CC^D$.

\begin{dfn}
A sparse matrix $H\in\CC^{D\times D}$ is called
succinctly specified  if it is specified by a classical
circuit of size $\poly{(\log D)}$ that takes as input a row
index and outputs the positions and values of all nonzero
entries of $H$ in that row.
\end{dfn}
Suppose $H$ is a Hermitian matrix. For each distinct eigenvalue
$\lambda\in\operatorname{spec}(H)$, let $\Pi_\lambda$ be the corresponding
spectral projector, so that
$H=\sum_{\lambda\in\operatorname{spec}(H)}\lambda\Pi_\lambda$.
Given a function $\eta :\RR\to\RR$, we shall write
$\eta(H)=\sum_{\lambda\in\operatorname{spec}(H)}\eta(\lambda)\Pi_\lambda$.
\begin{lemma}
\label{lemma:WZ}
There is a classical algorithm running
in time $\poly(n)$ that takes as input a quantum circuit $U$ as above
and outputs a succinctly specified
Hermitian matrix $H\in\CC^{D\times D}$ with $\|H\|\le2$, purely imaginary
entries that belong to $\{0,\pm\tfrac{i}2,\pm i\}$,
and at most eight nonzero entries
in each row, such  that
for any function
$\eta :\RR\to\RR$ one has
\begin{equation}\label{WZ2}
 \la0|\eta(H)|0\ra
 =\frac{p_U}{L}\sum_{\substack{0\leq k<2L\\ k\ \mathrm{even}}}
      \eta(\rho_k)
  +\frac{1-p_U}{L}\sum_{\substack{0\leq k<2L\\ k\ \mathrm{odd}}}
      \eta(\rho_k).
\end{equation}
\end{lemma}

\begin{proof}
Let $Z_{\mathrm{out}}$ be the Pauli-$Z$ operator on the output qubit of $U$ and
define
\[
 V=U^\dag Z_{\mathrm{out}}U.
\]
Then $V^\dag=V$, $V^2=I$, and
\begin{equation}\label{V00}
 \la0^n|V|0^n\ra=2p_U-1.
\end{equation}
Write $V=V_L\cdots V_1$ by concatenating $U$, $Z_{\mathrm{out}}$,
and $U^\dag$ and inserting identity gates to reach length $L=4\ell$.
Each $V_t$ is real orthogonal and has at most four nonzeros per row
and column, with entries in $\{0,\pm\tfrac12,\pm1\}$.

Introduce a clock with basis $|0\ra,\ldots,|L-1\ra$ and define
\begin{equation}\label{bqp:clock-shift}
 F=\sum_{t=0}^{L-1}|t+1\ra\la t|\otimes V_{t+1},
 \qquad H=-i(F-F^\dag).
\end{equation}
Here the clock index $t+1$ is understood modulo $L$.
The operators $F$ and $H$ act on the Hilbert space $\CC^L \otimes (\CC^2)^{\otimes n}$.
We identify
$|0\ra\otimes|0^n\ra$ with the first basis state $|0\ra\in\CC^D$.
The operator $F$ is real orthogonal, so $H$ is Hermitian, purely
imaginary, and has norm at most two. For any time step $t$ and any $x\in \{0,1\}^n$ one has
\[
H(|t\ra\otimes|x\ra)
 =-i|t+1\ra\otimes V_{t+1}|x\ra
  +i|t-1\ra\otimes V_t^\dag|x\ra.
\]
Here clock indices are understood modulo $L$, and
$V_0=V_L$.
Vectors $V_{t+1}|x\ra$ and $V_t^\dag |x\ra$ have at most four nonzero amplitudes (one for the Toffoli gate and four for the double Hadamard gate).
Thus any column of $H$ has at most eight nonzero entries. 
The above also shows that positions and values of these entries can be
computed in time $\poly{(n)}$, given the gate list of $V$.
 Since $H$ is Hermitian, the same is true for each row of $H$.
 
Define a basis change unitary $G$ acting on  $\CC^L \otimes (\CC^2)^{\otimes n}$,
\[
 G=\sum_{t=0}^{L-1}|t\ra\la t|\otimes P_t,
 \quad \mbox{where} \quad
 P_0=I \quad \mbox{and} \quad P_t=V_t\cdots V_1.
\]
Then $G|0\ra=|0\ra$ and
\begin{equation}\label{bqp:closing-edge}
 G^\dag FG
 =\sum_{t=0}^{L-2}|t+1\ra\la t|\otimes I
   +|0\ra\la L-1|\otimes V.
\end{equation}
The projectors onto the $+1$ and $-1$ eigenspaces of $V$ are
\[
\Pi_{\pm} = \frac12(I \pm V).
\]
From  Eq.~\eqref{V00}  one gets
\[
\la 0^n|\Pi_+|0^n\ra = p_U \quad \mbox{and} \quad \la 0^n|\Pi_-|0^n\ra = 1-p_U.
\]
From Eq.~(\ref{bqp:closing-edge}) one gets
\[
G^\dag FG = C_+ \otimes \Pi_+  + C_- \otimes \Pi_-,
\]
where $C_{\pm }$ are operators acting on the clock register $\CC^L$ defined as
\[
C_\pm  = \pm |0\ra\la L-1|+ \sum_{t=0}^{L-2}|t+1\ra\la t|.
\]
Thus $C_+$
advances the clock through the positions $0,1,\ldots,L-1$
and then returns it to $0$, while
$C_-$ does the same thing,
except that the step from $L-1$ back to $0$ introduces
a minus sign. It follows that 
 eigenvalues of $C_{\pm}$ 
 are  the $L$-th roots of $\pm 1$.
 
 For $k=0,\ldots,2L-1$, define the normalized clock states
\[
 |\phi_k\ra
 =\frac1{\sqrt L}\sum_{t=0}^{L-1}
       e^{-i\pi kt/L}|t\ra.
\]
A direct calculation gives
\[
 C_+|\phi_k\ra=e^{i\pi k/L}|\phi_k\ra
 \quad\mbox{for even }k,
 \qquad
 C_-|\phi_k\ra=e^{i\pi k/L}|\phi_k\ra
 \quad\mbox{for odd }k.
\]
The states with even $k$ form an orthonormal eigenbasis of
$C_+$, and those with odd $k$ form an orthonormal eigenbasis
of $C_-$.
Since $H=-i(F-F^\dag)$, we have
\[
 G^\dag HG
 =-i(C_+-C_+^\dag)\otimes\Pi_+
  -i(C_--C_-^\dag)\otimes\Pi_-.
\]
The clock state $|\phi_k\ra$ therefore gives the eigenvalue
\[
 -i\left(e^{i\pi k/L}-e^{-i\pi k/L}\right)
 =2\sin(\pi k/L)
\]
in the corresponding eigenspace of $V$.
Using $G|0\ra=|0\ra$ and
$|\la0|\phi_k\ra|^2=1/L$, we obtain
\[
 \la0|\eta(H)|0\ra
 =\frac{p_U}{L}
   \sum_{\substack{0\le k<2L\\k\ \mathrm{even}}}
       \eta\!\left(2\sin(\pi k/L)\right)
 +\frac{1-p_U}{L}
   \sum_{\substack{0\le k<2L\\k\ \mathrm{odd}}}
       \eta\!\left(2\sin(\pi k/L)\right).
\]
Finally,
\[
 2\sin(\pi k/L)
 =2\cos\!\left(\frac{\pi(L/2-k)}{L}\right).
\]
Since $L/2$ is even, replacing $k$ by $L/2-k$ modulo $2L$
permutes the even indices among themselves and the odd
indices among themselves. Thus both sums remain unchanged
when sine is replaced by cosine, proving Eq.~(\ref{WZ2}).
 \end{proof}

\subsection{Random-time Hamiltonian simulation}
\label{subs:random_time}

We now show that the spectral information encoded by the Wocjan--Zhang Hamiltonian $H$ 
constructed in Lemma~\ref{lemma:WZ}
can be
extracted from Hamiltonian time evolution at a random normally distributed
time. For $\mu\in\RR$ and $\sigma>0$, define
\begin{equation}\label{random_time_mean_value}
 M_U(\mu,\sigma)
 =\EE_{\tau\sim\calN(\mu,\sigma^2)}
       \la0|e^{-i\tau H}|0\ra.
\end{equation}
Here $\sigma$ is the standard deviation. Since $-iH$ is real and
skew-symmetric, $e^{-i\tau H}$ is real orthogonal and the matrix
element in Eq.~\eqref{random_time_mean_value} is real.
All logarithms in the parameter choices below are natural.

\begin{lemma}
\label{lemma:random_time}
Suppose $L\geq64$ is divisible by four. Choose
\begin{equation}\label{mu_sigma_choice_random_time}
 \mu=\frac L2,\qquad
 \frac{L}{2\sqrt{\log L}}\leq\sigma\leq
 \frac{L}{\sqrt{\log L}}.
\end{equation}
Then
\begin{equation}\label{random_time_mean_formula}
 M_U(\mu,\sigma)=\alpha+\beta p_U,
 \qquad
 \beta\geq\frac1{32}\frac{\sqrt{\log L}}{L}.
\end{equation}
The real coefficients $\alpha,\beta$ depend only on $L,\mu,\sigma$
and can be computed to additive error $\delta\in(0,1/2)$ in time
$\poly(L,\log(\delta^{-1}))$.
\end{lemma}

\begin{proof}
Define functions
\begin{align}
 S_{\mathrm{even}}(\mu,\sigma)
 &=\frac1L\sum_{\substack{0\leq k<2L\\ k\ \mathrm{even}}}
        e^{-\sigma^2\rho_k^2/2}\cos(\mu\rho_k),
        \label{S_even_random_time}\\
 S_{\mathrm{odd}}(\mu,\sigma)
 &=\frac1L\sum_{\substack{0\leq k<2L\\ k\ \mathrm{odd}}}
        e^{-\sigma^2\rho_k^2/2}\cos(\mu\rho_k).
        \label{S_odd_random_time}
\end{align}
Apply Lemma~\ref{lemma:WZ} to the function
$\eta:\RR\to\RR$ defined by
\[
 \eta(x)
 =\EE_{\tau\sim\calN(\mu,\sigma^2)}\cos(\tau x)
 =e^{-\sigma^2x^2/2}\cos(\mu x).
\]
Since $\la0|e^{-i\tau H}|0\ra$ is real, we have
\[
 M_U(\mu,\sigma)
 =\la0|\eta(H)|0\ra
 =p_U S_{\mathrm{even}}(\mu,\sigma)
  +(1-p_U)S_{\mathrm{odd}}(\mu,\sigma).
\]
Thus the identity  $M_U(\mu,\sigma)=\alpha+\beta p_U$ holds with
\[
 \alpha=S_{\mathrm{odd}}(\mu,\sigma),\qquad
 \beta=S_{\mathrm{even}}(\mu,\sigma)-S_{\mathrm{odd}}(\mu,\sigma).
\]
It remains to lower-bound $\beta$. The Gaussian factors 
in Eqs.~(\ref{S_even_random_time},\ref{S_odd_random_time})
concentrate
the sum near the zero eigenvalues. Near these eigenvalues, the
oscillating cosine has the same sign as the even/odd label, so the
two signs cancel.

To make this observation precise, substitute $\mu=L/2$ to obtain
\[
 \beta=\frac1L\sum_{k=0}^{2L-1}(-1)^k
 e^{-2\sigma^2\cos^2(\pi k/L)}
 \cos\!\left(L\cos\frac{\pi k}{L}\right).
\]
The summand has period $L$. Recenter one period by writing
$k=L/2+j$. Since $L/2$ is even,
\begin{equation}\label{bqp:recentered-sum}
 \beta=\frac2L\sum_{j=-L/2}^{L/2-1}
 e^{-2\sigma^2\sin^2(\pi j/L)}
 \cos\!\left(\pi j-L\sin\frac{\pi j}{L}\right).
\end{equation}
The elementary bound $|x-\sin x|\leq|x|^3/6$ gives
\[
 \left|\pi j-L\sin\frac{\pi j}{L}\right|
 \leq\frac{\pi^3|j|^3}{6L^2}.
\]
For $|j|\leq\sqrt L$ and $L\geq64$, the right-hand side is
at most $\pi/3$. Hence the cosine in
Eq.~\eqref{bqp:recentered-sum} is at least $1/2$ throughout this
range.

Within the smaller range $|j|\leq a$, where
$a=\sqrt{\log L}/(2\pi)$, the upper bound on $\sigma$ in
Eq.~\eqref{mu_sigma_choice_random_time} implies
\[
 2\sigma^2\sin^2(\pi j/L)
 \leq\frac{2\pi^2j^2}{\log L}\leq\frac12.
\]
There are $2\lfloor a\rfloor+1\geq a$ integers in this range.
Their total contribution to Eq.~\eqref{bqp:recentered-sum} is
therefore at least
\[
 \frac{e^{-1/2}}{2\pi}\frac{\sqrt{\log L}}{L}.
\]
All other terms with $|j|\leq\sqrt L$ are nonnegative.

For the remaining terms, use
$|\sin(\pi j/L)|\geq2|j|/L$ for $|j|\leq L/2$, together with
the lower bound on $\sigma$. Their total absolute contribution is
at most
\[
 \frac2L\sum_{\substack{-L/2\leq j<L/2\\|j|>\sqrt L}}
      e^{-2j^2/\log L}
 \leq2e^{-2L/\log L}.
\]
For $L\geq64$, we have $L\geq(\log L)^2$ and thus
$2e^{-2L/\log L}\leq2/L^2$. Using
$e^{-1/2}/(2\pi)>1/16$ and
$2/L^2\leq\sqrt{\log L}/(32L)$, we conclude that
\[
 \beta\geq\frac1{16}\frac{\sqrt{\log L}}L-\frac2{L^2}
 \geq\frac1{32}\frac{\sqrt{\log L}}L.
\]
Finally, $\alpha$ and $\beta$ are sums of $O(L)$ elementary terms
in Eqs.~\eqref{S_even_random_time} and~\eqref{S_odd_random_time}.
Evaluating these sums to the requested precision has the stated
polynomial cost.
\end{proof}

\subsection{Nonlinearization}
\label{subs:nonlinearization}

Let $H$ be the the Wocjan--Zhang Hamiltonian constructed in Lemma~\ref{lemma:WZ}.
Set
\[
 b=-iH.
\]
Then $b$ is real and skew-symmetric, $\|b\|\leq2$, and
$e^{\tau b}=e^{-i\tau H}$. We introduce one catalyst variable
$X_1$ and $D$ data variables
$X_{\mathrm{data}}=(X_2,\ldots,X_N)$, where $N=1+D$.
For a coupling constant $g>0$ to be chosen later,  consider the SDE
\begin{align}
 dX_1(t)&=\sqrt q\,dW_1(t),\label{bqp:catalyst-sde}\\
 dX_{\mathrm{data}}(t)
 &=gX_1(t)bX_{\mathrm{data}}(t)\,dt
   +\sqrt q\,dW_{\mathrm{data}}(t).
   \label{bqp:data-sde}
\end{align}
Here $W_{\mathrm{data}}=(W_2,\ldots,W_N)$, and all Wiener
processes are independent. The noise-free initial condition and
observable are defined as
\begin{equation}\label{target_initial_condition_BQP}
 Y=(1,e_1)=(1,1,0,\ldots,0),\qquad u_0(x)=x_2,
\end{equation}
where $e_1\in\RR^D$ is the first standard basis vector, identified
with $|0\ra\in\CC^D$. The observable tracks the first data variable. 
As in APX-SDE, the noisy  initial condition is
$X(0)=Y+\sqrt p\,Z$, with $Z\sim\calN(0,I_N)$ independent of the
Wiener processes.

The homogeneous quadratic drift in these equations is
\[
 f_1(x)=0,\qquad
 f_{a+1}(x)=g x_1\sum_{r=1}^D b_{ar}x_{r+1}
 \quad (1\leq a\leq D).
\]
Skew-symmetry gives both norm and volume preservation:
\begin{equation}\label{bqp:preservation}
 x\cdot f(x)=g x_1 x_{\mathrm{data}}^{\mathsf T}
                    b x_{\mathrm{data}}=0,
 \qquad
 \nabla\cdot f(x)=g x_1\operatorname{Tr}(b)=0.
\end{equation}
In particular, the well-posedness of APX-SDE established in Section~\ref{sec:i} applies.

The catalyst can be integrated explicitly:
\[
 X_1(t)=1+\sqrt p\,Z_1+\sqrt q\,W_1(t).
\]
Define the effective evolution time
\begin{equation}\label{effective_time_tau}
 \tau=g\int_0^T X_1(t)\,dt.
\end{equation}
This is a Gaussian random variable, since it is a linear functional
of a Gaussian process. Its mean and variance are
\begin{equation}\label{bqp:tau-parameters}
 \mu=gT,\qquad
 \sigma^2=g^2\left(pT^2+\frac{qT^3}{3}\right).
\end{equation}
Indeed, $Z_1$ is independent of $W_1$, and
$\EE[W_1(s)W_1(t)]=\min(s,t)$ gives
\[
 \operatorname{Var}\!\left(\int_0^T W_1(t)\,dt\right)
 =\int_0^T\int_0^T\min(s,t)\,ds\,dt=\frac{T^3}{3}.
\]

Conditioned on the full catalyst trajectory $\{X_1(t)\, : \,  0\le t\le T\}$, the equation that governs
the evolution of data variables is linear, see Eq.~(\ref{bqp:data-sde}).
 Its initialization and Wiener noise have zero mean and
are independent of the catalyst. Thus the conditional mean value of data variables
follows the deterministic linear equation with the initial value $e_1=|0\ra\in \RR^D$,
\begin{equation}\label{conditional_mean_Z}
 \EE\!\left[X_{\mathrm{data}}(T)\mid
              \{X_1(t):0\leq t\leq T\}\right]
 =e^{b\tau}e_1 = e^{b\tau} |0\ra.
\end{equation}
Here $e^{b\tau} \in \RR^{D\times D}$ is the matrix exponential.
Recall that the observable $u_0$ tracks the data variable corresponding to the 
 basis vector $|0\ra$. Extracting this variable from Eq.~(\ref{conditional_mean_Z})
 and averaging over the catalyst gives
\begin{equation}\label{SDE_observable_equals_random_time}
 \EE_{\mathrm{noise}}u_0(X(T))
 =\EE_{\tau}\la0|e^{-i\tau H}|0\ra
 =M_U(\mu,\sigma),
\end{equation}
with the parameters in Eq.~\eqref{bqp:tau-parameters}.

\subsection{Proof of Theorem~\ref{thm:BQP}}

Our circuit-to-SDE map outputs 
the SDE defined in
Eqs.~(\ref{bqp:catalyst-sde},\ref{bqp:data-sde}),
with $b=-iH$ and the noise-free initial condition and observable
given in Eq.~(\ref{target_initial_condition_BQP}).
We now choose the parameters $g,p,q,T$ and verify the
properties claimed in Theorem~\ref{thm:BQP}.

Set $L=4\ell$, so that $L\geq64$, and choose
\begin{equation}\label{g_q_choice_BQP}
 T=1,\qquad g=\frac L2,\qquad
 \frac1{\log L}\leq p=q\leq\frac2{\log L}.
\end{equation}
Equation~\eqref{bqp:tau-parameters} gives
\[
 \mu=\frac L2,\qquad \sigma^2=\frac{L^2p}{3}.
\]
These parameters satisfy Eq.~\eqref{mu_sigma_choice_random_time}.
Combining Lemma~\ref{lemma:random_time} with
Eq.~\eqref{SDE_observable_equals_random_time}
proves Eq.~(\ref{bqp:affine}), including the claimed
lower bound on $\beta$.

It remains to verify that the constructed instance of APX-SDE
obeys all assumptions of the problem definition and of the succinct input model of Section~\ref{sec:input}.
The nonzero drift coefficients
are
\begin{equation}\label{c_coefficients_BQP}
 c_{a+1,1,r+1}=c_{a+1,r+1,1}
 =\frac g2 b_{ar},\qquad 1\leq a,r\leq D.
\end{equation}
Every row of $b$ contains at most eight nonzeros, and each gives
two ordered pairs in the corresponding row of $c$. Thus $s\leq16$.
For the drift strength,
\[
 \sum_{j,k=1}^N c_{a+1,j,k}^2
 =\frac{g^2}{2}\sum_{r=1}^D b_{ar}^2
 \leq2g^2,
\]
where we used $\|b\|\leq2$. The catalyst row is zero, so
$J\leq\sqrt2\,g=2\sqrt2\,\ell<3\ell$.

Since $b_{ar}\in\{0,\pm\tfrac12,\pm1\}$ and $g/2=L/4=\ell$,
all drift coefficients are exact finite binary numbers with
$O(\log\ell)$ bits. The row-computing circuit for $b$ from
Lemma~\ref{lemma:WZ} gives the row-computing circuit for $c$ through
Eq.~\eqref{c_coefficients_BQP}. 
The initial vector $Y$ has only two nonzero entries,
both equal to one, so the circuits $\mathsf{InitSign}$
and $\mathsf{InitPrefix}$ are immediate.
All these circuits have size $\poly(n)$, which is
$\poly(\log N)$. Norm and volume preservation hold exactly by
Eq.~\eqref{bqp:preservation}.

Finally, let $v=\EE_{\mathrm{noise}}u_0(X(1))$. Recovering the
acceptance probability amounts to computing
\[
 p_U=\frac{v-\alpha}{\beta}.
\]
Since $\beta\geq\sqrt{\log L}/(32L)\geq1/(16L)$, we may choose
the error tolerance in APX-SDE
as $\epsilon=\Theta(1/L)$, small enough
that $\epsilon\leq\beta/256$ and compute $\alpha,\beta$ to the
same additive accuracy. Substituting these three approximations
in the displayed ratio changes its value by at most $3/255<1/12$.
All classical processing used in the circuit-to-SDE map
has cost polynomial in $n$.

\section[PP-hardness of APX-ODE]{$\PP$-hardness of APX-ODE}
\label{sec:iii}

A canonical $\PP$-complete problem is the majority problem for Boolean functions~\cite{gill1977computational}.
The problem input is a Boolean function $F\, : \, \{0,1\}^n\to \{0,1\}$ specified by a circuit of size  $\poly{(n)}$.
We say that $F$ accepts an input $x$ iff $F(x)=1$.
The problem is to decide whether $F$ accepts more than half of its inputs.
Thus $\sum_{x\in\{0,1\}^n} F(x) >2^{n-1}$ for YES-instances and $\sum_{x\in\{0,1\}^n} F(x) \le 2^{n-1}$  for NO-instances.

The following theorem gives a polynomial-time reduction from  the majority problem to APX-ODE,
thereby proving part~(iii) of Theorem~\ref{thm:informal}.

\begin{theorem}\label{pp:main}
There is a classical algorithm running in time $\poly{(n)}$ that takes as input  an instance of the 
majority problem with an $n$-bit Boolean function and outputs an instance of APX-ODE
with dimension $N=O(n2^n)$ and 
a linear observable $u_0(x)=x_5$
such that $u_0(X(T))\ge 1/2$ for YES-instances and $u_0(X(T))\le -1/2$ for NO-instances of the majority problem.
The APX-ODE has parameters
\begin{equation}\label{pp:restrictions}
 J\leq\frac32,\qquad s\leq16,\qquad
 \|Y\|=2,\qquad
 T=O\bigl((\log N)^2\bigr).
\end{equation}
Any error tolerance $\epsilon<1/2$ suffices to determine the majority problem answer.
The initial condition $Y$ has four nonzero entries, all
equal to one.  All drift coefficients $c_{ijk}$ 
are dyadic rationals
with $O(\log\log N)$ bits\footnote{A real number  is called a dyadic rational with $b$ bits if it has the form $i/2^p$ for some integers $i$ and $p$ such that $|i|\le 2^b$ and $0\le p\le b$.}.
 The classical circuits specifying the
drift tensor $c$ and the initial condition $Y$ have size $\poly(\log N)$.
\end{theorem}

The rest of this section proves Theorem~\ref{pp:main}.

\subsection{Removing ties in the majority problem}

Let $F:\{0,1\}^n\to\{0,1\}$ be the given Boolean function,
with $n\geq1$.
Define the gap of $F$ as the difference between the numbers of
accepted and rejected inputs:
\[
 \mathsf{gap}(F)=
 \sum_{x\in\{0,1\}^n}\bigl(2F(x)-1\bigr).
\]
Here each accepted input $x$ contributes $+1$ and each rejected input contributes $-1$ to the sum.
Thus $ \mathsf{gap}(F)>0$ for YES-instances and $ \mathsf{gap}(F)\leq0$ for NO-instances.
We shall first modify $F$ such that the gap never takes the zero value.
Introduce two additional bits $\beta_1,\beta_2\in \{0,1\}$ and define a function $G\, : \, \{0,1\}^{n+2}\to \{0,1\}$ as
\[
 G(x,\beta_1,\beta_2)=
 \left\{
 \begin{array}{rcl}
   F(x)&\mbox{if}& \beta_1=0,\\
   \beta_2 &\mbox{if}& \beta_1=1, \; x\ne 0^n,\\
   0 &\mbox{if}&  \beta_1=1, \; x=0^n.\\
   \end{array}
   \right.\]
The  branch $\beta_1=0$ has gap $2\mathsf{gap}(F)$ since the value of $\beta_2$ does not affect the acceptance.
The branch $(\beta_1,\beta_2)=(1,0)$ has gap $-2^n$ (all $x$'s are rejected).
The branch $(\beta_1,\beta_2)=(1,1)$ has gap $(2^n-1)-1=2^n-2$ (all nonzero $x$'s are accepted and $x=0^n$ is rejected).
Summing the gap over all branches gives
\[
 \mathsf{gap}(G)= 2\mathsf{gap}(F) -2^n + (2^n-2) = 2\mathsf{gap}(F) -2.
\]
Since  $\mathsf{gap}(F)$ is an even integer, 
$\mathsf{gap}(G)\ge2$ for YES-instances and
$\mathsf{gap}(G)\le-2$ for NO-instances.

If necessary, add one more unused input bit to $G$ so the number of input bits
$m$  is even.  This doubles both the number of accepted
inputs and the number of rejected inputs, and does not change
the majority answer.  In particular, $m\in\{n+2,n+3\}$.
Define the normalized gap
\begin{equation}\label{pp:alpha}
 \alpha=\frac{\mathsf{gap}(G)}{2^m},
 \qquad
 2^{-m+1}\leq|\alpha|\leq1.
\end{equation}
The above shows that $\alpha>0$ for YES-instances
and $\alpha<0$ for NO-instances  of the original majority problem.
The circuit transformation converting $F$ to $G$
takes polynomial time $\poly{(n)}$ and the circuit implementing $G$ has size $\poly{(n)}$.

\subsection{Generating the signal}

We shall now describe a linear ODE that generates a signal proportional to the normalized gap $\alpha$.
This signal will be fed into a nonlinear amplifier at the next step.
Let $H$ be the Hadamard gate. Define a diagonal $m$-qubit unitary $D_G$ such that 
\[
 D_G|x\rangle=\bigl(2G(x)-1\bigr)|x\rangle,
\]
for all $x\in \{0,1\}^m$ and let
\[
V=H^{\otimes m} D_G H^{\otimes m}.
\]
Then the normalized gap of $G$ coincides with the zero-zero matrix element of $V$,
\begin{equation}\label{pp:circuit-amplitude}
 \langle0^m|V|0^m\rangle=\alpha.
\end{equation}
Because $m$ is even, the bitwise Hadamard $H^{\otimes m}$
can be decomposed into $m/2$
gates $H\otimes H$ acting on disjoint pairs of bits.  The entries
of each $H\otimes H $ gate are $\pm1/2$.  Together with the diagonal
matrix $D_G$, this gives a decomposition
\begin{equation}\label{pp:gate-product}
 V=V_L\cdots V_1,\qquad L=m+1,
\end{equation}
in which every factor $V_j$  is a real orthogonal matrix of size $2^m$, has at most four
nonzero entries in each row and column,
and  all matrix elements of $V_j$  belong to
$\{0,\pm1/2,\pm1\}$.
The rows and columns of $V_j$
are computable from their
indices in polynomial time.  For $H\otimes H$, only two bits can
change.  For $D_G$, computing the one nonzero entry requires
evaluating $G$ on one assignment. 

We shall now convert the quantum circuit $V$ defined in Eq.~(\ref{pp:gate-product})
into a Hamiltonian
using a variant of Feynman-Kitaev mapping~\cite{kitaev2002classical}.
Introduce a clock register with basis $|0\rangle,\ldots,|L\rangle$
and the real skew-symmetric matrix
\begin{equation}\label{pp:B}
 B=\sum_{j=0}^{L-1}
 \left(
   |j+1\rangle\langle j|\otimes V_{j+1}
   -|j\rangle\langle j+1|\otimes V_{j+1}^{\mathsf T}
 \right).
\end{equation}
Its dimension is
\begin{equation}\label{pp:D}
 D=(L+1)2^m.
\end{equation}
One can easily check that 
every row and column of $B$ has at most eight nonzeros and
$\|B\|\le 2$. The matrix $B$ plays the role of a Hamiltonian in our construction (multiplication by $-i$ would convert $B$
into a Hermitian Hamiltonian matrix).
The dependence of $B$ on the circuit $V$
can be removed by an orthogonal basis change, 
\[
B = \mathcal V (S_L \otimes I_{2^m})  \mathcal V^{\mathsf T},
\]
where 
\[
 S_L=\sum_{j=0}^{L-1}
 \bigl(|j+1\rangle\langle j|-|j\rangle\langle j+1|\bigr)
 \quad \mbox{and} \quad 
\mathcal V= |0\ra\la 0|\otimes I_{2^m} + \sum_{j=1}^L|j\rangle\langle j|\otimes (V_j \cdots V_1).
\]
Using the identities $ \mathcal V^{\mathsf T}|0,0^m\rangle=|0,0^m\rangle$ and
$\la L,0^m| \mathcal V=\la L|\otimes \la 0^m|V$
one gets
\[
 \langle L,0^m|e^{\tau B}|0,0^m\rangle=  \langle L,0^m|\mathcal V  \left( e^{\tau S_L}\otimes I_{2^m} \right)  \mathcal V^{\mathsf T} |0,0^m\rangle
 = \la 0^m| V|0^m\ra\cdot \la L|e^{\tau S_L}|0\ra.
\]
Since $ \la 0^m| V|0^m\ra=\alpha$, this gives
\begin{equation}\label{pp:source-factorization}
 \langle L,0^m|e^{\tau B}|0,0^m\rangle
 =\alpha\,\beta_L(\tau), \qquad  \beta_L(\tau)=\langle L|e^{\tau S_L}|0\rangle.
\end{equation}
The quantity $\alpha\,\beta_L(\tau)$ will be our signal. 
The following lemma shows that for small enough positive $\tau$ the  factor $\beta_L(\tau)$ remains positive,
so that the sign of the signal coincides with the sign of the normalized gap $\alpha$.

\begin{lemma}\label{pp:path}
For $L\geq1$ and $0\leq\tau\leq1/2$,
\begin{equation}\label{pp:path-bound}
 \beta_L(\tau)\geq\frac{\tau^L}{2L!}.
\end{equation}
\end{lemma}
\begin{proof}
A walk from $0$ to $L$ on the path has length $L+2j$ for some
$j\geq0$.  It has $j$ backward steps, each contributing a minus
sign to its weight in a power of $S_L$.
There is exactly one walk of length $L$.  If $w_{L,j}$ is the
number of walks of length $L+2j$, then
$0\leq w_{L,j}\leq\binom{L+2j}{j}$, where the upper bound
ignores the path boundaries.  Expanding the exponential gives
\[
 \beta_L(\tau)=\frac{\tau^L}{L!}
 +\sum_{j=1}^{\infty}(-1)^j w_{L,j}
       \frac{\tau^{L+2j}}{(L+2j)!}.
\]
Therefore
\begin{align*}
 \left|\beta_L(\tau)-\frac{\tau^L}{L!}\right|
 &\leq\sum_{j=1}^{\infty}\frac{\tau^{L+2j}}{j!(L+j)!}\\
 &\leq\frac{\tau^L}{L!}\bigl(e^{\tau^2}-1\bigr)
 \leq\frac{\tau^L}{2L!},
\end{align*}
using $e^{1/4}-1<1/2$.  This proves
Eq.~\eqref{pp:path-bound}, including $\tau=0$.
\end{proof}

\subsection{The amplifier}

The generated  signal may be too small for a constant-accuracy
readout.  Here we show how to use a nonlinear norm- and volume-preserving dynamics with five variables
to exponentially amplify small signals. We shall write $X(t)\in \RR^5$ for the amplifier's state vector
and $\sigma(t)\in \RR$ for  a continuous signal to be amplified. 
When the signal is exactly zero,
the initial state $X(0)$ of the amplifier is an unstable equilibrium.
A nonzero signal starts a motion away from $X(0)$, and the nonlinear
dynamics amplifies the resulting displacement. The time required for
amplification scales logarithmically with  the inverse magnitude of the input signal.

For a fixed continuous real signal $\sigma(t)$, consider a quadratic ODE
\begin{equation}\label{pp:amplifier}
 \begin{aligned}
  \dot X_1&=X_3\left(X_1+\frac{\sigma(t)}4\right),\\
  \dot X_2&=-X_3X_2,\\
  \dot X_3&=X_2^2-X_1^2-\frac{\sigma(t)}4X_1,\\
   \dot X_4&=-\frac12\left(X_1+\frac{\sigma(t)}4\right)X_5,\\
    \dot X_5& =\frac12\left(X_1+\frac{\sigma(t)}4\right)X_4.
 \end{aligned}
\end{equation}
Here $X_i\equiv X_i(t)$ and  $\dot X_i\equiv dX_i(t)/dt$ with $t\ge 0$.
The initial condition is 
\be
\label{pp:X(0)}
 X(0)=(0,0,1,1,0).
\ee
We shall use the variable $X_5$ as the readout. 
The following lemma gives an explicit amplification time for any bounded
signal of fixed sign. Its lower bound concerns the total signal accumulated
over the time interval $t\in [0,1]$. In particular, 
we can allow $\sigma(0)=0$.

\begin{lemma}\label{pp:amplifier-performance}
The ODE Eq.~(\ref{pp:amplifier}) is norm- and volume-preserving.
For the stated initial condition,  the ODE
has a unique solution $X(t)$ with $t\in [0,T]$.
Let $T\ge1$ and let $\sigma:[0,T]\to[-1,1]$ be any continuous signal function which is
either nonnegative or nonpositive on its domain.
Suppose that, for some $\delta\in(0,1]$, the signal satisfies
\begin{equation}\label{pp:amplifier-input}
 \int_0^1|\sigma(t)|\,dt\ge\delta.
\end{equation}
Then, for every time $t$ satisfying
\begin{equation}\label{pp:amplifier-time}
 1+2\ln\left(\frac{4\pi}{3\delta}\right)\le t\le T,
\end{equation}
the readout variable obeys
\begin{equation}\label{pp:persistent-gap}
 \begin{cases}
  X_5(t)\ge\frac12,&\text{if }\sigma\ge0,\\
  X_5(t)\le-\frac12,&\text{if }\sigma\le0.
 \end{cases}
\end{equation}
\end{lemma}

\begin{proof}
Let us rewrite the ODE as $dX(t)/dt=f(\sigma(t),X(t))$ where $f\, : \, \RR\times \RR^5\to \RR^5$ is a homogeneous quadratic function.
Direct substitution gives
\[
 \sum_{j=1}^3 x_j f_j(\sigma,x)=0,
 \qquad  x_4 f_4(\sigma,x)+x_5 f_5(\sigma,x)=0,
  \qquad
 \sum_{j=1}^5\frac{\partial f_j(\sigma,x)}{\partial x_j}=x_3-x_3=0
\]
for all $\sigma \in \RR$ and $x\in \RR^5$. This proves norm- and volume-preservation. The drift function $f(\sigma,x)$  is locally
Lipschitz in $x$, and norm preservation prevents a solution from
escaping to infinity. Thus the solution exists uniquely throughout
$[0,T]$.

For the readout bound, we may assume that $T$ is large enough that   the time interval
in Eq.~(\ref{pp:amplifier-time}) is nonempty,
since otherwise there is nothing further to prove.
Let $X(t)$ be the solution of Eq.~(\ref{pp:amplifier}) with the initial condition Eq.~(\ref{pp:X(0)}).
We claim that the solution $X(t)$ can be parameterized by a continuous angle function $\theta(t)\in \RR$
such that 
\begin{align*}
X_1(t) &= \sin\theta(t),\\
X_2(t)& = 0,\\
X_3(t)&=\cos\theta(t),\\
X_4(t)&=\cos\frac{\theta(t)}2,\\
X_5(t)& = \sin\frac{\theta(t)}2,
\end{align*}
and the function $\theta(t)$ solves a one-dimensional ODE
\begin{equation}\label{pp:angle}
 \dot\theta(t)=\sin\theta(t)+\frac{\sigma(t)}4,
 \qquad\theta(0)=0.
\end{equation}
Indeed, direct inspection shows the trajectory $X(t)$ defined above solves Eqs.~(\ref{pp:amplifier},\ref{pp:X(0)})
and the uniqueness of the solution implies the claim.

Consider first the case when the signal is nonnegative.
Below we only consider values of $t\in [0,T]$. Thus the signal obeys $\sigma(t)\in [0,1]$ for all $t$.
Then the readout variable must satisfy $X_5(t)\ge 1/2$ for all $t$ satisfying Eq.~(\ref{pp:amplifier-time}).
Note that $\sin\beta \ge 1/2$ whenever $\beta \in [\pi/6,5\pi/6]$.
Since $X_5(t) = \sin\frac{\theta(t)}2$,
condition $X_5(t)\ge 1/2$ holds whenever
\be
\label{pp:to_be_proved}
 \theta(t)\in [\pi/3, 5\pi/3]\equiv \calJ_{out}.
\ee
First, note that  $\theta(t)\ge 0$ for all $t$.
Indeed, $\theta(0)=0$ and the time derivative of $\theta(t)$ is nonnegative
whenever $\theta(t)=0$ since $\sigma(t)\ge0$.  Thus $\theta(t)$
cannot cross zero toward negative values.

Next, we claim that if $\theta(t)$ enters the interval $\calJ_{out}$, it never leaves it.
Indeed, the assumption $\sigma(t)\in [0,1]$ for all $t$ implies that the time derivative of $\theta(t)$
is nonnegative when $\theta(t)=\pi/3$ and negative when $\theta(t)=5\pi/3$.

Thus, it suffices to prove that $\theta(t)\ge \pi/3$ for 
\[
t= 1+2\ln\left(\frac{4\pi}{3\delta}\right).
\]
Indeed, this is possible only if $\theta(t')$ has entered $\calJ_{out}$ for some time moment $t' \le t$ and thus $\theta(t)\in \calJ_{out}$.
Suppose the contrary, that is, $0\le\theta(t)<\pi/3$.
Since the angle cannot leave $\calJ_{out}$ after entering it,
it could not have reached $\pi/3$ at any earlier time.
Thus $0\le\theta(\tau)<\pi/3$ for every $\tau\in[0,t]$.
Let us show that this assumption leads to a contradiction. 
For a nonnegative signal we have
\be
\label{pp:theta_dot_lower}
\dot\theta(\tau)\ge \sin\theta(\tau) \ge \theta(\tau)/2 \quad \mbox{for all $\tau \in [0,t]$}.
\ee
Integrating the inequality $\dot\theta(\tau) \ge  \theta(\tau)/2$ over the interval $\tau \in [1,t]$ gives
\be
\label{pp:theta(t)_lower}
\theta(t) \ge \theta(1)  e^{(t-1)/2}.
\ee
On the other hand, Eq.~(\ref{pp:theta_dot_lower}) and the bound $\theta(\tau)\ge0$
give $\sin \theta(\tau)\ge 0$ for all $\tau \in [0,1]$.
Thus $\dot \theta(\tau) \ge \sigma(\tau)/4$ for all $\tau \in [0,1]$.
Integrating this inequality and noting that $\theta(0)=0$  gives
\be
\theta(1) = \int_0^1 d\tau \dot \theta(\tau) 
\ge \frac14 \int_0^1 d\tau \sigma(\tau) \ge \frac{\delta}4.
\ee
Substituting this into Eq.~(\ref{pp:theta(t)_lower}) gives
\[
\theta(t) \ge \frac{\delta}4 e^{(t-1)/2} \ge \frac{\pi}3
\]
for the chosen $t$, which is a contradiction.

Finally, consider the case when the signal is nonpositive.
Flipping the sign of $\sigma(t)$ is equivalent to flipping the sign of $\theta(t)$
 in Eq.~(\ref{pp:angle}).
  Therefore, the same argument as above applies with a nonnegative signal $-\sigma(t)$.
  The equation $X_5(t) = \sin\frac{\theta(t)}2$ then
gives$X_5(t)\le-1/2$ for all $t$ satisfying  Eq.~(\ref{pp:amplifier-time}).
\end{proof}

\subsection{APX-ODE instance and its observable gap}

We now combine the signal generator with the amplifier.
Choose
\begin{equation}\label{pp:parameters}
 T=2^{\lceil\log_2(64L^2)\rceil},\qquad
 \omega=\frac1{2T}.
\end{equation}
Thus $64L^2\le T<128L^2$, and $\omega$ is a dyadic rational.
The factor $\omega$ slows down the signal generator so that the
signal keeps the same sign throughout the interval $[0,T]$.

The full state vector has $N=D+6$ coordinates, where $D$ is the dimension of 
the signal generating ODE, see Eq.~(\ref{pp:D}).
The coordinates $X_1,\ldots,X_5$ describe the amplifier,
the variable $X_5$ is the amplifier's output,
 exactly as in Eq.~(\ref{pp:amplifier}).
The variable $X_6$ will satisfy $X_6(t)=1$ for all $t\ge 0$.
It plays the same role as the catalyst variable in  the $\BQP$-hardness construction of Section~\ref{sec:ii}:
its purpose is to convert the linear ODE generating the signal to a homogeneous quadratic ODE. 
The remaining $D$ variables $X_7,\ldots, X_N$ describe the signal generator. Let us aggregate these variables into a state vector
\begin{equation}\label{pp:coordinates}
 X_{\mathrm{gen}}=(X_7,\ldots,X_N)\in\RR^D.
\end{equation}
We order the generator coordinates lexicographically by the clock
and bit-string labels $(j,x)$, where $0\le j\le L$ and
$x\in\{0,1\}^m$.
Thus $|0,0^m\rangle$ corresponds to coordinate $X_7$, while
$|L,0^m\rangle$ corresponds to coordinate $X_{i_*}$ with
$i_*=7+L2^m$.
We shall use the same subscripts to label variables in the initial condition $Y=X(0)$
and variables $x\in \RR^N$ of the drift function.

The complete $N$-dimensional  ODE is obtained from the amplifier ODE Eq.~(\ref{pp:amplifier})
by substituting the signal  $\sigma(t)=X_{i_*}(t)$
and adding all signal generating equations converted to a quadratic form by multiplying each linear drift function  with the constant catalyst
$X_6\equiv 1$,
\begin{equation}\label{pp:full-ode}
 \begin{aligned}
  \dot X_1&=X_3\left(X_1+\frac{X_{i_*}}4\right), \\
  \dot X_2&=-X_3X_2,\\
  \dot X_3&=X_2^2-X_1^2-\frac{X_{i_*}X_1}4,\\
  \dot X_4&=-\frac12\left(X_1+\frac{X_{i_*}}4\right)X_5,\\
  \dot X_5&=\frac12\left(X_1+\frac{X_{i_*}}4\right)X_4,\\
  \dot X_6&=0,\\
  \dot X_{\mathrm{gen}}&=\omega X_6 B X_{\mathrm{gen}}.
 \end{aligned}
\end{equation}
Here $X_i\equiv X_i(t)$ and $\dot X_i\equiv dX_i(t)/dt$.
All equations in Eq.~(\ref{pp:full-ode}) have
time-independent coefficients.
One can rewrite the above ODE as $dX(t)/dt=f(X(t))$ for a homogeneous quadratic
drift function 
$f\, : \, \RR^N\to \RR^N$.

The initial condition and the observable function used to define an instance of APX-ODE are
\begin{equation}\label{pp:initial}
 (Y_1,\ldots,Y_6)=(0,0,1,1,0,1),\qquad
 Y_{\mathrm{gen}}=|0,0^m\rangle,\qquad
 u_0(x)=x_5.
\end{equation}
Thus $Y$ has four nonzero entries, at indices $3,4,6,7$, all
equal to one, and $\|Y\|=2$.

We check norm and volume preservation on the entire state space.
The preservation identities in the proof of
Lemma~\ref{pp:amplifier-performance} hold for every value of
$\sigma$. They therefore still give norm preservation 
$\sum_{i=1}^ 5 x_i f_i(x)=0$
for the
first five variables after substituting $\sigma=x_{i_*}$.
Their divergence $\sum_{i=1}^ 5 \partial f_i(x)/\partial x_i$
also remains zero, since $x_{i_*}$ is a generator
variable, distinct from $x_1,\ldots,x_5$.
The generator contribution to $x\cdot f(x)$ is
$\omega x_6 x_{\mathrm{gen}}^{\mathsf T}B x_{\mathrm{gen}}$.
This contribution is zero
since $B$ is a skew-symmetric matrix, see Eq.~(\ref{pp:B}).
The generator  contribution to $\nabla\cdot f$ is
$\omega x_6\operatorname{Tr}B$. This contribution is zero since  $B$ is skew-symmetric.
The catalyst variable $x_6$ contributes zero to both $x\cdot f(x)$ and $\nabla\cdot f$
since $f_6(x)\equiv 0$.
Thus the full drift preserves norm and volume for every
$x\in\RR^N$.
The drift is polynomial and hence locally Lipschitz.
Norm preservation prevents the solution from escaping to infinity,
so the solution exists uniquely for all times.
Along this solution, $X_6(t)=1$ and
\[
 X_{\mathrm{gen}}(t)=e^{\omega tB}|0,0^m\rangle,
 \qquad \|X_{\mathrm{gen}}(t)\|=1.
\]
Equation~(\ref{pp:source-factorization}) therefore gives
\begin{equation}\label{pp:signal}
 \sigma(t)=X_{i_*}(t)=\alpha\,\beta_L(\omega t).
\end{equation}
Since $\omega T=1/2$, Lemma~\ref{pp:path} shows that the signal
has the sign of $\alpha$ for every $0<t\le T$.
Also $|\sigma(t)|\le1$, since it is a coordinate of the unit
vector $X_{\mathrm{gen}}(t)$.

We can now apply Lemma~\ref{pp:amplifier-performance} describing the amplifier.
To bound the signal accumulated during the time interval $t\in [0,1]$,
use Lemma~\ref{pp:path} and the bound
$|\alpha|\ge2^{1-m}$ from Eq.~(\ref{pp:alpha}):
\begin{equation}\label{pp:seed}
 \int_0^1|\sigma(t)|\,dt
 \ge\frac{|\alpha|\omega^L}{2(L+1)!}
 \ge\frac{2^{-m}\omega^L}{(L+1)!}
 =:\delta.
\end{equation}
This lower bound is small, but the amplifier only needs time
logarithmic in its inverse.
Indeed, using $m=L-1$ and $T<128L^2$, we obtain
\begin{align*}
 \log_2(\delta^{-1})
 &=m+L\log_2(2T)+\log_2((L+1)!)\\
 &\le m+L\bigl(8+2\log_2 L\bigr)
       +(L+1)\log_2(L+1)\\
 &\le3L^2+8L-1
 \le8L^2\le T/8.
\end{align*}
Here we used $\log_2 L\le L-1$, $\log_2(L+1)\le L$, and $L\ge3$.
Consequently, the time required by the amplifier lemma satisfies
\[
 1+2\ln\left(\frac{4\pi}{3\delta}\right)
 \le1+2\ln\left(\frac{4\pi}{3}\right)+\frac T4\ln2
 <T.
\]
Lemma~\ref{pp:amplifier-performance} now gives
$X_5(T)\ge1/2$ when $\alpha>0$ and $X_5(T)\le-1/2$ when
$\alpha<0$.
Since the sign of $\alpha$ determines the answer to the original
majority problem and $u_0(x)=x_5$, we obtain
\begin{equation}\label{pp:output-promise}
 \begin{split}
  u_0(X(T))&\ge\frac12\quad\text{for YES-instances},\\
  u_0(X(T))&\le-\frac12\quad\text{for NO-instances}.
 \end{split}
\end{equation}
An additive approximation with error $\epsilon<1/2$ determines
the sign of $u_0(X(T))$ and therefore the answer to the original
majority problem.

\subsection{Drift bounds and classical input circuits}

We finally verify the assumptions used in the definition of APX-ODE
and our succinct input model.
Symmetrize each quadratic monomial to obtain
$f_i(x)=\sum_{j,k=1}^Nc_{ijk}x_jx_k$ with $c_{ijk}=c_{ikj}$.
For two distinct variables, a monomial with coefficient $w$
therefore gives two ordered tensor entries, each equal to $w/2$.

For a generator row $i=6+a$, where $1\le a\le D$, the only
nonzero entries are
\[
 c_{6+a,6,6+b}=c_{6+a,6+b,6}
 =\frac\omega2 B_{ab}
 \qquad\text{for }b\in[D]\text{ with }B_{ab}\ne0.
\]
There are at most sixteen of them.
Each row of $B$ consists of at most two rows of orthogonal
gate matrices, in disjoint clock blocks. Hence
$\sum_{b=1}^D B_{ab}^2\le2$, and the squared sum of the drift
coefficients in this row is
\[
 \frac{\omega^2}{2}\sum_{b=1}^D B_{ab}^2
 \le\omega^2.
\]
The catalyst row $i=6$ is zero.
The squared sums in the five amplifier rows are
\begin{equation}\label{pp:row-norms}
 \begin{array}{c|ccccc}
  \text{row }i&1&2&3&4&5\\ \hline
  \displaystyle\sum_{j,k=1}^Nc_{ijk}^2
    &17/32&1/2&65/32&17/128&17/128.
 \end{array}
\end{equation}
Each of these five rows has at most four nonzero entries.
Taking the maximum over all rows, one concludes that
the drift strength and sparsity are
\begin{equation}\label{pp:drift-bounds}
 J=\sqrt{65/32}<3/2 \quad \mbox{and} \quad s\le16.
\end{equation}

All coefficients $c_{ijk}$ take values in
\begin{equation}\label{pp:coefficient-set}
 \left\{0,\pm1,\ \pm\frac12,\ \pm\frac14,\
         \pm\frac18,\ \pm\frac1{16},\
         \pm\frac\omega2,\ \pm\frac\omega4\right\}.
\end{equation}
They are dyadic rationals because $T$ is a power of two.
Since $m=n+O(1)$ and $L=m+1$, we have
\begin{equation}\label{pp:dimension-time}
 N=(m+2)2^m+6=O(n2^n),
 \qquad \log N=\Theta(n),
 \qquad T=O(n^2).
\end{equation}
The coefficients therefore have $O(\log T)=O(\log\log N)$ bits
in the convention of the theorem, and $T=O((\log N)^2)$.

The classical circuit $\mathsf{DriftRow}$ used in the succinct input model  is constructed as follows.
Given a generator row index $i\in\{7,\ldots,N\}$, set $a=i-6$
and decode its clock value and its $m$-bit string.
The neighboring clock values determine the relevant gate
matrices, signs, and transposes in Eq.~(\ref{pp:B}).
For a paired Hadamard gate, list the four possible values of the
affected pair of bits and the corresponding signs.
For the diagonal gate $D_G$, evaluate $G$ on the supplied string and output the
single diagonal entry.
This lists the nonzero entries $B_{ab}$ in row $a$ of $B$.
For each such entry, output the two ordered positions
$(6,6+b)$ and $(6+b,6)$, each with value $\omega B_{ab}/2$.
The first six rows are given directly by
Eq.~(\ref{pp:full-ode}).
All lists are padded with blank symbols to length sixteen and
contain each nonzero ordered pair exactly once.
These operations give a Boolean circuit of size $\poly(n)$
that outputs both the positions and values, as required in the
succinct input model.
The required circuits specifying the initial condition $Y$
are trivial to construct since $Y$
 has a constant-size support.
 This completes the proof of Theorem~\ref{pp:main}.

\section{Noise-induced quantum advantage}
\label{sec:advantage}

So far we studied worst-case complexity of  classes of problems with and without noise.
However, we have not yet compared complexity of the noise-free and noisy problems for the same
problem instances, that is, the same
ODE, initial condition, and  the observable. 
In this section we show that, after  a minor change in the problem definition, 
adding noise to $\PP$-hard instances of the noise-free problem
can give  $\BQP$-complete instances of the noisy problem, or vice versa when noise is removed.
This is  the noise-induced quantum advantage claimed in the introduction.

Below we consider the variants of APX-ODE and APX-SDE with a vector-valued
observable 
\be
\label{vector_observable}
u_0(x)=(x_i,x_j).
\ee
The task is to estimate both components
of $u_0(X(T))$ in APX-ODE, or both components of
$\EE_{\mathrm{noise}}u_0(X(T))$ in APX-SDE. An estimate succeeds if
both components have additive error at most $\epsilon$. The required
success probability is at least $2/3$.
Combining the proofs of Theorems~\ref{thm:BQP},\ref{pp:main} we obtain the following.

\begin{corollary}
\label{cor:advantage}
There is a classical polynomial-time algorithm that takes as input a quantum circuit $U$ as in Theorem~\ref{thm:BQP}
and a Boolean circuit $F$ as in Theorem~\ref{pp:main}. The algorithm constructs
a pair of instances of APX-ODE and APX-SDE  in the succinct input model
with parameters satisfying Eq.~\eqref{parameter_regime}.
These instances have exactly the same drift  function $f\in \calD$, noise-free initial condition  $Y$, final
time $T$, vector-valued observable $u_0$ as in Eq.~(\ref{vector_observable}),  error tolerance $\epsilon$, and satisfy the following. 

\noindent
(i) Solving the instance of APX-ODE determines whether
$\mathsf{gap}(F)$ is positive or non-positive.

\noindent
(ii) Solving the instance of APX-SDE determines the acceptance probability
of $U$ to additive error at most $1/12$.

\noindent
Both guarantees hold simultaneously for every pair $(F,U)$
and use classical polynomial-time postprocessing.
\end{corollary}

\begin{proof}
The proof is elementary: simply take the direct sum of the  differential equations constructed in  Theorems~\ref{thm:BQP},\ref{pp:main}.
We can assume  without loss of generality that  $U$ acts on  $n$ qubits,
$F$ acts on $n$ bits, and  both circuits have the same size $\ell\leq\poly(n)$  with
$\ell\geq16$ (otherwise, use padding). 

Apply Theorem~\ref{thm:BQP} to $U$, obtaining an SDE with
$N_{\mathrm Q} =O(\ell 2^n)$ variables,
a drift function $f_{\mathrm Q}\in \calD$,
a noise-free initial condition $Y_{\mathrm Q}$, noise rates $p,q$, and 
a linear observable $u_{{\mathrm Q}}$. The final time is $T_{\mathrm Q}=1$.
Apply Theorem~\ref{pp:main} to $F$, obtaining an ODE with $N_{\mathrm C}\le O(n 2^n)$  variables,
 a drift function $f_{\mathrm C}$, an initial condition $Y_{\mathrm C}$, a final time
$T_{\mathrm C}=O(n^2)$, and a  linear observable $u_{{\mathrm C}}$. 

Define the direct sum  instance by
\begin{align*}
 N&=N_{\mathrm Q}+N_{\mathrm C},\qquad
 Y=(Y_{\mathrm Q},Y_{\mathrm C}),\qquad T=1,\\
 f(x_{\mathrm Q},x_{\mathrm C})&=\bigl(f_{\mathrm Q}(x_{\mathrm Q}),T_{\mathrm C}f_{\mathrm C}(x_{\mathrm C})\bigr),
 \qquad u_0(x_{\mathrm Q},x_{\mathrm C})=(u_{\mathrm Q}(x_{\mathrm Q}), u_{\mathrm C}(x_{\mathrm C})).
\end{align*}
We shall refer to the ${\mathrm Q}$ and ${\mathrm C}$  blocks as quantum and classical respectively. 
Both $u_{\mathrm Q}$ and $u_{\mathrm C}$ are single-coordinate observables,
so $u_0$ has the form Eq.~\eqref{vector_observable}.
Use the noise rates $p,q$ from the quantum construction and choose the error
tolerance $\epsilon=\Theta(1/\ell)<1/2$ as in the proof of
Theorem~\ref{thm:BQP}. Multiplying $f_{\mathrm C}$ by $T_{\mathrm C}$
makes its noise-free evolution over time $1$ identical to the original
evolution over time $T_{\mathrm C}$.

Direct sums and multiplication by a scalar preserve homogeneity,
norm preservation, and volume preservation. 
Using guarantees of Theorems~\ref{thm:BQP},\ref{pp:main}, one concludes that  the combined drift has sparsity and strength
\[
s\leq16\quad \mbox{and} \quad
 J\leq\max\left\{3\ell,\frac32 T_{\mathrm C}\right\}
 \leq\poly(\log N).
\]
Classical  circuits specifying the combined drift select the appropriate block
and multiply the classical block's coefficients by $T_{\mathrm C}$.
The initial condition $Y$ has six nonzero entries. Thus the combined input
has a succinct classical description of size $\poly(\log N)$.
The chosen noise rates satisfy $p=q=\Theta(1/\log\ell)$, so all
parameters obey Eq.~\eqref{parameter_regime}.

Without noise, the classical block of the combined observable
$u_0(X(1))$ is at least $1/2$ when $\mathsf{gap}(F)>0$ and at most
$-1/2$ when $\mathsf{gap}(F)\leq0$, independently of $U$.
Since $\epsilon<1/2$, the sign of its estimate distinguishes these
two cases. This proves part~(i).
With noise, the two blocks evolve independently, and the quantum block
obeys guarantees of  Theorem~\ref{thm:BQP}.
Thus the expected value of the quantum block of the combined observable
$u_0(X(1))$   is $\alpha+\beta p_U$,
independently of $F$, where $p_U$ is the acceptance probability of $U$.
The precision choice in the proof of Theorem~\ref{thm:BQP} ensures
$\epsilon\leq\beta/256$. Computing $\alpha,\beta$ to the same additive
accuracy and applying the classical postprocessing described in the proof of
Theorem~\ref{thm:BQP} gives an estimate of $p_U$ with error at most $3/255<1/12$.
This proves part~(ii). Both guarantees therefore hold simultaneously
for every pair $(F,U)$.
\end{proof}

Finally, the quantum algorithm of  Theorem \ref{qa:main} extends trivially to approximation of vector-valued observables defined in Eq.~(\ref{vector_observable}).
Indeed, one can approximate each scalar observable to additive error $\epsilon$,
amplify each success probability to $5/6$, and use the union bound to obtain joint success probability $2/3$.

\section{Noise removal for linear drifts}
\label{sec:ZNE}

In this section we use zero-noise extrapolation  to show that, for linear
drifts and bounded-degree polynomial observables, APX-ODE
reduces to APX-SDE with constant overhead.
The extrapolation is exact because the noisy expected value
is a polynomial in the noise rate.
Thus an efficient algorithm for the noisy problem would
also solve the noise-free problem efficiently.

\begin{lemma}
\label{lem:linear-noise}
Consider a linear drift function  $f(x)=Ax$ for an arbitrary matrix $A\in\RR^{N\times N}$,
and let $u_0:\RR^N\to\RR$ be a polynomial of total degree
at most $d$. Set $m=\lfloor d/2\rfloor+1$.
For $j=1,\ldots,m$, let $v_j$ be the expected value in
APX-SDE with drift $f$, observable $u_0$, noise-free initial
condition $Y$, final time $T$, and noise rates $p=q=j/m$.
Then
\[
 u_0(e^{AT}Y)
 =\sum_{j=1}^m(-1)^{j-1}\binom{m}{j}v_j.
\]
Thus approximating each $v_j$ to additive error
$\epsilon/2^m$ determines the noise-free observable
to additive error $\epsilon$.
\end{lemma}

\begin{proof}
Let $X_\theta(t)$ solve the SDE with noise rates $p=q=\theta$,
including the deterministic case $\theta=0$.
Linearity gives
\[
 X_\theta(T)=e^{AT}Y+\sqrt{\theta}\,\xi,
\]
where $\xi$ is a centered Gaussian random vector whose
distribution does not depend on $\theta$.
Thus
\[
 v(\theta)=\EE_{\mathrm{noise}}u_0(X_\theta(T))
\]
is a polynomial in $\theta$ of degree at most
$\lfloor d/2\rfloor=m-1$. Indeed, expanding $u_0$ gives
powers of $\sqrt{\theta}$, and all terms of odd degree
in $\xi$ have zero expectation.

The $m$-th finite difference of a polynomial of degree
less than $m$ vanishes, so
\[
 \sum_{j=0}^m(-1)^j\binom{m}{j}v(j/m)=0.
\]
Since $v(0)=u_0(e^{AT}Y)$ and $v(j/m)=v_j$, rearranging
proves the identity. The approximation bound follows from
\[
 \sum_{j=1}^m\binom{m}{j}=2^m-1.
\]
For randomized estimators, amplify each success probability
to at least $1-1/(3m)$. All estimates are then accurate
simultaneously with probability at least $2/3$.
\end{proof}

\section*{AI methodology}
We used GPT-6 Astra to develop proof strategies.
The authors independently verified all proofs presented here and take full responsibility for the paper’s correctness.

\section*{Acknowledgements}
The authors thank Andrew Childs, Arkopal Dutt, Jay Gambetta, Hari Krovi, Martin Mevissen, Juan Bernabe Moreno,
Kristan Temme, Barry Sanders, and Pawel Wocjan for helpful discussions.

\bibliographystyle{alpha}
\bibliography{mybib}
\end{document}